\documentclass[
journal,
]{IEEEtran}

\usepackage{enumerate}

\usepackage{amsmath,amsfonts}
\usepackage{bbm,bm}
\usepackage{mathtools}

\usepackage{graphicx}
\usepackage{xcolor}

   \usepackage{pgfplots}
   \pgfplotsset{compat=1.18}
   \usetikzlibrary{arrows.meta,patterns,fadings}
   \definecolor{cbblue}{RGB}{0,114,178}    
   \definecolor{cborange}{RGB}{230,159,0}  
   \providecolor{cbgreen}{RGB}{0,158,115}  

\ifCLASSOPTIONonecolumn
	\newcommand{\capfigwidth}{0.6\columnwidth}
	\newcommand{\capfigheight}{0.396\columnwidth}
\else
	\newcommand{\capfigwidth}{\columnwidth}
	\newcommand{\capfigheight}{0.66\columnwidth}
\fi
\pgfplotsset{
  /pgf/declare function={
    capbase(\x) = 0.35 + 0.55*ln(1 + 1.5*(\x - 1));   
    capbdd(\x)  = 0.65 - 0.52*exp(-0.9*(\x - 1));     
  },
  capcostfig/.style={
    width=\capfigwidth,
	height=\capfigheight,
    axis lines=left,
    axis line style={-{Stealth[length=2mm]}},
    tick style={black},
    font=\footnotesize,
    legend cell align=left,
    legend style={at={(0.03,0.98)}, anchor=north west,
                  draw=none, fill=none, font=\footnotesize},
    clip=false,
  },
  au/.style={cbblue, very thick},
  u/.style={cborange, very thick, dash pattern=on 4pt off 2.5pt},
  openpt/.style={only marks, mark=*, mark size=1.7pt,
                 mark options={fill=white, draw=cbblue, line width=0.8pt}},
  fullpt/.style={only marks, mark=*, mark size=1.7pt,
                 mark options={fill=cbblue, draw=cbblue}},
  fullptu/.style={only marks, mark=*, mark size=1.7pt,
                  mark options={fill=cborange, draw=cborange}},
}

\pgfplotsset{
	u2/.style={cbgreen, very thick, dash pattern=on 4pt off 1.5pt on 1pt off 1.5pt},
	fullptu2/.style={only marks, mark=*, mark size=1.7pt,
	mark options={fill=cbgreen, draw=cbgreen}},
}

\usepackage{algorithmic}
\usepackage{algorithm}
\usepackage{array}
\usepackage[caption=false,font=normalsize,labelfont=rm,textfont=sf]{subfig}
\usepackage{textcomp}
\usepackage{stfloats}
\usepackage{url}
\usepackage{verbatim}

\usepackage{cite}
\newtheorem{theorem}{Theorem}
\newtheorem{lemma}[theorem]{Lemma}
\newtheorem{corollary}[theorem]{Corollary}
\newtheorem{proposition}[theorem]{Proposition}
\newtheorem{definition}[theorem]{Definition}
\newtheorem{convention}{Convention}

\newcommand{\N}{\mathbb{N}} 
\newcommand{\R}{\mathbb{R}} 
\newcommand{\Z}{\mathbb{Z}} 
\newcommand{\T}{\mathbb{T}} 
\newcommand{\one}{\mathbbm{1}} 
\newcommand{\dd}{\mathrm{d}}  

\newcommand{\E}{\mathbb{E}}  
\newcommand{\Prob}{\mathbb{P}}  
\newcommand{\pSet}{\mathcal{P}} 

\DeclareMathOperator*{\esssup}{ess\,sup}
\DeclareMathOperator*{\essinf}{ess\,inf}

\newcommand{\I}{\mathbb{I}}     
\newcommand{\infIR}{\underline{\mathbb{I}}} 
\newcommand{\MID}{\mathbbm{i}} 
\newcommand{\MIQ}{\mathbb{J}} 
\newcommand{\CIQ}{c} 
\newcommand{\infCR}{\underline{c}} 

\newcommand{\channel}{\mathbb{W}} 
\newcommand{\indchannel}{\mathbb{V}} 

\newcommand{\detEncoder}{f} 
\newcommand{\randEncoder}{\mathbbm{f}} 
\newcommand{\detDecoder}{g} 
\newcommand{\randDecoder}{\mathbbm{g}} 
\newcommand{\codeR}{\mathbbm{c}} 

\newcommand{\Capacity}{C} 
\newcommand{\Floor}{E} 
\newcommand{\costKK}{\mathbb{K}} 
\newcommand{\tFloor}{e} 
\newcommand{\Cdomain}{\mathcal{Q}} 
\newcommand{\Fdomain}{\mathcal{R}} 

\newcommand{\msgSet}{\mathcal{M}} 
\newcommand{\msgR}{m} 
\newcommand{\CodeRate}{R} 
\newcommand{\msgB}{M} 

\newcommand{\costB}{\Gamma} 
\newcommand{\costfun}{\phi} 
\newcommand{\costQ}{\mathsf{Q}} 
\newcommand{\RateCrit}{\mathsf{R}} 
\newcommand{\fidelity}{\mathsf{P}} 
\newcommand{\errorB}{\varepsilon} 
\newcommand{\costK}{K} 
\newcommand{\sigSp}{\Pi} 
\newcommand{\searchSp}{\mathfrak{P}} 

\mathtoolsset{showonlyrefs=true} 

\begin{document}

\title{Capacity--Cost Duality for General Channels in Continuous Time Under Temporally Non-Uniform Maximum-Cost Constraints}

\author{Maximilian~Gehri
        and~Heinz~Koeppl
\thanks{Corresponding author: Heinz Koeppl.}%
\thanks{Maximilian Gehri is with the Department of Electrical Engineering and Information Technology, Technische Universit{\" a}t Darmstadt, 64283 Darmstadt, Germany (e-mail: maximilian.gehri@tu-darmstadt.de)}
\thanks{Heinz Koeppl is with the Department of Electrical Engineering and Information Technology and the Centre for Synthetic Biology, Technische Universit{\" a}t Darmstadt, 64283 Darmstadt, Germany (e-mail: heinz.koeppl@tu-darmstadt.de).}}





\maketitle
\begin{abstract}
Verd\'u's and Han's general formulas characterize the $\varepsilon$-capacity of arbitrary discrete-time channels without feedback, also under temporally uniform cost constraints. However, they require an optimization over infinite sequences of distributions on entire input blocks. For general channels, it has not been studied systematically how the temporal formulation of cost constraints affects the achievability of rate--cost pairs and the capacity--cost function. We extend the $\varepsilon$-capacity theorems to asymptotically uniform and asymptotic cost constraints and to continuous time, and show that randomized codes do not increase capacity under a generalized maximum-cost criterion. The temporal formulation mainly determines which cost bounds are admissible. Cost-intensive initial phases, in particular, can raise the admissibility threshold under uniform cost constraints compared to asymptotic ones. 
We further show that the minimum cost of communicating with a certain rate is the generalized inverse of the capacity--cost function and derive corresponding minimum-cost theorems from an equivalent characterization of achievable rate--cost pairs in terms of input distributions. Moreover, the $\varepsilon$-capacity can be obtained by optimizing information quantiles separately for each block duration instead of over sequences of input distributions. Additionally, information quantiles give rise to one-shot bounds on maximum rate and minimum cost.
Our work extends general capacity--cost formulas to continuous time and temporally non-uniform cost constraints, providing a basis for communication systems limited by both time and energy, as encountered in biochemical signaling.
\end{abstract}


\section{Introduction}
\IEEEPARstart{F}{or} a general discrete-time channel that is used without feedback, the general formula of Verd\'u and Han \cite{verdu1994general} expresses the capacity as the supremum of the inf-information rate over all sequences of distributions on the space of length-n input signals. In particular, their channel coding theorem does not rely on assumptions such as stationarity, ergodicity, or information stability. Han \cite{han2003information} extended the expression to coding under cost constraints that must hold for every codeword and every blocklength. These expressions are the natural starting point for analyzing non-standard communication systems with resource limitations.

For instance, our motivation is the study of molecular communication \cite{farsad2016comprehensive} and information transmission in systems and synthetic biology. In these systems, signals are carried by dynamic molecular state changes or diffusion, which evolve in continuous time. The resulting channels may be non-stationary and history dependent, and energetic cost in the form of energy-rich molecules may be incurred for both signal generation at the sender and propagation through the channel.

We address four issues that general capacity theorems have left open so far. First, while the underlying bounds on error probabilities that are used in the proofs hold on abstract alphabets, the theorems themselves are formulated in discrete time and for deterministic codes. For general channels, it has not been established that capacity theorems hold in continuous time and for randomized encoders and decoders, as they arise naturally when signals are generated and read out by stochastic processes. Second, the temporally uniform cost constraint can be overly restrictive. A transmission may, for instance, incur a high cost during an initial phase and become cheaper as time progresses, so that short blocks exceed any moderate cost bound although the cost per unit time of long blocks is small. Following Ahlswede's call to state operational criteria explicitly and in accordance with the intended use of a communication system \cite{ahlswede2006concepts}, we ask how weaker, asymptotic formulations of cost constraints that only restrict long blocks affect the achievability of rate--cost pairs and the capacity--cost function. Third, time and energy may be treated as equally limiting resources in paradigms such as molecular communication. Hence, we consider the dual perspective to the capacity--cost function, i.e., the minimum cost at which a given rate can be achieved, including under temporally non-uniform cost constraints. Fourth, the general formulas of Verd\'u and Han involve a supremum over infinite sequences of distributions on input blocks, whereas for information-stable channels, capacity is expressed as a limit of optimization problems for single block durations. To our knowledge, a representation of this type has not been established for general channels under cost constraints, in continuous time, or for general input distributions.

\subsection{Prior work}
Our work builds on the information-spectrum approach of Verd\'u and Han \cite{verdu1994general,han2003information}, in which the inf-information rate replaces the mutual information as the information functional. For the special case of stationary, nonanticipatory channels with finite alphabets, Kieffer \cite{kieffer1974general} had already obtained a capacity formula of this type based on the distribution of the limiting information density rate \cite[Sec.~IV]{verdu1994general}. Information-spectrum coding theorems rely on two bounds on the error probability \cite{verdu1994general}: Feinstein's lemma \cite{feinstein1954basictheorem} for the direct part and the Verd\'u--Han bound for the converse part, which replaces Fano's inequality. Although usually formulated for the average error probability, the theorems also apply to the maximum error probability. Feinstein's lemma, which entails a greedy construction of codes, has been generalized to abstract alphabets \cite{kadota1970generalization} and to codewords restricted to a prescribed subset of the input space \cite{thomasian1961error},~\cite[Thm.~20.7]{polyanskiy2025information}. The Verd\'u--Han bound was shown to be a special case of the meta-converse bound \cite[Sec.~III.G]{ppv2010finite}.

For information-stable channels the information capacity is typically represented as a limit of blockwise suprema of the normalized mutual information \cite{dobrushin1963general,hu1964shannon,pinsker1964information}. Wang \cite{wang2011information} considered general classical-quantum channels without cost constraints, which include the general classical channels of Verd\'u and Han for discrete time and discrete input distributions. For this class, he obtained an expression for the capacity that is equivalent to the general formula, but optimizes the hypothesis-testing relative entropy separately for each blocklength.

For general channels, Han first addressed cost constraints that restrict all codewords to cost-admissible subsets of the signal space for every blocklength \cite{han2003information}. Hori and Nishiara considered a temporally uniform as well as a non-uniform, asymptotic cost constraint, which only requires convergence of the cost for long block durations \cite{hori2024channel}. Unlike Han, they generally employed a different operational cost criterion that allows a fraction of the codewords to exceed the cost bound. It is weaker than our asymptotic cost constraint even for a vanishing overrun fraction.

Dual formulations of channel coding with costs are less prominent than the duality between the rate--distortion and the distortion--rate function in source coding \cite{coverthomas2006}. In block coding, where rates are measured per unit time, the analogous dual of the capacity--cost function is the minimum cost at which a given code rate is achievable. If the cost is a power, i.e., energy per unit time, this minimum cost divided by the code rate is the minimum energy per bit at that rate, which has been studied under the theme of spectral efficiency for Gaussian channels \cite{verdu2002spectral}. More commonly, the dual perspective is studied in energy-limited coding, i.e., as the capacity per unit cost or the minimum energy per bit without a rate constraint \cite{verdu1990channel,polyanskiy2011minimum,kostina2017joint}. There, in contrast to block coding, the total energy per message is limited while the number of channel uses is unconstrained. For example, a satellite may be limited by the energy in its battery rather than by transmission time. For energy-limited coding, performance is measured per unit cost rather than per unit time.

Information theory for continuous-time channels has largely focused (i) on specific channel models, such as Gaussian and Poisson channels, and (ii) on arbitrary stationary channels with different memory conditions. For the band-limited Gaussian channel, Wyner \cite{wyner1966capacity} proved Shannon's capacity formula via coding theorems for different physically consistent time-continuous models. Baker and Ihara \cite{baker1991information} determined the information capacity per unit time of the stationary continuous-time Gaussian channel under a temporally uniform constraint on the expected cost, where the cost of a signal is its energy weighted inversely by a reference spectral density. For the continuous-time Poisson channel, Kabanov \cite{kabanov1978capacity} and Davis \cite{davis1980capacity} determined the information capacity under peak and time-averaged signal amplitude constraints, whereas Wyner \cite{wyner1988capacity} proved a coding theorem. Frey \cite{frey1991information,frey1990capacity} obtained the information capacity for time-varying peak constraints and noise intensities and, building on Wyner's results, a capacity theorem when these parameters admit a stationary, invariant measure. For arbitrary stationary channels, Kadota and Wyner \cite{kadota1972coding} proved a coding theorem for stationary, asymptotically memoryless continuous-time channels under a maximum cost constraint. Mittelbach and Jorswieck \cite{mittelbach2018coding} generalized this result to abstract stationary channels with time structure in discrete and continuous time, under a considerably weaker condition on the output memory. Following Kadota and Wyner, they consider a sequence of messages that are encoded with the same block code and sent one after another over the same channel, so that interference between successive codewords is part of the model and the decoding error must be robust to past inputs. We deliberately adopt the setting of \cite{verdu1994general} instead, in which each code is used for a single, isolated transmission, so that the channel may have arbitrary memory within a block, but no influence of preceding transmissions arises.

\subsection{Organization}

The remainder of this section introduces notation and some general preliminaries on limits in probability and quantile functions. Due to the level of generality pursued in this work, and following Ahlswede's call \cite{ahlswede2006concepts}, Section~\ref{sec:codes} introduces mathematical model requirements and operational notions with some care. Apart from the various notions of achievability for each temporal formulation of the cost constraint, this includes a rigorous introduction to the channel model, randomized codes, performance criteria, and technical remarks on continuous-time signal spaces. We then derive the set of admissible cost bounds and compare the resulting capacity--cost functions for three different temporal formulations of the cost constraint. The section also introduces the dual operational coding perspective of the minimum-cost function. Throughout we focus on maximum error probability, maximum cost criteria and pessimistic capacity.

In Section~\ref{sec:eps-capacity}, we generalize the Verd\'u--Han bound to randomized encoders and decoders and introduce a cost functional as a distribution-level analog of the cost criterion for codes. With these two ingredients, we obtain $\errorB$-capacity theorems in discrete and continuous time under all three cost constraints, and find that randomized codes do not achieve higher rates than deterministic ones. Section~\ref{sec:info-quantile} formulates alternative $\errorB$-capacity expressions using information quantiles.

Section~\ref{sec:duality} turns to the details of the dual perspective, i.e., the minimum cost at which a rate is achievable. A rigorous formulation of this problem relies on the admissibility and feasibility domains of Section~\ref{sec:codes}. We show that the minimum cost is the generalized inverse of the capacity--cost function, whereas the capacity--cost function can in turn be recovered from the minimum cost at all of its points of continuity. Moreover, we provide an equivalent characterization of $\errorB$-achievability of rate--cost pairs in terms of input distribution spaces. Finally, we derive minimum-cost theorems with the cost functional as objective and an alternative expression involving separate optimizations for each block duration based on information quantiles. This expression is complemented by one-shot bounds on the minimum energy for finite blocklength. Many technical proofs are collected in the Appendix.

\subsection{Notation and preliminaries}
\noindent
For a non-decreasing function $h$ on an interval, we write $h(\costB\pm)\coloneqq\lim_{\delta\downarrow0}h(\costB\pm\delta)\in[0,\infty]$. Throughout, $\log$ denotes the natural logarithm, so that rates and information quantities are measured in nats per unit time.

Consider a probability space $(\mathcal{Z}, \Sigma_{Z}, \mu)$ and a random variable $A \colon \mathcal{Z} \to [- \infty, \infty]$.
The essential supremum of $A$ with respect to the probability measure $\mu$ is defined as
\begin{align}
	\mu \text{-} \esssup_{z} A(z) \coloneqq \inf \{ \alpha \in \R \mid \mu(A \leq \alpha )=1 \} 
\end{align}
with the convention $\inf \emptyset \coloneqq + \infty$. Similarly, the essential infimum with respect to $\mu$ is
\begin{equation}
	\mu \text{-} \essinf_{z} A(z) \coloneqq \inf \{ \alpha \in \R \mid \mu(A \leq \alpha )>0 \} .
\end{equation}

Let $\T$ be a set of time indices, which may represent either the positive natural number $\N$ or reals $\R_{>0}$. For convenience, the interval notation is used for both cases. For $s,t \in \T \cup \{\infty\}$ with $s < t$ we hence understand $(s,t]$ and $[s,t)$ as $(s,t] \cap \T$ and $[s,t) \cap \T$, respectively, whenever time indices are considered.

Let $(\mathcal{Z}_{t}, \Sigma_{t}, \mu_{t})$ be arbitrary probability spaces for all $t \in \T$. We denote a time-indexed collection of probability measures
\begin{equation}
	\bm{\mu} \coloneqq (\mu_{t})_{t \in \T}
\end{equation}
in bold notation throughout. Note that the probability measures in such a collection may be completely unrelated and should not be confused with probability measures describing a stochastic process. For a collection of random variables $A_{t} \colon \mathcal{Z}_{t} \to [- \infty, \infty]$ with $t \in \T$, the liminf in probability is defined as \cite{verdu1994general}
\begin{equation}
	\bm{\mu} \text{-} \liminf_{t \to \infty} \, A_t = \sup \biggl\{ \alpha \in \R \mid \lim_{t \to \infty} \mu_{t}(A_t \leq \alpha) = 0 \biggl\} .
    \label{eq:liminf-in-probability}
\end{equation}
We further call
\begin{equation}
	(\bm{\mu}, \errorB) \text{-} \liminf_{t \to \infty} \, A_t \coloneqq \sup \biggl\{ \alpha \in \R \mid \limsup_{t \to \infty} \, \mu_{t}(A_t \leq \alpha) \leq \errorB \biggl\}
    \label{eq:epsilon-liminf-in-probability}
\end{equation}
the \emph{$\errorB$-liminf in probability} for any $\errorB \in [0,1)$. In particular, it holds that
\begin{equation}
	(\bm{\mu}, 0) \text{-} \liminf_{t \to \infty} \, A_t =\bm{\mu} \text{-} \liminf_{t \to \infty} \, A_t .
\end{equation}
Importantly, the $\errorB$-liminf in probability can generally be linked to quantile functions; a result that we will use in Sec. \ref{sec:info-quantile}. 
\begin{lemma}
	Let $\bm{\mu}$ and $\boldsymbol{A} \coloneqq (A_t)_{t \in \T}$ be as specified above, and for $t \in \T$ let
	\begin{equation}
		q^{+}_{t}: [0,1) \to [-\infty, \infty], \quad \delta \mapsto \sup \{ \alpha \in \R \mid \mu_{t}(A_t \leq \alpha) \leq \delta \},
	\end{equation}
	denote the upper (right-continuous) quantile function of $A_t$, with $\sup \emptyset = - \infty$. Then for every $\errorB \in [0,1)$
	\begin{equation}
		(\bm{\mu}, \errorB) \text{-} \liminf_{t \to \infty} \, A_t = \lim_{\delta \searrow 0} \liminf_{t \to \infty} \, q^{+}_{t}(\errorB + \delta) .
		\label{eq:epsilon-liminf-relation}
	\end{equation}
	In particular, $\errorB \mapsto (\bm{\mu}, \errorB) \text{-} \liminf_{t \to \infty} \, A_t$ is non-decreasing and right-continuous on $[0,1)$.
	\label{lemma:epsilon-liminf-quantile}
\end{lemma}

 The proof is provided in the Appendix. Notice that, $q^{+}_{t}(0) = \mu_t\text{-}\essinf A_t$. Moreover, the order of the limits on the r.h.s. of \eqref{eq:epsilon-liminf-relation} cannot be changed in general. To see this, let $\errorB \in [0,1)$, $\mathcal{Z}_t = \{0,1\}$, $A_t(z) = z$ for all $t \in \T$, and $\mu_t(A_t = 0) = \errorB + p_t$ with $p_t \in (0, 1-\errorB)$ such that $\lim_{t \to \infty} p_t = 0$. Then $q^{+}_{t}(\errorB) = 0$ for all $t \in \T$, whereas $\liminf_{t \to \infty} q^{+}_{t}(\errorB + \delta) = 1$ for any $\delta>0$. Consequently,
 \begin{equation}
 	1 = (\bm{\mu}, \errorB)\text{-}\liminf_{t \to \infty} A_t \neq \liminf_{t \to \infty} q^{+}_{t}(\errorB) = 0 .
 \end{equation}
For $\errorB = 0$ this shows that the inequality
\begin{equation}
    \bm{\mu} \text{-} \liminf_{t \to \infty} \, A_t \geq \liminf_{t \to \infty} \mu_t\text{-}\essinf A_t
\end{equation}
can be strict in certain cases.

\section{Codes and achievability under different cost constraints} \label{sec:codes}

\subsection{Codes, channels and performance criteria} \label{subsec:codes-to-criteria}
\noindent
Let $\mathcal{X}$ and $\mathcal{Y}$ be the input and output alphabets (or state spaces), for example $\Z^{d}$ or $\R^{d}$ for some $d \in \N$.%
\footnote{We assume throughout that $\mathcal{X}$ and $\mathcal{Y}$ are Polish spaces, i.e., separable and metrizable by a complete metric, as is the case for $\Z^{d}$ and $\R^{d}$.}
We start with an abstract definition of a transmission channel and a code. An abstract channel $\channel^{0}$ is a probability (transition) kernel from $\mathcal{X}$ to $\mathcal{Y}$. So, given that $(\mathcal{Y}, \Sigma_{Y})$ is a measurable space with $\sigma$-algebra $\Sigma_{Y}$, for every input symbol $x \in \mathcal{X}$ and every set $B \in \Sigma_{Y}$ of output symbols $\channel^{0}(B \mid x)$ is the probability that some $y \in B$ will be observed at the output once $x$ was transmitted.
Let $\msgSet$ be a finite index set of messages. Any pair $(\detEncoder,\detDecoder)$ of (measurable) functions
\begin{equation}
	\detEncoder \colon \msgSet \to \mathcal{X}, \qquad \detDecoder \colon \mathcal{Y} \to \hat{\msgSet}
\end{equation}
with $\hat{\msgSet} \coloneqq \msgSet \cup \{\mathsf{e}\}$ is called a \emph{(deterministic) code} for $\channel^{0}$ with encoder $\detEncoder$ and decoder $\detDecoder$. Thereby, $\mathsf{e}$ denotes the event of a decoding failure. The image set $\detEncoder(\msgSet)$ is called a \emph{codebook}, and the preimage $\detDecoder^{-1}(\{ \msgR \})$ is the \emph{decoding region} of $\msgR \in \msgSet$. In generalization, and given that $(\mathcal{X}, \Sigma_{X})$ is a measurable space with $\sigma$-algebra $\Sigma_{X}$, any pair $(\randEncoder, \randDecoder)$ of probability kernels
\begin{equation}
	\randEncoder \colon \Sigma_{X} \times \msgSet \to [0,1], \qquad  \randDecoder \colon 2^{\hat{\msgSet}} \times \mathcal{Y} \to [0,1]
\end{equation}
where $2^{\hat{\msgSet}}$ denotes the power set of $\hat{\msgSet}$, is called a \emph{randomized code} for $\channel^{0}$ \cite[Def.~17.1]{polyanskiy2025information}. That is, for any set $A \in \Sigma_{X}$ of input symbols $\randEncoder(A \mid \msgR)$ is the probability that the encoder transmits any symbol $x \in A$ as representation of the message $\msgR \in \msgSet$. Similarly, $\randDecoder(\{\hat{\msgR}\} \mid y)$ is the probability that a received symbol $y \in \mathcal{Y}$ is decoded as $\hat{\msgR} \in \hat{\msgSet}$. A randomized code is equivalent to a deterministic code $(\detEncoder,\detDecoder)$ if and only if it has the form
\begin{align}
	&\randEncoder(A \mid \msgR) =  \; \delta_{\detEncoder(\msgR)}(A), & A \in \Sigma_{X}, \; \msgR \in \msgSet, \\
	&\randDecoder(B \mid y ) =  \delta_{\detDecoder(y)}(B), & B \in 2^{\hat{\msgSet}}, \; y \in \mathcal{Y} ,
\end{align}
where $\delta$ denotes the Dirac measure.

For a given channel $\channel^{0}$, any channel code $(\randEncoder, \randDecoder)$ induces yet another probability kernel $\indchannel^{0}$ from $\msgSet$ to $\hat{\msgSet}$ such that
\begin{align}
	\indchannel^{0}(B \mid \msgR) \coloneqq& \int_{\mathcal{X}} \int_{\mathcal{Y}} \randDecoder(B \mid y) \, \channel^{0}(\dd y \mid x ) \, \randEncoder( \dd x \mid \msgR ), \text{ or} \\
	\indchannel^{0}(B \mid \msgR) \coloneqq& \channel^{0}(\detDecoder^{-1}(B) \mid \detEncoder(\msgR))
\end{align}
for $B \in 2^{\hat{\msgSet}}$, $\msgR \in \msgSet$, where the second expression is simplified for a deterministic code $(\detEncoder,\detDecoder)$. If the code $(\randEncoder, \randDecoder)$ was used for the channel, then $\indchannel^{0}(B \mid \msgR)$ is the probability that some $\hat{\msgR} \in B$ is reconstructed when actually $\msgR$ was communicated. Based on the \emph{induced channel} $\indchannel^0$, the \emph{maximum probability of error}
\begin{equation}
	\fidelity_{e}[\randEncoder, \randDecoder] \coloneqq \max_{\msgR \in \msgSet} \indchannel^{0}(\{\msgR\}^c \mid \msgR)
	\label{eq:max-prob-error}
\end{equation}
is introduced as a \emph{fidelity criterion} for code performance evaluation.%
\footnote{Since the maximum probability of error depends on the channel $\channel^0$, it would be more accurate to write $P_{e}[\randEncoder, \randDecoder; \channel^0]$, but we drop the channel-dependence for brevity.}
Another fidelity criterion is the \emph{average probability of error}
\begin{equation}
	\overline{\fidelity}_{e}[\randEncoder, \randDecoder] \coloneqq \frac{1}{|\msgSet|}\sum_{\msgR \in \msgSet} \indchannel^{0}(\{\msgR\}^c \mid \msgR).
\end{equation}
We deliberately adopt the perspective that code performance criteria%
\footnote{Throughout, we use the term ``criterion'' in two ways: (i) to refer to complementary performance evaluation dimensions for codes (here: fidelity, efficiency and cost), and (ii) to refer to different ways a message-wise performance evaluation $\psi_{\msgR}[\randEncoder,\randDecoder]\in [0,\infty]$, $\msgR \in \msgSet$, can be used to define a performance evaluation for a code $(\randEncoder,\randDecoder)$, e.g., by taking the maximum or the average over $\msgSet$.}
should evaluate the code itself, not the code in combination with a particular statistical source.  Both criteria above are consistent with this view, since neither involves a prior distribution describing how likely particular messages are to be sent. Much of the information-theoretic literature instead models the message as a random variable, often uniformly distributed. We intentionally refrain from this description in order to separate code performance evaluation from statistical assumptions about the source.  This is a choice of interpretation rather than a mathematical distinction since the average probability of error coincides with the error probability for a uniformly distributed message, and in this sense it is naturally related to source-aware performance evaluations.

The standard scenario in discrete-time information theory is the transmission of finite length-$t$ ``blocks'' of symbols for $t \in \N$. For $t \in \T$ as a general time index, we define the input and output \emph{signal spaces}
\begin{equation}
	\mathcal{X}^{t} \subseteq \bigtimes_{s \in (0,t]} \mathcal{X}, \qquad
	\mathcal{Y}^{t} \subseteq \bigtimes_{s \in (0,t]} \mathcal{Y},
	\label{eq:cartesian-product-signal-spaces}
\end{equation}
as subsets of Cartesian products of the corresponding state spaces. We equip them with the $\sigma$-algebras $\Sigma_{X}^{t}$ and $\Sigma_{Y}^{t}$ generated by the evaluation maps $x^t \mapsto x^t(s)$ and $y^t \mapsto y^t(s)$, $s \in (0,t]$ as restrictions of the respective product $\sigma$-algebra. As a mild regularity assumption, we suppose that 
$(\mathcal{Y}^t, \Sigma_{Y}^{t})$ is a Borel space, see e.g.~\cite{kallenberg2002foundations}.%
\footnote{The Borel assumption is not required for $(\mathcal{X}^t, \Sigma_{X}^{t})$ for any result in this paper.}
In continuous time, examples are measurable subsets of the c\`adl\`ag space $D((0,t],\mathcal{Y})$, consisting of right-continuous functions $y^{t}\colon (0,t] \to \mathcal{Y}$ with left limits, and of the space $C((0,t],\R^{d})$ of continuous functions; for both, the evaluation $\sigma$-algebra is the usual Borel $\sigma$-algebra \cite[Thm.~12.5]{billingsley2013convergence}, \cite[Ch.~16]{kallenberg2002foundations}. In discrete time, $(0,t]$ is finite, and the full product spaces can be used. We omit further formal details here and point out throughout the manuscript where this regularity condition matters.

For $t \in \T$ let $\channel^{t}$ be a probability kernel from $\mathcal{X}^t$ to $\mathcal{Y}^t$. We refer to an arbitrary collection
\begin{equation}
	\channel \coloneqq (\channel^t)_{t \in \T}
\end{equation}
as a \emph{general channel} (for block transmission). Note that such general channels need not satisfy any temporal/causal consistency condition. In particular, for any $0<s<t$ the finite-transmission channels $\channel^s$ and $\channel^t$ can be completely unrelated. Further, the output $y^t \in \mathcal{Y}^t$ generated by the channel $\channel^t$ as a response to some $x^t \in \mathcal{X}^t$ need not respect causality either. That said, actual physical channel models $\channel^t$ do, of course, respect causality when generating $y^t$ from $x^t$. For the formal consistency condition specifying such causal channels we refer the reader to, e.g., \cite{mittelbach2018coding,kadota1972coding}.

A physical channel may have memory beyond a single transmission block. Its behavior may depend on past inputs (and, in non-causal models, future ones), including those sent in previous transmissions and in the gap intervals between them, as well as on a time-varying internal state. As in~\cite{verdu1994general}, we do not explicitly account for such channel states. Thus we actually consider the idealized case in which successive transmissions are statistically independent given their inputs, and the general channel $\channel$ itself does not change between them. This includes the following case.

Any unobserved conditions of a transmission take values in some space $\mathcal{U}$, are i.i.d. across successive length-$t$ transmissions and particularly independent of its input -- such as an initial channel state --, and follow a fixed (but typically unknown) distribution $\tilde{\Prob}^t$ that does not depend on the code. The channel $\channel^t$ is obtained by taking the expectation over these conditions, i.e.,
\begin{equation}
	\channel^t( \cdot \mid x^t) = \int \tilde{\channel}^t(\cdot \mid x^t, u) \, \tilde{\Prob}^t( \dd u),
\end{equation}
where $\tilde{\channel}^t(\cdot \mid x^t, u)$ describes a length-$t$ transmission under given conditions $u \in \mathcal{U}$. The resulting general channel $\channel$ is then a generalization of the averaged (or mixed) channels in~\cite{ahlswede1968weak,han2003information}, where the distribution $\tilde{\Prob}^t$ of the conditions does not depend on $t$.
This idealization makes each $\channel^t$ a reproducible statistic of the physical system that can in principle be estimated from repeated transmissions, even without knowledge of $\tilde{\Prob}^t$, so that the capacity of $\channel$ is a meaningful benchmark for the performance of actual codes. A worst-case treatment of the unobserved conditions instead leads to compound or arbitrarily varying channel models, which, as in~\cite{verdu1994general}, are outside the scope of this paper.

Now let $(\msgSet_{t})_{t \in \T}$ be a collection of finite index sets. Again, these indexed message sets are not required to satisfy any consistency relation. For any $t \in \T$ and finite $\msgSet_t$, we call $(\detEncoder_t,\detDecoder_t)$ with
\begin{equation}
	\detEncoder_t \colon \msgSet_t \to \mathcal{X}^t, \qquad \detDecoder_t \colon \mathcal{Y}^t \to \hat{\msgSet}_t
\end{equation}
a deterministic \emph{length-$t$ block code} for the channel $\channel^t$. Randomized block codes are specified analogously. The universal ``efficiency'' performance criterion considered for such block codes is the \emph{code rate}
\begin{equation}
	\RateCrit[\randEncoder_t,\randDecoder_t] \coloneqq \frac{1}{t} \log | \msgSet_{t}| ,
\end{equation}
which depends on the channel only via the blocklength specification $t \in \T$ and not on the particular channel statistics. Fidelity criteria like the maximum probability of error \eqref{eq:max-prob-error} for such block codes are evaluated with respect to the probability kernel $\indchannel^t$, induced by the code and $\channel^t$.

Typically, the generation and transmission of signals by an encoder are constrained by technical specifications and associated with energy expenditure. Such limitations and trade-offs in the operation of channel codes are usually formalized as cost constraints on the generation of codewords (or signals). In particular, a $\Sigma_{X}^{t}$-measurable function
\begin{equation}
	\costfun_{t} \colon \mathcal{X}^t \to [0, \infty]
\end{equation}
is called a \emph{cost function}, and $\costfun_{t}(x^t)$ is the cost of the signal $x^t \in \mathcal{X}^t$. Measurability is a requirement so that $\costfun_{t}$ can be treated as a random variable on $(\mathcal{X}^t, \Sigma_{X}^{t})$ later on. Ensuring the measurability of a cost function is particularly relevant in continuous time, where the index set $(0,t]$ in \eqref{eq:cartesian-product-signal-spaces} is uncountable. On the full Cartesian product space $\mathcal{X}^{(0,t]}$, the product $\sigma$-algebra $\Sigma_{X}^{\otimes (0,t]}$ only contains events that are determined by the values at countably many time instants; see e.g.~\cite[Thm.~14.12(i)]{klenke2020ProbabilityTheory}.
For example, assume continuous time and consider a cost function of the form
\begin{equation}
	\costfun_{t}(x^t) = \sup_{s \in (0,t]} \costfun_{0} \bigl( x^{t}(s) \bigr)
\end{equation}
with a continuous state-cost function $\costfun_{0}\colon \mathcal{X} \to [0,\infty)$, e.g., $\costfun_{0}(x) = |x|$, or $\costfun_{0}(x) = |x|^2$ with $\mathcal{X} \subseteq \R^d$ and Euclidean norm. On $(\mathcal{X}^{(0,t]},\Sigma_{X}^{\otimes (0,t]})$ the function $\costfun_t$ is in general not measurable, since it depends on the values at all time instants. On the spaces of continuous or c\`adl\`ag functions, however, it is measurable.%
\footnote{If $\costfun_0$ is continuous and $x^t$ is continuous or c\`adl\`ag, then $s \mapsto \costfun_0 \bigl( x^t(s) \bigr)$ is c\`adl\`ag. Hence, the supremum equals the supremum over the countably many time instants $s \in \bigl( (0,t] \cap \mathbb{Q} \bigr) \cup \{t\}$, which makes $\costfun_t$ measurable. This follows from the regularity of the signals and does not require the Borel space property.}
The issue of the measurability of cost functions in continuous time was also addressed in~\cite{mittelbach2018coding,kadota1972coding}.

In the literature, cost functions are often renormalized by the blocklength $t$ to describe a ``cost per symbol'' in discrete time or a ``cost rate'' or ``time-averaged cost'' in continuous time. Such renormalizations can be useful for the asymptotic analysis of block codes if the cost accumulates over the transmission interval, e.g., for the integral cost
\begin{equation}
	\costfun_t(x^t) = \int_{0}^{t} \costfun_0\bigl(x^t(s)\bigr) \, \dd s,
\end{equation}
which grows linearly in $t$ for signals with a non-vanishing time-averaged state cost. Where needed, we assume that the renormalization is already part of the definition of $\costfun_t$.

A cost function $\costfun_{t}$ on $\mathcal{X}^t$ can subsequently be used to define a cost criterion for the performance evaluation of channel codes. The maximum-cost criterion for a deterministic length-$t$ block code is defined as
\begin{equation}
	\costQ_{t}[f_t] \coloneqq \max_{\msgR \in \msgSet_{t}} \costfun_{t}(\detEncoder_{t}(\msgR)) .
\end{equation}
Evidently, this is a worst-case criterion. For a randomized block code we define the generalized maximum-cost criterion
\begin{equation}
	\costQ_{t}[\randEncoder_t] \coloneqq \max_{\msgR \in \msgSet_{t}} \; \; \randEncoder_{t}(\cdot \mid \msgR) \text{-} \esssup_{x^t} \costfun_{t}(x^t) .
	\label{eq:generalized-maximum-cost-criterion}
\end{equation}
It is apparent that $\costQ_{t}[\randEncoder_t]=\costQ_{t}[\detEncoder_t]$ if $\randEncoder_t$ is equivalent to $\detEncoder_t$. In the following we will focus on the maximum-cost criterion.

For a given pair of fidelity and cost criteria (here, maximum error and maximum cost), we classify codes by the performance they
guarantee, following a convention adopted from Ahlswede~\cite{ahlswede2006concepts}.
\begin{convention}
	Let $t \in \T$, $\msgB \in \N$, $\errorB \in [0,1]$, and $\costB \in [0,\infty]$.
	A (randomized) length-$t$ block code $(\randEncoder_t,\randDecoder_t)$ for $\channel^t$ is
	called an $(\msgB,t,\errorB,\costB)$-code if
	\begin{equation}
		|\msgSet_{t}| \geq \msgB, \qquad
		\fidelity_{e}[\randEncoder_t,\randDecoder_t] \leq \errorB, \qquad \text{and} \qquad
		\costQ_{t}[\randEncoder_t] \leq \costB .
	\end{equation}
	\label{conv:block-code-tuple}
\end{convention}
In words, an $(\msgB,t,\errorB,\costB)$-code performs at least as well as required: it carries at least $\msgB$ messages, its maximum probability of error is at most $\errorB$, and its maximum cost is at most $\costB$. This convention is convenient because these requirements are monotone: every $(\msgB,t,\errorB,\costB)$-code is also an $(\msgB',t,\errorB',\costB')$-code whenever $\msgB' \leq \msgB$, $\errorB' \geq \errorB$, and $\costB' \geq \costB$. Hence, existence results remain valid under weaker requirements, and quantities such as the maximum code size
\begin{equation}
	\msgB^{*}(t,\errorB,\costB) \coloneqq \max\{ \msgB \mid \text{an $(\msgB,t,\errorB,\costB)$-code exists}\}
    \label{eq:one-shot-epsilon-capacity}
\end{equation}
of block codes with $\fidelity_e \leq \errorB$ and $\costQ_{t} \leq \costB$ are well defined without further adjustment even if, for instance, there is no code with exactly $\fidelity_{e} = \errorB$. Other authors \cite{coverthomas2006,verdu1994general,han2003information,polyanskiy2025information,csiszar2011information} use different conventions, in which some or all of the inequalities are replaced by equalities.%
\footnote{Sequence-based achievability definitions, as presented in this manuscript, are generally independent of the specific convention, but the kind of achievability definition presented in, e.g., \cite{ahlswede2006concepts,verdu1994general,csiszar2011information} should be treated with care under other conventions.}

Before continuing the general discussion, we examine what the maximum-cost criterion \eqref{eq:generalized-maximum-cost-criterion} means for randomized encoders. Motivated by molecular communication, we discuss this using continuous Poisson processes as an example. Let $\mathcal{I}^t$ denote the space of c\`agl\`ad functions from $(0,t]$ to the finite state space $\mathcal{A} = \{0 = A_0 < A_1 < \dots < A_L\}$, $L \in \N$. For each message $m \in \msgSet_t$, let the encoder select a time-varying intensity $\lambda_m \in \mathcal{I}^t$ that deterministically encodes the message. The intensity modulates an inhomogeneous Poisson process. For classical Poisson-type channels, $\mathcal{X}^t=\mathcal{I}^t$ such that the intensities are the channel input and the Poisson arrival times are the output signal \cite{kabanov1978capacity,davis1980capacity,wyner1988capacity}. Consequently, cost functions are defined on $\mathcal{I}^t$, e.g., the peak intensity $\costfun_t(\lambda) = \sup_{s \in (0,t]} \lambda(s)$ or the time-averaged intensity $\costfun_t(\lambda) = \frac{1}{t}\int_0^t \lambda(s)\,\dd s$. Now let $\mathcal{X}^t$ be the c\`adl\`ag space on $\N$, restricted to counting trajectories and $\channel^t$ be a channel taking counting trajectories as input. Then, the concatenation of $\channel^t$ with the Poisson-generated signal yields a channel with input space $\mathcal{I}^t$ for which above cost functions can also be used. In this case we may think of the Poisson process as a randomized interface to the general channel.

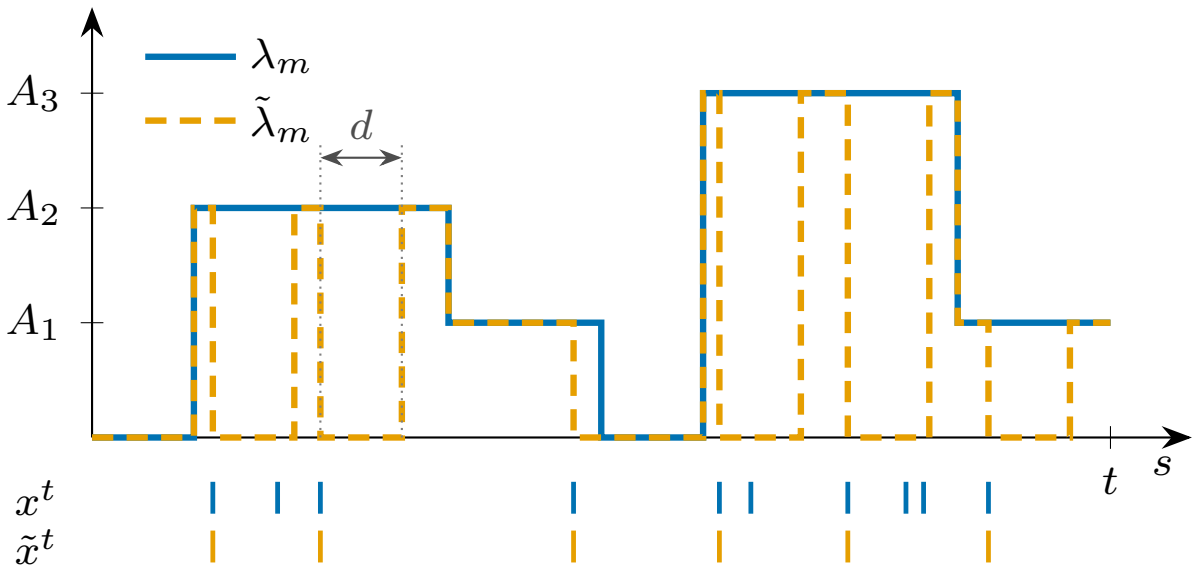
\begin{figure}[!t]
	\centering
	\begin{tikzpicture}
		\begin{axis}[
			capcostfig,
			height=0.5\columnwidth,
			xmin=0, xmax=10.8, ymin=0, ymax=3.0,
			xtick={10},
			xticklabels={$t$},
			ytick={0.8,1.6,2.4},
			yticklabels={$A_1$, $A_2$, $A_3$},
			xlabel={$s$},
			x label style={at={(axis description cs:1,0)}, anchor=north east},
			]
			\addlegendimage{au}\addlegendentry{$\lambda_m$}
			\addlegendimage{u}\addlegendentry{$\tilde{\lambda}_m$}
			\addplot[au, const plot, forget plot] coordinates
			{(0,0) (1,1.6) (3.5,0.8) (5,0) (6,2.4) (8.5,0.8) (10,0.8)};
			\addplot[u, const plot, forget plot] coordinates
			{(0,0) (1,1.6) (1.186,0) (1.986,1.6) (2.242,0) (3.042,1.6) (3.5,0.8)
				(4.728,0) (6,2.4) (6.16,0) (6.96,2.4) (7.421,0) (8.221,2.4)
				(8.5,0.8) (8.802,0) (9.602,0.8) (10,0.8)};
			\draw[{Stealth[length=1.5mm]}-{Stealth[length=1.5mm]}, black!70]
			(axis cs:2.242,1.95) -- node[above, font=\footnotesize] {$d$} (axis cs:3.042,1.95);
			\draw[densely dotted, black!50] (axis cs:2.242,0) -- (axis cs:2.242,2.05);
			\draw[densely dotted, black!50] (axis cs:3.042,0) -- (axis cs:3.042,2.05);
			\addplot[only marks, mark=|, mark size=3pt, mark options={line width=0.9pt},
			color=cbblue, forget plot] coordinates
			{(1.186,-0.42) (1.822,-0.42) (2.242,-0.42) (4.728,-0.42) (6.16,-0.42)
				(6.469,-0.42) (7.421,-0.42) (7.992,-0.42) (8.165,-0.42) (8.802,-0.42)};
			\addplot[only marks, mark=|, mark size=3pt, mark options={line width=0.9pt},
			color=cborange, forget plot] coordinates
			{(1.186,-0.76) (2.242,-0.76) (4.728,-0.76) (6.16,-0.76) (7.421,-0.76) (8.802,-0.76)};
			\node[anchor=east, font=\footnotesize] at (axis cs:-0.15,-0.42) {$x^t$};
			\node[anchor=east, font=\footnotesize] at (axis cs:-0.15,-0.76) {$\tilde{x}^t$};
		\end{axis}
	\end{tikzpicture}
	\caption{Example intensity $\lambda_m$ (blue, solid) with a realization $x^t$ of the Poisson counts (blue marks), and the intensity $\tilde{\lambda}_m$ (orange, dashed) with the retained counts $\tilde{x}^t$ (orange marks) under a nonparalyzable dead time $d$. Every count within the duration $d$ after the last retained count is erased, so that $\tilde{\lambda}_m$ vanishes for the duration $d$ after each release and follows $\lambda_m$ otherwise. The number of Poisson counts in $(0,t]$ has unbounded support, whereas at most $\lceil t/d \rceil$ counts occur when a nonparalyzable dead time is included.}
	\label{fig:counting-encoder}
\end{figure}

Since $\int_0^t \lambda(s)\,\dd s$ is the expected number of counts in $(0,t]$ of the inhomogeneous Poisson process with intensity $\lambda$, the time-averaged intensity is the conditional expectation of the normalized total count $x^t(t)/t$ of the counting trajectory $x^t$, given the intensity $\lambda$. Hence, if the Poisson process with intensity $\lambda_m$ was instead regarded as a randomized encoding $\randEncoder_t(\cdot \mid \msgR )$ whose signals are counting trajectories, the time-averaged intensity constraint would correspond to the maximum over messages of the expected cost of the cost function $\costfun'_t(x^t) = x^t(t)/t$, which is distinct from the essential supremum in \eqref{eq:generalized-maximum-cost-criterion}. Consequently, from a code design perspective it would be wrong to interpret the inhomogeneous Poisson process as a randomized encoder with cost function $\costfun'_t$ on $\mathcal{X}^t$ under the criterion \eqref{eq:generalized-maximum-cost-criterion}, but it can be correctly interpreted as a randomized interface of a deterministic encoder on the space of time-varying intensities $\mathcal{I}^t$ with time-averaged intensity cost.

By contrast, in molecular communication a fixed cost $\kappa > 0$ may be incurred by an individual reaction or release events, which motivates the cost function $\costfun_t(x^t) = \kappa\, x^t(t)/t$ on $\mathcal{X}^t$. Since $x^t(t)$ is Poisson distributed under $\randEncoder_t(\cdot \mid m)$, its essential supremum is infinite for every message with a nonzero intensity $\lambda_m$, and so is \eqref{eq:generalized-maximum-cost-criterion}. Consequently, for every finite $\costB$, all messages of an $(\msgB,t,\errorB,\costB)$-code with such an encoder are confined to the zero intensity and are thus indistinguishable.

To obtain a randomized encoder that is admissible under finite bounds on the maximum cost, we introduce a nonparalyzable dead time $d > 0$. The Poisson counts follow the random intensity process $\tilde{\lambda}_m$, which coincides with $\lambda_m$ except that it vanishes for the duration $d$ after each count, as illustrated in Fig.~\ref{fig:counting-encoder}. Equivalently, every count within the duration $d$ after the last retained count is erased. Since retained counts are separated by more than $d$,
\begin{equation}
	\randEncoder_t(\cdot \mid m)\text{-}\esssup_{x^t} \costfun_t(x^t) = \frac{\kappa\, n_d(\lambda_m)}{t} \leq \frac{\kappa \lceil t/d \rceil}{t},
\end{equation}
where $n_d(\lambda)$ is the maximal number of points in $\{s \in (0,t] \mid \lambda(s) > 0\}$ with mutual distances larger than $d$. This maximum cost corresponds to an energy budget that must cover the worst case and depends on each message only through the support of its intensity.

The discussion shows that the generalization of cost criteria to randomized encoders is not canonical. A maximum expected-cost criterion reproduces the time-averaged intensity constraint, whereas the maximum-cost criterion \eqref{eq:generalized-maximum-cost-criterion} excludes Poisson encoders and becomes finite only under mechanisms that bound the number of events, such as dead times. We further emphasize that the design space for randomized encoders is strictly larger, as nonparalyzable dead times are merely one instance of a counting process that almost surely has bounded trajectories on finite intervals. In molecular communication, randomization is often dictated by physics or chemistry rather than signal design. Thus, the interpretation of a randomized interface is usually more appropriate.

\subsection{Operational $\errorB$-achievability and domains of admissibility and feasibility}
\noindent
The performance criteria introduced above apply to individual length-$t$ block codes for
$\channel^t$. By contrast, achievability and capacity are notions that describe attainable
performance levels for $\T$-indexed families of codes $(\randEncoder_t, \randDecoder_t)_{t \in \T}$
for a general channel $\channel = (\channel^t)_{t \in \T}$. To clarify the concept of
achievability, we first introduce a corresponding notion for a single blocklength.

\begin{definition}[Block-achievability] \label{def:block-achievability}
	Let $t \in \T$, $\CodeRate, \costB \geq 0$, and let $\channel^t$ be a channel from
	$\mathcal{X}^t$ to $\mathcal{Y}^t$. For $\errorB \in [0,1)$, the pair $(\CodeRate, \costB)$
	is called \emph{$\errorB$-block-achievable} for $\channel^t$ if a
	$(e^{\CodeRate t}, t, \errorB, \costB)$-code exists.
\end{definition}

Achievability is thus a binary classification of performance values $(\CodeRate, \costB)$ based on the existence of a code that performs at least as well as these values and meets the fidelity requirement specified by $\errorB$. Convention~\ref{conv:block-code-tuple} already provides the corresponding ``at least as well'' statements for each criterion. The maximum of $\errorB$-block-achievable rates is essentially equivalent to \eqref{eq:one-shot-epsilon-capacity} and the one-shot $\errorB$-capacity \cite{costa2010oneshot}. For a general channel, achievability refers to entire families of codes, so these statements have to be extended from a single blocklength to sufficiently many blocklengths $t \in \T$. This extension is not unique. The variants found in the literature differ in two related aspects. First, a requirement can be pessimistic, i.e., there exists $t_0 > 0$ such that it holds for all $t \geq t_0$, or optimistic, i.e., for every $t_0 > 0$ there exists $t \geq t_0$ for which it holds; for ``pessimistic'' and ``optimistic'' capacities, these attributes refer to all criteria jointly~\cite[p.~645]{ahlswede2006concepts}. Second, a pessimistic requirement can be imposed uniformly for all $t > 0$, asymptotically uniformly for all $t \geq t_0$ with some $t_0 > 0$, or asymptotically, such that only its limit behavior as $t \to \infty$ matters; the latter two variants also have optimistic counterparts.%
\footnote{Consider a larger-is-better criterion $L_t$ with target value $\ell$, such as the code rate. The uniform requirement reads $L_t \geq \ell$ for all $t > 0$. The asymptotically uniform requirement reads: there exists $t_0 > 0$ such that $L_t \geq \ell$ for all $t \geq t_0$. The asymptotic requirement reads: for every $\delta > 0$ there exists $t_0 > 0$ such that $L_t \geq \ell - \delta$ for all $t \geq t_0$, which is equivalent to $\liminf_{t \to \infty} L_t \geq \ell$. In the optimistic counterparts, ``there exists $t_0 > 0$ such that \ldots{} for all $t \geq t_0$'' is replaced by ``for every $t_0 > 0$ there exists $t \geq t_0$ such that \ldots''. The optimistic asymptotically uniform requirement thus reads: for every $t_0 > 0$ there exists $t \geq t_0$ such that $L_t \geq \ell$. The optimistic asymptotic requirement reads: for every $\delta > 0$ and every $t_0 > 0$ there exists $t \geq t_0$ such that $L_t \geq \ell - \delta$, which is equivalent to $\limsup_{t \to \infty} L_t \geq \ell$. The uniform requirement has no optimistic counterpart, since it does not involve $t_0$. For a smaller-is-better criterion, such as the error probability or the cost, $L_t \geq \ell$ and $L_t \geq \ell - \delta$ are replaced by $L_t \leq \ell$ and $L_t \leq \ell + \delta$, respectively, so that the pessimistic and optimistic asymptotic requirements become $\limsup_{t \to \infty} L_t \leq \ell$ and $\liminf_{t \to \infty} L_t \leq \ell$, respectively. When several criteria are required jointly, pessimistic requirements can simply be combined by taking the largest $t_0$, whereas optimistic requirements have to hold for the same $t \geq t_0$. Only definitions that postulate the existence of codes satisfying all criteria within a single quantifier statement, as in~\cite{verdu1994general,ahlswede2006concepts,csiszar2011information}, ensure this automatically.}
In any case, the definition of achievability for $\T$-indexed code families should reflect the intended use of the communication system, a requirement that becomes particularly important in the non-standard settings covered by the general channel model \cite{ahlswede2006concepts}. We adopt a pessimistic definition in which fidelity and rate are required asymptotically, and we compare all three variants of cost constraints given the maximum-cost criterion and a fixed family of cost functions $(\costfun_t)_{t \in \T}$.
\begin{definition}[Achievability]
	Let $\channel$ be a general channel, $\CodeRate, \costB \in [0,\infty)$, and
	$\sigma \in \{\mathrm{u}, \mathrm{au}, \mathrm{a}\}$. For $\errorB \in [0,1)$, the pair
	$(\CodeRate, \costB)$ is called \emph{$\errorB$-achievable} for $\channel$ under the cost
	constraint~$\sigma$ if there exists a family $(\randEncoder_{t}, \randDecoder_{t})_{t \in \T}$ of
	codes with $(\randEncoder_{t}, \randDecoder_{t})$ a
	$(\msgB_{t}, t, \errorB_{t}, \costB_{t})$-code for all $t \in \T$ such that
	\begin{equation}
		\liminf_{t \to \infty} \frac{1}{t} \log \msgB_{t} \geq \CodeRate, \qquad
		\limsup_{t \to \infty} \errorB_{t} \leq \errorB,
		\label{eq:asymptotic-rate-error-constraints-achievability}
	\end{equation}
	and such that the costs satisfy the uniform, asymptotically uniform, or asymptotic
	constraint
	\begin{equation}
		\begin{aligned}
			&\sup_{t > 0} \costB_{t} \leq \costB
			&&(\sigma = \mathrm{u}), \\
			&\sup_{t \geq t_0} \costB_{t} \leq \costB \text{ for some } t_0 > 0
			&&(\sigma = \mathrm{au}), \\
			&\limsup_{t \to \infty} \costB_{t} \leq \costB
			&&(\sigma = \mathrm{a}).
		\end{aligned}
	\end{equation}
	The pair $(\CodeRate, \costB)$ is called \emph{achievable} under the cost
	constraint~$\sigma$ if it is $\errorB$-achievable under~$\sigma$ for every
	$\errorB \in (0,1)$.
	\label{def:achievability}
\end{definition}
By using the following notation, several arguments in this paper can be formulated without treating each cost constraint separately. For $\costB \in [0,\infty]$ let $\mathcal{G}^{\sigma}(\costB) \subseteq [0,\infty]^{\T}$ denote the set of all collections $(\costB_t)_{t \in \T}$ that satisfy the respective constraint condition $\sigma \in \{ \mathrm{u}, \mathrm{au}, \mathrm{a}\}$.

Under the uniform cost constraint and assuming $\T=\N$, Definition \ref{def:achievability} is essentially equivalent to \cite[Def.~3.6.3]{han2003information}. The validity of the uniform cost constraint implies the asymptotically uniform one, which in turn implies the asymptotic one.

Based on these notions of achievability, the $\errorB$-capacity, $\errorB \in [0,1)$, and the capacity at cost $\costB$ under the cost constraint $\sigma$ are defined as
\begin{align}
	\Capacity_{\errorB}^{\sigma}(\costB) &\coloneqq
	\sup \{ \CodeRate \in [0,\infty) \mid (\CodeRate, \costB) \text{ is $\errorB$-achiev. under } \sigma \}, \\
	\Capacity^{\sigma}(\costB) &\coloneqq
	\sup \{ \CodeRate \in [0,\infty) \mid (\CodeRate, \costB) \text{ is achiev. under } \sigma \},
\end{align}
respectively.%
\footnote{The pessimistic $\errorB$-capacity need not satisfy the weak converse. It does, however, always satisfy the so-called occasional converse \cite[p.~653]{ahlswede2006concepts}. For instance, for the asymptotic cost constraint it reads: for every $\CodeRate>\Capacity^{\mathrm{a}}_{\errorB}(\costB)$ there exist $\errorB'\in(\errorB,1)$ and $\costB'>\costB$ such that for every $t_0\in\T$ there is some $t\geq t_0$ for which no $\bigl(\lceil e^{t\CodeRate}\rceil,t,\errorB',\costB'\bigr)$-code exists. The weak converse would instead require that no such code exists for any $t\geq t_0$, for some $t_0\in\T$.}
Exchanging the roles of rate and cost, we call
\begin{align}
	\Floor_{\errorB}^{\sigma}(\CodeRate) &\coloneqq
	\inf \{ \costB \in [0,\infty) \mid (\CodeRate, \costB) \text{ is $\errorB$-achiev. under } \sigma \}, \\
	\Floor^{\sigma}(\CodeRate) &\coloneqq
	\inf \{ \costB \in [0,\infty) \mid (\CodeRate, \costB) \text{ is achievable under } \sigma \}
\end{align}
the $\errorB$-cost floor and the cost floor at rate $\CodeRate$, respectively, where the symbol $\Floor$ alludes to the interpretation of cost as energy. We choose the term ``cost floor'' in analogy to business economics, where it is understood as the absolute minimum expense required to deliver a service. Capacity and cost floor functions are well defined only where the sets in their definitions are non-empty, which leads to the cost-admissibility and rate-feasibility domains
\begin{align}
	\Cdomain^{\sigma} &\coloneqq
	\{ \costB \mid \exists \CodeRate < \infty \; \text{ s.t. } (\CodeRate, \costB) \text{ is achievable under } \sigma \}, \\
	\Fdomain_{\errorB}^{\sigma} &\coloneqq
	\{ \CodeRate \mid \exists \costB < \infty \; \text{ s.t. } (\CodeRate, \costB) \text{ is $\errorB$-achievable under } \sigma \}, \\
	\Fdomain^{\sigma} &\coloneqq
	\{ \CodeRate \mid \exists \costB < \infty \; \text{ s.t. } (\CodeRate, \costB) \text{ is achievable under } \sigma \}.
\end{align}
 We call the cost bounds in $\Cdomain^{\sigma}$ \emph{admissible} and the rates in $\Fdomain_{\errorB}^{\sigma}$ \emph{$\errorB$-feasible} under $\sigma$. That is, under~$\sigma$, $\Cdomain^{\sigma}$ is the projection of the set of achievable pairs onto the cost axis, and $\Fdomain_{\errorB}^{\sigma}$ is the projection of the set of $\errorB$-achievable pairs onto the rate axis. Notice that non-admissibility differs from zero capacity. For $\costB \in \Cdomain^{\sigma}$, $\Capacity^{\sigma}(\costB) = 0$ means that only rate zero is achievable, whereas for $\costB \notin \Cdomain^{\sigma}$, no code family satisfies the cost constraint at all. Similarly, for $\CodeRate \in \Fdomain_{\errorB}^{\sigma}$, $\Floor_{\errorB}^{\sigma}(\CodeRate) = 0$ means that the rate $\CodeRate$ is $\errorB$-achievable at arbitrarily small cost, whereas for $\CodeRate \notin \Fdomain_{\errorB}^{\sigma}$, the rate $\CodeRate$ is not $\errorB$-achievable at any finite cost. In particular, $\Capacity_{\errorB}^{\sigma}$ may take the value $\infty$, whereas $\Floor_{\errorB}^{\sigma}$ is finite on its domain because a rate that is not $\errorB$-achievable at any finite cost lies outside $\Fdomain_{\errorB}^{\sigma}$ rather than having an infinite cost floor.

By the inequalities in \eqref{eq:asymptotic-rate-error-constraints-achievability} and the cost constraints, $\errorB$-achievability of $(\CodeRate,\costB)$ is preserved when $\CodeRate$ is decreased, or when $\costB$ or $\errorB$ is increased. The map $\errorB \mapsto \Capacity_{\errorB}^{\sigma}(\costB)$ is hence non-decreasing, which implies the well-known relation
\begin{equation}
	\Capacity^{\sigma}(\costB) = \inf_{\errorB \in (0,1)} \Capacity_{\errorB}^{\sigma}(\costB)
	= \lim_{\errorB \searrow 0} \Capacity_{\errorB}^{\sigma}(\costB).
\end{equation}
As noted in~\cite{verdu1994general}, under the asymptotic fidelity criterion $\limsup_{t\to\infty}\errorB_t \le \errorB$ the map $\errorB \mapsto \Capacity^{\sigma}_\errorB(\costB)$ is right-continuous, and hence $\Capacity^{\sigma}(\costB) = \Capacity^{\sigma}_0(\costB)$, since $0$-achievability does not require zero-error codes for any finite $t$. The conventional notion of zero-error capacity instead requires the asymptotically uniform criterion, $\errorB_t = 0$ for all large $t$, under which $\Capacity^{\sigma}_0(\costB)$ may be strictly smaller than $\Capacity^{\sigma}(\costB)$. The following lemma gathers such right-continuity properties for capacities, cost floors and rate-feasibility domains. Its proof is provided in the Appendix.

\begin{lemma}[$\errorB$-right-continuity]
	Let $\sigma\in\{\mathrm u,\mathrm{au},\mathrm a\}$, $\errorB\in[0,1)$, and $\CodeRate,\costB\in[0,\infty)$.
	\begin{enumerate}
		\item[(a)] The pair $(\CodeRate,\costB)$ is $\errorB$-achievable under~$\sigma$ if and only if it is $\errorB'$-achievable under~$\sigma$ for every $\errorB'\in(\errorB,1)$. In particular,
        \begin{itemize}
            \item[(i)] for every $\errorB' \in (\errorB,1)$, we have $\Fdomain^{\sigma}_{\errorB} \subseteq \Fdomain^{\sigma}_{\errorB'}$ and $\Floor^{\sigma}_{\errorB'}(\CodeRate) \leq \Floor^{\sigma}_{\errorB}(\CodeRate)$ for all $\CodeRate \in \Fdomain^{\sigma}_{\errorB}$, and
            \item[(ii)] $(\CodeRate,\costB)$ is achievable under~$\sigma$ if and only if it is $0$-achievable under~$\sigma$, so that $\Capacity^{\sigma}=\Capacity_0^{\sigma}$, $\Fdomain^{\sigma}=\Fdomain_0^{\sigma}$, and $\Floor^{\sigma}=\Floor_0^{\sigma}$.
        \end{itemize}
		\item[(b)] For every $\costB\in\Cdomain^{\sigma}$, $\Capacity_{\errorB}^{\sigma}(\costB)=\lim_{\errorB'\downarrow\errorB}\Capacity_{\errorB'}^{\sigma}(\costB)$.
		\item[(c)] We have
		\begin{equation}
			\Fdomain_{\errorB}^{\sigma}=\Bigl\{\CodeRate\in\bigcap_{\errorB'\in(\errorB,1)}\Fdomain_{\errorB'}^{\sigma}\Bigm|\lim_{\errorB'\downarrow\errorB}\Floor_{\errorB'}^{\sigma}(\CodeRate)<\infty\Bigr\},
		\end{equation}
		and $\Floor_{\errorB}^{\sigma}(\CodeRate)=\lim_{\errorB'\downarrow\errorB}\Floor_{\errorB'}^{\sigma}(\CodeRate)$ for all $\CodeRate\in\Fdomain_{\errorB}^{\sigma}$.
	\end{enumerate}
	\label{lem:right-continuity}
\end{lemma}

The remainder of this section discusses the cost-admissibility domain $\Cdomain^{\sigma}$ and $\errorB$-capacities, while deferring the discussion of rate-feasibility domains $\Fdomain^{\sigma}_{\errorB}$ and $\errorB$-cost floors to Sec. \ref{sec:duality}.

The domain $\Cdomain^{\sigma}$ does not depend on $\errorB$ because of a simple code: For a single message, $\msgSet_t = \{1\}$, and any signal $x^t \in \mathcal{X}^t$, the code
\begin{equation}
	f_t(1) = x^t, \qquad g_t(y^t) = 1 \quad \text{for all } y^t \in \mathcal{Y}^t,
\end{equation}
never fails and is thus a $(1, t, 0, \phi_t(x^t))$-code.

\begin{lemma}[Equivalent cost-admissibility conditions]
	Let $\costB \in [0,\infty)$. The following are equivalent:
	\begin{enumerate}
		\item[(i)] There exist $\errorB\in[0,1)$ and $\CodeRate\in[0,\infty)$ such that $(\CodeRate,\costB)$ is $\errorB$-achievable under~$\sigma$.
		\item[(ii)] $(0,\costB)$ is $\errorB$-achievable under~$\sigma$ for every $\errorB\in[0,1)$.
		\item[(iii)] There exist signals $x^t\in\mathcal X^t$, $t\in\T$, such that the cost sequence $(\costfun_t(x^t))_{t\in\T}$ satisfies the cost constraint~$\sigma$ with bound~$\costB$.
	\end{enumerate}
	In particular, $\costB\in\Cdomain^\sigma$ if and only if (iii) holds, so that $\Cdomain^\sigma$ does not depend on the channel~$\channel$.
    \label{lem:cost-admissibility}
\end{lemma}
\begin{IEEEproof}
	(i)$\Rightarrow$(iii): By (i) exists a family $(\randEncoder_t,\randDecoder_t)_{t\in\T}$ of $(\msgB_t,t,\errorB_t,\costB_t)$-codes satisfying the prescribed conditions. Fix some $\msgR \in \msgSet$. Cost criterion \eqref{eq:generalized-maximum-cost-criterion} implies $\randEncoder_t(\{x^t \mid\costfun_t(x^t)\le\costB_t\}\mid\msgR)>0$ for any $t\in\T$, so this set is non-empty and we choose some $x^t$ from it. Since $\costfun_t(x^t)\le\costB_t$ for all $t\in\T$, the sequence $(\costfun_t(x^t))_{t\in\T}$ satisfies~$\sigma$ with bound~$\costB$.\\
	(iii)$\Rightarrow$(ii): The simple one-message codes with codewords $x^t$ are $(1,t,0,\costfun_t(x^t))$-codes. Their rate is zero, their error is zero for all $t$, and their costs satisfy~$\sigma$ by assumption.\\
	(ii)$\Rightarrow$(i): Take $\CodeRate=0$.
\end{IEEEproof}
It immediately follows that $\Cdomain^{\sigma}$ is the common domain of $\Capacity_{\errorB}^{\sigma}$ and $\Capacity^{\sigma}$, i.e.,
\begin{equation}
	\Capacity_{\errorB}^{\sigma} \colon \Cdomain^{\sigma} \to [0,\infty]
\end{equation}
is well-defined for all $\errorB \in [0,1)$. To make the domains more explicit, we introduce the \emph{minimal block cost}
\begin{equation}
	\underline{\costfun}_t \coloneqq \inf_{x^t\in\mathcal X^t}\costfun_t(x^t)\in[0,\infty]
    \label{eq:minimal-block-cost}
\end{equation}
for $t \in \T$ and the values
\begin{equation}
    \costB^{\mathrm{a}} \coloneqq \limsup_{t\to\infty} \, \underline{\costfun}_t, \qquad \text{and} \qquad \costB^{\mathrm{u}} \coloneqq \sup_{t\in\T} \, \underline{\costfun}_t .
    \label{eq:cost-admissibility-bounds}
\end{equation}

\begin{proposition}[Cost-admissibility intervals]~\\
	We have $\Cdomain^{\mathrm u}\subseteq\Cdomain^{\mathrm{au}}\subseteq\Cdomain^{\mathrm a}$, and
	\begin{align}
		&\Cdomain^{\mathrm a} = [\costB^{\mathrm{a}},\infty), \label{eq:cdomain-a}\\
		(\costB^{\mathrm{a}},\infty) \subseteq\; &\Cdomain^{\mathrm{au}} \subseteq [\costB^{\mathrm{a}},\infty), \label{eq:cdomain-au}\\
		(\costB^{\mathrm{u}},\infty) \subseteq\; &\Cdomain^{\mathrm{u}} \subseteq [\costB^{\mathrm{u}},\infty). \label{eq:cdomain-u}
	\end{align}
    Moreover, the following holds:
    \begin{itemize}
        \item[(a)] If the infimum in \eqref{eq:minimal-block-cost} is attained for every $t\in\T$, then $\Cdomain^{\mathrm u}=[\costB^{\mathrm{u}},\infty)$.
        \item[(b)] If $\sup_{t\ge t_0}\underline{\costfun}_t>\costB^{\mathrm{a}}$ for all $t_0\in\T$, then $\Cdomain^{\mathrm{au}}=(\costB^{\mathrm{a}},\infty)$. If instead $\sup_{t\ge t_0}\underline{\costfun}_t=\costB^{\mathrm{a}}$ for some $t_0\in\T$ and the infimum in \eqref{eq:minimal-block-cost} is attained for every $t\ge t_0$, then $\Cdomain^{\mathrm{au}}=[\costB^{\mathrm{a}},\infty)$.
    \end{itemize}
	\label{prop:cost-admissibility-domains}
\end{proposition}
The proof is given in the Appendix. Finally, the capacity-cost functions satisfy the following continuity properties and interrelations between different cost constraints $\sigma$.

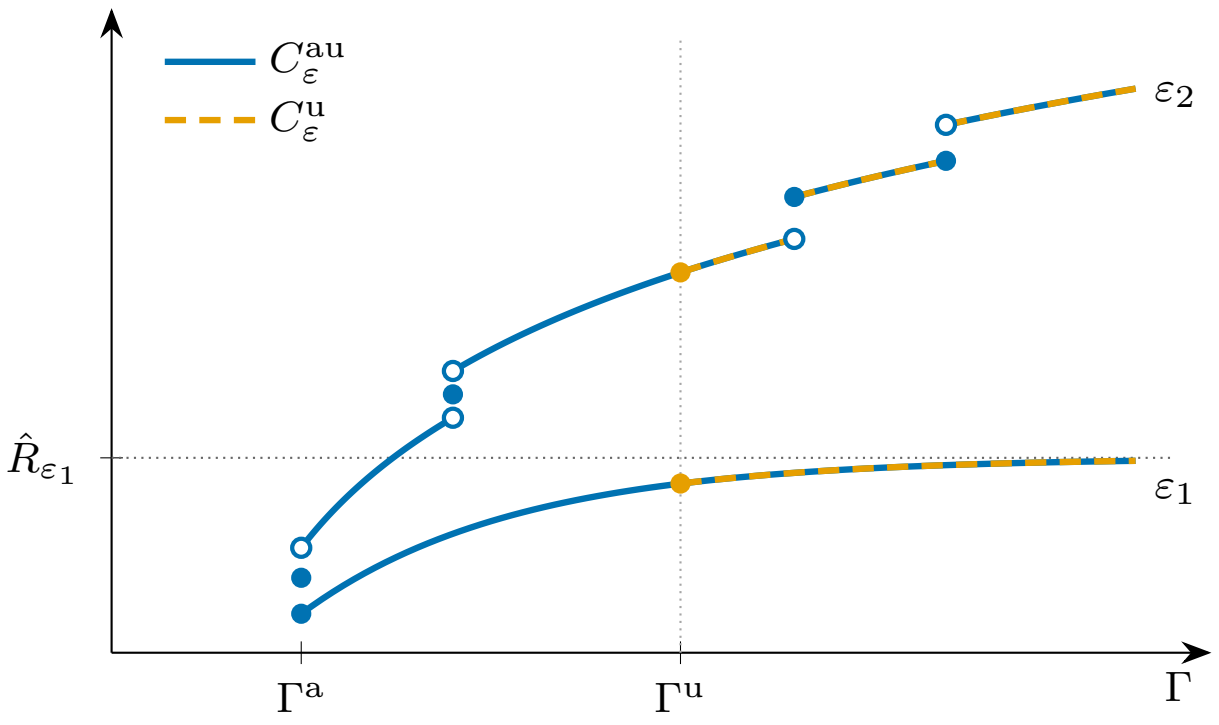
\begin{figure}[!t]
  \centering
  \begin{tikzpicture}
    \begin{axis}[
      capcostfig,
      xmin=0, xmax=5.8, ymin=0, ymax=2.15,
      xtick={1,3},
      xticklabels={$\costB^{\mathrm{a}}$, $\costB^{\mathrm{u}}$},
      ytick={0.65},
      yticklabels={$\hat{\CodeRate}_{\errorB_1}$},
      xlabel={$\costB$},
      x label style={at={(axis description cs:1,0)}, anchor=north east},
    ]
      \addlegendimage{au}\addlegendentry{$\Capacity^{\mathrm{au}}_{\errorB}$}
      \addlegendimage{u}\addlegendentry{$\Capacity^{\mathrm{u}}_{\errorB}$}

      \draw[densely dotted, black!60] (axis cs:0,0.65) -- (axis cs:5.6,0.65);
      \draw[densely dotted, black!35] (axis cs:3,0) -- (axis cs:3,2.05);

      \addplot[au, forget plot, domain=1:1.8, samples=40] {capbase(x)};
      \addplot[au, forget plot, domain=1.8:3.6, samples=40] {capbase(x)+0.156};
      \addplot[au, forget plot, domain=3.6:4.4, samples=30] {capbase(x)+0.296};
      \addplot[au, forget plot, domain=4.4:5.4, samples=30] {capbase(x)+0.416};
      \addplot[au, forget plot, domain=1:5.4, samples=80] {capbdd(x)};

      \addplot[u, forget plot, domain=3:3.6, samples=20] {capbase(x)+0.156};
      \addplot[u, forget plot, domain=3.6:4.4, samples=20] {capbase(x)+0.296};
      \addplot[u, forget plot, domain=4.4:5.4, samples=20] {capbase(x)+0.416};
      \addplot[u, forget plot, domain=3:5.4, samples=40] {capbdd(x)};

      \addplot[openpt, forget plot] coordinates
        {(1,0.35) (1.8,0.7837) (1.8,0.9397) (3.6,1.3801) (4.4,1.7606)};
      \addplot[fullpt, forget plot] coordinates
        {(1,0.25) (1.8,0.8617) (3.6,1.5201) (4.4,1.6406) (1,0.13)};
      \addplot[fullptu, forget plot] coordinates {(3,1.2685) (3,0.5643)};

      \node[anchor=west] at (axis cs:5.4,1.86) {$\errorB_2$};
      \node[anchor=north west] at (axis cs:5.4,0.64) {$\errorB_1$};
    \end{axis}
  \end{tikzpicture}
  \caption{Illustration of $\errorB$-capacity--cost functions for the different cost constraints and two error bounds $\errorB_1 < \errorB_2$ in $[0,1)$, assuming $\Cdomain^{\mathrm{au}} = [\costB^{\mathrm{a}},\infty)$ and $\Cdomain^{\mathrm{u}} = [\costB^{\mathrm{u}},\infty)$. The capacity--cost functions are non-decreasing in the error bound. $\Capacity^{\mathrm{au}}_{\errorB}$ (blue, solid) may have discontinuities, as shown for $\errorB_2$. Filled dots mark function values, and open dots exclude one-sided continuity. $\Capacity^{\mathrm{u}}_{\errorB}$ (orange, dashed) equals $\Capacity^{\mathrm{au}}_{\errorB}$ for $\costB \geq \costB^{\mathrm{u}}$. $\Capacity^{\mathrm{a}}_{\errorB}$ is the right-continuous version of $\Capacity^{\mathrm{au}}_{\errorB}$ and is therefore not shown explicitly. The bounded case, with limit $\hat{\CodeRate}_{\errorB_1}$, and the unbounded case are assigned to the two error bounds for illustration.}
  \label{fig:capacity-curves}
\end{figure}

\begin{proposition}[Continuity properties and cross-relations] ~\\
	Let $\errorB\in[0,1)$. Then:
	\begin{enumerate}
		\item[(i)] For $\sigma\in\{\mathrm u,\mathrm{au},\mathrm a\}$, $\Capacity^{\sigma}_{\errorB}$ is non-decreasing on $\Cdomain^{\sigma}$ and has at most countably many discontinuity points.
		\item[(ii)] $\Capacity^{\mathrm a}_{\errorB}$ is right-continuous on $\Cdomain^{\mathrm a}$.
		\item[(iii)] $\Capacity^{\mathrm u}_{\errorB}(\costB)=\Capacity^{\mathrm{au}}_{\errorB}(\costB)$ for all $\costB\in\Cdomain^{\mathrm u}$.
		\item[(iv)] $\Capacity^{\mathrm au}_{\errorB}$ has left and right limits at every $\costB>\inf\Cdomain^{\mathrm{au}}$ such that
		\begin{equation*}
			\Capacity^{\mathrm a}_{\errorB}(\costB-)=\Capacity^{\mathrm{au}}_{\errorB}(\costB-)\le\Capacity^{\mathrm{au}}_{\errorB}(\costB)\le\Capacity^{\mathrm{au}}_{\errorB}(\costB+)=\Capacity^{\mathrm a}_{\errorB}(\costB).
		\end{equation*}
		  In particular, $\Capacity^{\mathrm{au}}_{\errorB}$ and $\Capacity^{\mathrm a}_{\errorB}$ coincide at every continuity point of $\Capacity^{\mathrm a}_{\errorB}$ in $\Cdomain^{\mathrm{au}}$.
	\end{enumerate}
	\label{prop:constraint-comparison}
\end{proposition}
A proof is given in the Appendix. The discussed properties and cross-relation of $\errorB$-capacity--cost functions for different cost constraints are illustrated in Figure \ref{fig:capacity-curves}. The main difference between these curves are differing cost-admissibility intervals between the uniform and the asymptotic constraints whenever $\costB^{\mathrm{u}} < \costB^{\mathrm{u}}$. We give an example, how this case may arise in practice.

Consider a time-averaged cost function $\costfun_t(x^t) = \frac{1}{t}\int_0^t \costfun_0\bigl(s, x^t(s)\bigr)\,\dd s$ with a time-varying state cost exhibiting an initial (power-up) phase such that
\begin{equation}
    \min_{x \in \mathcal{X}} \costfun_0(s,x) = 
    \begin{cases}
         p_{\mathrm{i}} &\text{if } s \leq \tau,\\
         p_{\mathrm{f}} &\text{if } s > \tau,
    \end{cases}
\end{equation}
where $0 \leq p_{\mathrm{f}} < p_{\mathrm{i}}$ and $\tau > 0$. Then the infimum in \eqref{eq:minimal-block-cost} is attained for every $t \in \T$, and
\begin{equation}
	\underline{\costfun}_t =
	\begin{cases}
		p_{\mathrm{i}} & \text{if } t \leq \tau,\\
		p_{\mathrm{f}} + (p_{\mathrm{i}} - p_{\mathrm{f}})\,\tau/t & \text{if } t > \tau.
	\end{cases}
\end{equation}
Hence, $\costB^{\mathrm{u}} = p_{\mathrm{i}}$ and $\Cdomain^{\mathrm{u}} = [p_{\mathrm{i}},\infty)$ by Proposition~\ref{prop:cost-admissibility-domains}(a). That is, the uniform constraint ties the cost bound to the initial phase, although the time-averaged cost of long blocks approaches $p_{\mathrm{f}}$. Moreover, $\costB^{\mathrm{a}} = p_{\mathrm{f}}$ and $\Cdomain^{\mathrm{a}} = [p_{\mathrm{f}},\infty)$, whereas $\Cdomain^{\mathrm{au}} = (p_{\mathrm{f}},\infty)$ is open by Proposition~\ref{prop:cost-admissibility-domains}(b), since $\sup_{t \geq t_0} \underline{\costfun}_t = \underline{\costfun}_{t_0} > p_{\mathrm{f}}$ for all $t_0 \in \T$. At $\costB = p_{\mathrm{f}}$, only the asymptotic constraint is admissible, and $\Capacity^{\mathrm{a}}_{\errorB}(p_{\mathrm{f}}) = \Capacity^{\mathrm{au}}_{\errorB}(p_{\mathrm{f}} +)$ follows as in the proof of Proposition~\ref{prop:constraint-comparison}(iv).

\section{$\errorB$-capacity theorems under different cost constraints} \label{sec:eps-capacity}
\noindent
Channel coding theorems generally establish equality between the operational capacity -- the supremum of achievable code rates -- and the information capacity, which is the supremum of an information functional over probability distributions.

\subsection{Information functionals}
\noindent
For any $t \in \T$ we denote by $\pSet(\mathcal{X}^t)$ the set of probability measures on $(\mathcal{X}^t, \Sigma_{X}^{t})$. We generally refer to any $\mu^X_t \in \pSet(\mathcal{X}^t)$ as \emph{auxiliary input distribution} to emphasize that it is not an operational object like the code $(\randEncoder_t, \randDecoder_t)$. Given some $\mu^X_t \in \pSet(\mathcal{X}^t)$ we further define the auxiliary output distribution
\begin{equation}
    \mu^{Y}_t (B) \coloneqq \int_{\mathcal{X}^t} \channel^t(B \mid x) \; \mu^{X}_t(\dd x), \qquad B \in \Sigma_{Y}^t ,
\end{equation}
on $(\mathcal{Y}^t, \Sigma_{Y}^{t})$ and the joint and product auxiliary distribution
\begin{align}
    &\mu^{XY}_{t} (C) \coloneqq \int_{\mathcal{X}^t} \channel^t(C_x \mid x) \; \mu^{X}_t(\dd x), & C \in \Sigma_{X}^{t} \otimes \Sigma_{Y}^{t}, \\
    &\mu^{X \times Y}_{t}(A \times B) \coloneqq \mu^{X}_t(A) \, \mu^{Y}_t(B), & A \in \Sigma_{X}^{t}, B \in \Sigma_{Y}^{t} ,
\end{align}
on $(\mathcal{X}^t \times \mathcal{Y}^t, \Sigma_{X}^{t} \otimes \Sigma_{Y}^{t})$, where $C_x \coloneqq \{y \in \mathcal{Y}^t \mid (x,y) \in C\}$ is a slice of $C$ for any $x \in \mathcal{X}^t$.

Since $(\mathcal{Y}^t, \Sigma_{Y}^{t})$ is a Borel space, for any $\mu^X_t \in \pSet(\mathcal{X}^t)$ exists a set $N \in \Sigma_{X}^{t} \otimes \Sigma_{Y}^{t}$ and a  $\Sigma_{X}^{t} \otimes \Sigma_{Y}^{t}$-measurable function $h_t \colon \mathcal{X}^t \times \mathcal{Y}^t \to [0,\infty)$ such that $\mu^Y_t (N_x)=0$  for all $x \in \mathcal{X}^t$ with $N_x \coloneqq \{y \in \mathcal{Y}^t \mid (x,y) \in N\}$, and
\begin{equation}
    \channel^t(B \setminus N_x \mid x) = \int_{B} h_t(x, y^t) \; \mu^{Y}_t(\dd y^t).
\end{equation}
for all $B \in \Sigma_{Y}^t$.%
\footnote{This statement is a generalization of \cite[Thm.~2.10]{polyanskiy2025information} (Doob's version of the Radon-Nikodym theorem) to the case where $\channel^t(\cdot \mid x^t) \ll \mu^Y_t$ need not be satisfied for any $x^t \in \mathcal{X}^t$; cf. Lebesgue decomposition theorem \cite{klenke2020ProbabilityTheory}. As a consequence, we need not restrict our attention to auxiliary distributions $\{\mu^{X}_t \mid \channel^t(\cdot \mid x^t) \ll \mu^Y_t \}$. The statement can be verified with \cite[Thm.~1.28]{kallenberg2017random}. For every $x\in\mathcal X^t$, the set $N_x$ is unique $\channel^t(\cdot\mid x)$-almost surely, and the density $h_t(x,\cdot)$ is unique $\mu^Y_t$-almost surely.}
This implies $\mu_{t}^{X \times Y}(N) =0$ and
\begin{equation}
    \mu_{t}^{XY}(C \setminus N) = \int_{C} h_t(x^t, y^t) \; \mu_{t}^{X \times Y}(\dd x^t, \dd y^t)
    \label{eq:joint-Lebesgue-decomposition}
\end{equation}
for all $C \in \Sigma_{X}^{t} \otimes \Sigma_{Y}^{t}$. Informally, we refer to $h_t$ as the Radon-Nikodym derivative $\frac{\dd \mu^{XY}_{t}}{\dd \mu^{X \times Y}_{t}}$ (which is formally correct if $\mu^{XY}_{t} \ll \mu^{X \times Y}_{t}$, or equivalently $\mu^{XY}_{t}(N)=0$).
The \emph{(mutual) information density} $\MID_t \colon \mathcal{X}^t \times \mathcal{Y}^t \to [-\infty, \infty]$ of the pair $(\mu^X_t,\channel^t)$ is defined as
\begin{equation}
    \MID_t (x^t,y^t) \coloneqq
    \begin{cases}
        \log \bigl( h_t (x^t,y^t) \bigr) & \text{for } (x^t,y^t) \in N^c,\\
        \infty  & \text{for } (x^t,y^t) \in N
    \end{cases}
    \label{eq:def-MID}
\end{equation}
with the convention $\log 0 \coloneqq - \infty$. We refer to $\MID_t / t$ as the \emph{normalized information density}. The information density can be used to define a zoo of information functionals. For a fixed $\channel^t$,
\begin{equation}
    \I_{t}[\mu^{X}_t] \coloneqq \int_{\mathcal{X}^t \times \mathcal{Y}^t} \frac{1}{t} \MID_t (x^t,y^t) \; \mu_{t}^{XY}(\dd x^t, \dd y^t)
\end{equation}
is the \emph{normalized (mean) mutual information}, and we call
\begin{equation}
    \MIQ_{\errorB}[\mu^{X}_t] \coloneqq \sup \{ \alpha \in \R \mid \mu^{XY}_t ( \tfrac{1}{t} \MID_t \leq \alpha) \leq \errorB \}
    \label{eq:def-epsilon-information-quantile}
\end{equation}
the \emph{(mutual) information $\errorB$-quantile}, such that $\errorB \mapsto \MIQ_{\errorB}[\mu^{X}_t]$ is the upper quantile function of the normalized information density. Now let
\begin{equation}
    \bm{\mu}^{X} = (\mu^{X}_t)_{t \in \T} \in \bigtimes_{t \in \T} \pSet(\mathcal{X}^t)
\end{equation}
and fix the general channel $\channel$. We emphasize again that the auxiliary distributions in such a collection may be completely unrelated and should not be confused with a stochastic process. Then,
\begin{equation}
    \infIR_{\errorB}[\bm{\mu}^{X}] \coloneqq (\bm{\mu}^X, \errorB) \text{-} \liminf_{t \to \infty} \, \frac{1}{t} \MID_t
    \label{eq:def-epsilon-inf-information-rate}
\end{equation}
is the \emph{$\errorB$-inf-information rate} (cf. Eq. \eqref{eq:epsilon-liminf-in-probability}), which for $\errorB=0$ equals the
\begin{equation}
    \infIR[\bm{\mu}^{X}] \coloneqq \bm{\mu}^X \text{-} \liminf_{t \to \infty} \, \frac{1}{t} \MID_t
\end{equation}
is the \emph{inf-information rate}.

\subsection{$\errorB$-capacity theorems}
\noindent
The general formula for channel capacity was first proven in \cite{verdu1994general} without cost constraints under two conventional assumptions: (i) discrete time (ii) achievability under the use of deterministic codes $(\detEncoder_t ,\detDecoder_t)_{t \in \T}$ only. Further assuming (iii), an asymptotically uniform fidelity constraint $\sup_{t \geq t_0} \errorB_t \leq \errorB$ for some $t_0 \in \T$, Verd{\' u} and Han also established a coding theorem for the $\errorB$-capacity \cite[Thm.~6]{verdu1994general}. Their proof mainly relies on two ``reciprocal'' bounds on the maximum error probability of codes. For the direct (achievability) part of the coding theorem, Feinstein's lemma \cite{kadota1970generalization} constructs a deterministic code $(\detEncoder_t,\detDecoder_t)$ based on an auxiliary distribution $\mu^{X}_t$ and shows that an upper bound on the maximum error probability in terms of the information density is satisfied by this code. We will apply a slightly generalized version that is commonly attributed to Thomasian \cite{thomasian1961error}; see also \cite[Thm.~1]{polyanskiy2010thesis}.
\begin{lemma}[Feinstein lemma with signal constraint]
    Let $t \in \T$, $\mu^{X}_t \in \pSet(\mathcal{X}^t)$ and $\sigSp_t \in \Sigma_{X}^{t}$ with $\mu^{X}_{t}(\sigSp_t)>0$. For any $\msgB \in \N$ and $\gamma>0$ exists a deterministic code $(\detEncoder_t,\detDecoder_t)$ with $\msgB=|\msgSet_t|$ and codebook $\detEncoder_{t}(\msgSet_t) \subseteq \sigSp_t$ such that
    \begin{equation}
        \fidelity_{e} \leq \mu^{XY}_{t} \bigl( \tfrac{1}{t} \MID_t \leq \gamma + \tfrac{1}{t} \log \msgB \bigr) + e^{- \gamma t} +\mu^{X}_{t} \bigl( \sigSp_t^{c} \bigr).
        \label{eq:feinstein-restricted}
    \end{equation}
    Moreover, if the r.h.s. of \eqref{eq:feinstein-restricted} is strictly below 1, then exists such an encoder that is injective.
    \label{lem:feinstein-restricted}
\end{lemma}
The Verd{\' u}--Han bound \cite[Thm.~4]{verdu1994general} finds an auxiliary distribution $\mu^{X}_t$ for every deterministic code $(\detEncoder_t,\detDecoder_t)$ and gives a probabilistic lower bound on the average probability of error. We generalize the bound to randomized codes. Let $\codeR_t \coloneqq (\randEncoder_t,\randDecoder_t)$, $t \in \T$, be a randomized code. We call the mixture distribution
\begin{equation}
    \mu^{\codeR}_{t} \coloneqq \frac{1}{|\msgSet_t|} \sum_{\msgR \in \msgSet_t} \randEncoder_t(\cdot \mid \msgR) \in \pSet(\mathcal{X}^t)
    \label{eq:def-code-induced-input-distribution}
\end{equation}
the auxiliary \emph{input distribution induced by the code $\codeR_t$}.

\begin{theorem}[Verd{\' u}--Han bound for randomized codes]
    Let $t \in \T$, $\msgB \in \N$, $\errorB \in [0,1]$ and $\codeR_t$ be a randomized code with $|\msgSet_t| \geq \msgB$ and $\fidelity_{e}[\codeR_t] \leq \errorB$ (or $\overline{\fidelity}_{e}[\codeR_t] \leq \errorB$). Then,
\begin{equation}
    \errorB \geq \mu^{XY}_{t} \bigl( \tfrac{1}{t} \MID_t \leq \tfrac{1}{t} \log \msgB - \gamma \bigr) - e^{- \gamma t}
\end{equation}
for $\mu^{X}_t = \mu^{\codeR}_{t}$ and any $\gamma>0$.
\label{thm:verdu-han-randomized}
\end{theorem}
Although Theorem \ref{thm:verdu-han-randomized} technically follows as a corollary of the meta-converse bound \cite[Thm.~26, Sec.~III-G]{ppv2010finite}, which already includes randomized codes, we give a self-contained measure-theoretic proof along the line of arguments in the original version \cite[Thm.~4]{verdu1994general} for deterministic codes.
\begin{IEEEproof}
    Denote $K \coloneqq |\msgSet_t|$, $\beta \coloneqq e^{- \gamma t}$ and
    \begin{align}
        L \coloneqq& \{ (x^t,y^t) \mid \tfrac{1}{t} \MID_t(x^t,y^t) \leq \tfrac{1}{t} \log K - \gamma \} \\
        \supseteq& \{ (x^t,y^t) \mid \tfrac{1}{t} \MID_t(x^t,y^t) \leq \tfrac{1}{t} \log \msgB - \gamma \}.
    \end{align}
    It suffices to show $\mu^{XY}_{t}(L) \leq \errorB + \beta$.
    
    We consider the set $N \in \Sigma_{X}^t \otimes \Sigma_{Y}^{t}$ with $\mu^{X \times Y}_t(N)=0$ such that by \eqref{eq:joint-Lebesgue-decomposition} and \eqref{eq:def-MID}, any set $C \in \Sigma_{X}^t \otimes \Sigma_{Y}^{t}$ satisfies
    \begin{equation}
        \mu^{XY}_{t}(C \setminus N) = \int_{C \setminus N} e^{\MID_t} \; \dd \mu^{X \times Y}_{t} .
        \label{eq:exponential-information-expectation}
    \end{equation}
    Note that $L \cap N = \emptyset$, since $\MID_t = \infty$ on $N$, and
    $$L = \{ (x^t,y^t) \mid e^{\MID_t(x^t,y^t)} \leq K \beta \} .$$ 

    Let $\mathbbm{k} \coloneqq \randEncoder_t \otimes \channel^t$ with kernel product notation $\otimes$ such that $\mathbbm{k}$ is a probability kernel from $\msgSet_t$ to $\mathcal{X}^t \times \mathcal{Y}^t$; see e.g. \cite{klenke2020ProbabilityTheory}. For brevity, we abuse notation and write $\mathbbm{k}_{\msgR} = \mathbbm{k}(\cdot \mid\msgR)$ for any $\msgR \in \msgSet_t$. For any $\msgR \in \msgSet_t$ we have $\randEncoder_t(\cdot \mid \msgR) \ll \mu^{X}_t$ and
    \begin{equation}
        K \mu^{X}_t(A) = \sum_{\msgR'} \randEncoder_t(A \mid \msgR') \geq \randEncoder_t(A \mid \msgR).
    \end{equation}
    for all $A \in \Sigma_{X}^t$. Consequently, there exists a density $r_{\msgR} \colon \mathcal{X}^t \to [0,K]$ such that
    \begin{equation}
        \randEncoder_t(A \mid \msgR) = \int_{A} r_{\msgR}(x^t) \; \mu^{X}_t (\dd x^t). 
    \end{equation}
    In turn, for any $C \in \Sigma_{X}^t \otimes \Sigma_{Y}^{t}$,
    \begin{equation}
        \mathbbm{k}_{\msgR}(C) = \int_{C} r_{\msgR}(x^t) \; \mu^{XY}_{t}(\dd x^t, \dd y^t).
    \end{equation}
    Thus, for every measurable function $w \colon \mathcal{X}^t \times \mathcal{Y}^t$ we have
    \begin{equation}
        \begin{split}
            \int_{L} w \; \dd \mathbbm{k}_{\msgR} =& \int_{L} w r_{\msgR} e^{\MID_t} \; \dd \mu^{X \times Y} \\
            \leq& K \beta \int_{\mathcal{X}^t \times \mathcal{Y}^t} w r_{\msgR} \; \dd \mu^{X \times Y} \\
            =& K \beta \int_{\mathcal{Y}^t} \int_{\mathcal{X}^t} w \; \dd \randEncoder(\cdot \mid \msgR) \; \dd \mu^{Y} .
        \end{split}
        \label{eq:han-verdu-bound-proof-inequality-w}
    \end{equation}
    Splitting $1 = \randDecoder( \{ \msgR \}^c \mid y^t) + \randDecoder( \{ \msgR \} \mid y^t)$ arbitrary $y^t$ and applying \eqref{eq:han-verdu-bound-proof-inequality-w} with $w(x^t,y^t) = \randDecoder( \{ \msgR \} \mid y^t)$ yields
    \begin{align}
        \mu^{XY}_{t}(L) =& \frac{1}{K} \sum_{\msgR} \mathbbm{k}_{\msgR}(L) \\
        =& \frac{1}{K} \sum_{\msgR} \int_{L} \randDecoder( \{ \msgR \}^c \mid y^t) \; \mathbbm{k}_{\msgR}(\dd x^t, \dd y^t) \\
        &+ \frac{1}{K} \sum_{\msgR} \int_{L} \randDecoder( \{ \msgR \} \mid y^t) \; \mathbbm{k}_{\msgR}(\dd x^t, \dd y^t) \\
        \leq& \frac{1}{K} \sum_{\msgR} \indchannel^t( \{ \msgR \}^c \mid \msgR ) \\
        &+ \beta \sum_{\msgR} \int_{\mathcal{Y}^t} \randDecoder( \{ \msgR \} \mid y^t) \; \mu^{Y}_{t}(\dd y^t) \\
        \leq& \errorB + \beta ,
    \end{align}
    where we used $\sum_{\msgR} \randDecoder( \{ \msgR \} \mid y^t) \leq 1$ for the last inequality.
\end{IEEEproof}
The Verd{\' u}--Han bound replaces the use of Fano's inequality in the proof of the converse part of the channel coding theorem for general channels, where the classical Fano-bound is no longer tight \cite{verdu1994general}.

To include uniform cost constraints into the direct and converse part Han simply replaced $\mathcal{X}^t$ with the constrained signal set
\begin{equation}
    \sigSp_t(\costB) \coloneqq \{ x^t \in \mathcal{X}^t \mid \costfun_t(x^t) \leq \costB \}
\end{equation}
for all $t \in \T$ \cite[p.~226]{han2003information}.  We have $\sigSp_t(\costB) \in \Sigma_{X}^{t}$ since $\costfun_t$ is a measurable function. Han also noticed that there is a bijection between probability measures on $(\sigSp_t(\costB), \Sigma_{X}^{t}|_{\sigSp_t(\costB)})$, where $\Sigma_{X}^{t}|_{\sigSp_t(\costB)} \coloneqq \{ A \cap \sigSp_t(\costB) \mid A \in \Sigma_{X}^{t} \}$ is the trace $\sigma$-algebra, and the subset
\begin{equation}
    \{ \mu^{X}_{t} \in \pSet(\mathcal{X}^t) \mid \mu^{X}_{t} (\sigSp_t (\costB)) =1 \} \subseteq \pSet(\mathcal{X}^t).
\end{equation}
For any $\costB \in [0,\infty]$ we formally identify $\pSet\bigl(\sigSp_t(\costB_t) \bigr) \subseteq \pSet(\mathcal{X}^t)$ with the subset of $\pSet(\mathcal{X}^t)$ instead of the probability measures on $\sigSp_t(\costB)$. Accordingly, for any collection $(\costB_t)_{t \in \T} \in [0,\infty]^{\T}$,
\begin{equation}
   \bigtimes_{t \in T} \pSet\bigl(\sigSp_t(\costB_t) \bigr) \subseteq \bigtimes_{t \in T} \pSet(\mathcal{X}^t) .
\end{equation}
Now note that
\begin{equation}
    \mu_t \in \pSet\bigl(\sigSp_t(\costB_t) \bigr) \quad \Longleftrightarrow \quad \mu_t \text{-} \esssup_{x^t} \costfun_t(x^t) \leq \costB_t.
\end{equation}
By \eqref{eq:generalized-maximum-cost-criterion} this yields
\begin{equation}
     \costQ_{t}[\randEncoder_t] \leq \costB_t \; \; \Longleftrightarrow \; \; \randEncoder_t(\cdot \mid \msgR) \in \pSet\bigl(\sigSp_t(\costB_t) \bigr) \text{ for all } \msgR \in \msgSet_t .
     \label{eq:criterion-and-encoder-distribution-space}
\end{equation}
In analogy to the cost criterion $\costQ_t$ we refer to
\begin{equation}
    \costK[\mu^X_t] \coloneqq \mu^X_t \text{-} \esssup_{x^t} \costfun_t(x^t)
\end{equation}
as the \emph{cost functional} on $\pSet(\mathcal{X}^t)$. We will see in the following that this cost functional accurately translates the maximum-cost criterion from the space of code collections to the space of auxiliary input distributions. Even further, we will show in Sec. \ref{sec:duality} that this functional gives rise to an ``$\errorB$-cost floor theorem'', which is dual to the $\errorB$-capacity theorem. In particular,
\begin{equation}
    \pSet\bigl(\sigSp_t(\costB_t) \bigr) = \{\mu^{X}_t \in \pSet(\mathcal{X}^t) \mid \costK[\mu^X_t] \leq \costB_t \},
    \label{eq:restricted-block-input-probability-and-cost-functional}
\end{equation}
and since $\delta_{x^t} \in \pSet(\mathcal{X}^t)$ for any $x^t \in \mathcal{X}^t$ we have the relation
\begin{equation}
    \underline{\costfun}_t = \inf_{\mu^{X}_t \in \pSet(\mathcal{X}^t)} \costK[\mu^{X}_t]
    \label{eq:minimal-block-cost-costK}
\end{equation}
with the minimal block cost \eqref{eq:minimal-block-cost}.
The following lemmata -- particularly their forward implications -- are key to generalize the converse theorem to different cost constraints.
\begin{lemma}
    Let $\costB \geq 0$ and $\codeR_t =(\randEncoder_t,\randDecoder_t)$ be a code for $\channel^t$. Then
    \begin{equation}
        \costQ_t[\randEncoder_t] \leq \costB \quad \Longleftrightarrow \quad \costK[\mu^{\codeR}_t] \leq \costB .
    \end{equation}
    \label{lem:cost-constraint-induced-distribution-timepoint-0}
\end{lemma}
\begin{IEEEproof}
    $\frac{1}{|\msgSet_t|} \sum_{\msgR} \randEncoder_t(\costfun_t \leq \costB \mid \msgR) =1$ if and only if $\randEncoder_t(\costfun_t \leq \costB \mid \msgR) =1$ for all $\msgR \in \msgSet_t$.
\end{IEEEproof}

The following is straight-forward.
\begin{lemma}
    A collection of codes $(\randEncoder_t,\randDecoder_t)_{t \in \T}$ for $\channel$ satisfies the cost constraint $\sigma$ with bound $\costB \geq 0$ if and only if there exists $(\costB_t)_{t \in \T} \in \mathcal{G}^{\sigma}(\costB)$ such that for all $t \in \T$
    \begin{equation}
        \costK[\mu^{\codeR}_t] \leq \costB_t
    \end{equation}
    (or, equivalently, $\detEncoder_t(\msgSet_t) \subseteq \sigSp_t(\costB_t)$ if $\randEncoder_t$ is deterministic).
    \label{lem:cost-constraint-induced-distribution-timepoint}
\end{lemma}
For collections $\bm{\mu}^X$ we hence define the spaces
\begin{equation}
    \searchSp^{\sigma} (\costB) \coloneqq \bigcup_{(\costB_t)_{t \in \T} \in \mathcal{G}^{\sigma}(\costB)} \, \bigtimes_{t \in \T} \pSet\bigl(\sigSp_t(\costB_t) \bigr),
    \label{eq:def-distribution-search-spaces}
\end{equation}
which implies the following by definition and Lemma \ref{lem:cost-constraint-induced-distribution-timepoint}.
\begin{corollary}[Induced input distribution]
    A collection of codes $(\codeR_t)_{t \in \T}$ for $\channel$ satisfies the cost constraint $\sigma$ with bound $\costB \geq 0$ if and only if
    \begin{equation}
        \bm{\mu}^{\codeR} \coloneqq (\mu_t^{\codeR})_{t \in \T} \in \searchSp^{\sigma} (\costB) .
    \end{equation}
    Moreover, $\costB \in \Cdomain^\sigma$ if and only if $\searchSp^{\sigma}(\costB) \neq \emptyset$.
    \label{cor:cost-constraint-induced-distribution}
\end{corollary}
\begin{IEEEproof}
    Assume $\bm{\mu}^{X} \in \searchSp^{\sigma}(\costB)$. Then exists $(\costB_t)_{t \in \T} \in \mathcal{G}^{\sigma}(\costB)$ such that $\mu^{X}_t \in \pSet\bigl(\sigSp_t(\costB_t) \bigr)$. For all $t \in \T$ set $\msgSet_t = \{1\}$, $\randEncoder_t(\cdot \mid 1) = \mu^{X}_t$ and $\detDecoder_t(y^t) =1$ for all $y^t \in \mathcal{Y}^t$. By \eqref{eq:criterion-and-encoder-distribution-space} this code satisfies the cost constraint $\sigma$ for $\costB$. Hence, $\costB \in \Cdomain^\sigma$.
\end{IEEEproof}
The last statement in Corollary \ref{cor:cost-constraint-induced-distribution} can be rephrased as ``operational admissibility is equivalent to probabilistic admissibility'', i.e.,
\begin{equation}
    \Cdomain^\sigma = \{ \costB \in [0,\infty) \mid \searchSp^{\sigma}(\costB) \neq \emptyset \} .
    \label{eq:cost-admissibility-pSet-relation}
\end{equation}
For the different cost constraints, \eqref{eq:def-distribution-search-spaces} can be simplified to
\begin{align}
    \searchSp^{\mathrm{u}} (\costB) =& \bigtimes_{t \in \T} \pSet\bigl(\sigSp_t(\costB) \bigr) = \biggl\{ \bm{\mu}^X \mid \sup_{t \in \T} \costK[\mu^{X}_t] \leq \costB \biggr\}, \\
    \searchSp^{\mathrm{au}} (\costB) =& \bigcup_{t_0 \in \T} \biggl[ \bigtimes_{s < t_0} \pSet(\mathcal{X}^s) \times \bigtimes_{t \geq t_0} \pSet\bigl(\sigSp_t(\costB) \bigr) \biggr] , \\
    \searchSp^{\mathrm{a}} (\costB) =& \bigcap_{\eta > 0}\bigcup_{t_0 \in \T} \biggl[ \bigtimes_{s < t_0} \pSet(\mathcal{X}^s) \times \bigtimes_{t \geq t_0} \pSet\bigl(\sigSp_t(\costB + \eta) \bigr) \biggr] \\
    =& \biggl\{ \bm{\mu}^X \mid \limsup_{t \to \infty} \costK[\mu^{X}_t] \leq \costB \biggr\} .
\end{align}

The following capacity theorem extends Han's \cite[Thm.~3.6.1]{han2003information} from uniform cost constraints, discrete time and deterministic codes to potentially non-uniform cost constraints in discrete and continuous time, including randomized codes.
\begin{theorem}[$\errorB$-capacity with cost constraints and randomized codes]
    Let $\sigma \in \{ \mathrm{u}, \mathrm{au}, \mathrm{a}\}$, $\costB \in \Cdomain^{\sigma}$, $\errorB \in [0,1)$ and $\channel$ be a general channel. Then,
	\begin{equation}
		\Capacity^{\sigma}_{\errorB}(\costB) = \sup_{\bm{\mu}^X \in \searchSp^{\sigma}(\costB)} \infIR_{\errorB}[\bm{\mu}^X]
	\end{equation}
    with $\searchSp^{\sigma}(\costB) \neq \emptyset$.
	Moreover, $\Capacity^{\sigma}_{\errorB}$ equals the $\errorB$-capacity under restriction of $\errorB$-achievability to only deterministic codes.
	\label{thm:epsilon-capacity-formula-randomized}
\end{theorem}
Although the proof essentially follows that of \cite[Thm.~6]{verdu1994general}, we present it here to explicitly illustrate all generalizations. We write $\Capacity^{\sigma}_{\errorB, \mathrm{det}}$ for the operational capacity allowing only deterministic codes. Since deterministic codes are a subclass of randomized codes, $\Capacity^{\sigma}_{\errorB, \mathrm{det}} (\costB) \leq \Capacity^{\sigma}_{\errorB}(\costB)$. The admissibility set $\Cdomain^{\sigma}$ equally applies to deterministic codes by the simple code construction in the proof of Lemma \ref{lem:cost-admissibility}. Theorem \ref{thm:epsilon-capacity-formula-randomized} is then directly implied by the following two lemmata. Within the proofs we denote $F_{t}(\alpha) \coloneqq \mu^{XY}_t(\tfrac{1}{t} \MID_t \leq \alpha)$, $\alpha \in \R$, for brevity.
\begin{lemma}[Direct part]
    Let $\sigma \in \{ \mathrm{u}, \mathrm{au}, \mathrm{a}\}$, $\costB \in \Cdomain^{\sigma}$, $\errorB \in [0,1)$ and $\channel$ be a general channel. Then,
    \begin{equation}
		\Capacity^{\sigma}_{\errorB, \mathrm{det}}(\costB) \geq \sup_{\bm{\mu}^X \in \searchSp^{\sigma}(\costB)} \infIR_{\errorB}[\bm{\mu}^X] .
	\end{equation}
    \label{lem:direct-part}
\end{lemma}

\begin{IEEEproof}
    By Corollary \ref{cor:cost-constraint-induced-distribution} for  $\costB \in \Cdomain^\sigma$, we fix $\bm{\mu}^X \in \searchSp^{\sigma}(\costB) \neq \emptyset$ arbitrarily. If $\infIR_{\errorB}[\bm{\mu}^X] \leq 0$, then there is nothing to show since $\Capacity^{\sigma}_{\errorB, \mathrm{det}}(\costB) \geq 0$. So we assume $\infIR_{\errorB}[\bm{\mu}^X]>0$. If $\infIR_{\errorB}[\bm{\mu}^X] < \infty$, set $\CodeRate \coloneqq \infIR_{\errorB}[\bm{\mu}^X]$, otherwise fix some arbitrary $\CodeRate \in (0,\infty)$. In both cases $0 < \CodeRate \leq \infIR_{\errorB}[\bm{\mu}^X]$, and by \eqref{eq:def-epsilon-inf-information-rate} for every $\alpha < \CodeRate$ it holds $\limsup_{t \to \infty} F_{t}(\alpha) \leq \errorB$. Notice that then exists $(\costB_t)_{t \in \T} \in \mathcal{G}^{\sigma}(\costB)$ such that for all $t \in \T$ we have $\costK_t[\mu^{X}_t] \leq \costB_t$ or, equivalently, $\mu^{X}_t \in\pSet(\sigSp_{t}(\costB_t))$. We fix this sequence throughout.
    It suffices to show that $\CodeRate$ is (deterministically) $\errorB$-achievable under cost constraint $\sigma$, i.e., $R \leq \Capacity^{\sigma}_{\errorB, \mathrm{det}}(\costB)$ by the definition of capacity. Then the claim follows by the arbitrariness of $\bm{\mu}^X \in \searchSp^{\sigma}(\costB)$.

    Let $\delta \in (0, R)$ arbitrary. We need to find a collection $(\detEncoder_t, \detDecoder_t)_{t \in \T}$ of deterministic $(\msgB_t,t,\errorB_t,\costB_t)$-codes such that (i) there is a $t_0 \in \T$ such that $\frac{1}{t} \log \msgB_t \geq \CodeRate - \delta$ for all $t \geq t_0$, and (ii)  $\limsup_{t \to \infty} \errorB_t \leq \errorB$. This code collection satisfies the cost constraint $\sigma$.

    We first construct a collection $(\msgB_t)_{t \in \T}$ such that for some $t_0 \in \T$ it is ``well behaved'' for all $t \geq t_0$. Denote $\gamma \coloneqq \delta/2$, let $t \in \T$ and set $\msgB_t = \lceil e^{t( \CodeRate- \delta)} \rceil$. Then
    \begin{align}
        &0 < \CodeRate - \delta = \frac{1}{t} \log(e^{t (\CodeRate-\delta)}) \leq \frac{1}{t} \log \msgB_t ,  \text{ and} \label{eq:direct-part-ineq-R-delta}\\
        &1 < e^{t (\CodeRate-\delta)} \leq \msgB_t \leq e^{t (\CodeRate-\delta)} + 1 < 2 e^{t (\CodeRate-\delta)} \label{eq:direct-part-ineq-msgB}.
    \end{align}
    First, adding $\gamma$ to \eqref{eq:direct-part-ineq-R-delta} and, second, applying \eqref{eq:direct-part-ineq-msgB} yields
    \begin{equation}
        \CodeRate - \frac{\delta}{2} \leq \frac{1}{t} \log \msgB_t + \gamma \leq \CodeRate - \frac{\delta}{2} + \frac{\log 2}{t} \label{eq:direct-part-ineq-sandwich}.
    \end{equation}
    Now fix some $\alpha \in (\CodeRate - \tfrac{\delta}{2}, R)$. By \eqref{eq:direct-part-ineq-sandwich} exists $t_0 \in \T$ such that $\tfrac{1}{t} \log \msgB_t + \gamma \leq \alpha$ for all $t \geq t_0$. Further, since $\alpha<\CodeRate< \infIR_{\errorB}[\mu^{X}_t]$ and by definition of the $\errorB$-inf-information rate
    \begin{equation}
        \limsup_{t \to \infty} \bigl( F_{t}( \tfrac{1}{t} \log \msgB_t + \gamma) + e^{-t \gamma} \bigr) \leq \limsup_{t \to \infty} F_{t} (\alpha) \leq \errorB
        \label{eq:direct-part-asympt-bound}
    \end{equation}

    For all $t<t_0$ choose an arbitrary code with codewords on $\sigSp_t(\costB_t)$. For all $t \geq t_0$, we have $\mu^{X}_t(\sigSp_t(\costB_t))=1$ such that Lemma \ref{lem:feinstein-restricted} grants the existence of a $(\msgB_t,t,\errorB_t, \costB_t)$-codes with $|\msgSet_t|= \msgB_t$ and
    \begin{equation}
        \errorB_t \leq F_{t}( \tfrac{1}{t} \log \msgB_t + \gamma) + e^{-t \gamma}
    \end{equation}
    Taking the limsup and using \eqref{eq:direct-part-asympt-bound} yields $\limsup_{t \to \infty} \errorB_t \leq \errorB$. The collection further satisfies $\liminf_{t \to \infty} \frac{1}{t} \log \msgB_t \geq \CodeRate - \delta$. A code that satisfies $\liminf_{t \to \infty} \frac{1}{t} \log \msgB_t \geq \CodeRate$ can then be constructed by a diagonal construction argument (cf. Proof of Lemma \ref{lem:rate-sets}).
\end{IEEEproof}

\begin{lemma}[Converse part]
    Let $\sigma \in \{ \mathrm{u}, \mathrm{au}, \mathrm{a}\}$, $\costB \in \Cdomain^{\sigma}$, $\errorB \in [0,1)$ and $\channel$ be a general channel. Then,
    \begin{equation}
		\Capacity^{\sigma}_{\errorB}(\costB) \leq \sup_{\bm{\mu}^X \in \searchSp^{\sigma}(\costB)} \infIR_{\errorB}[\bm{\mu}^X] .
	\end{equation}
    \label{lem:converse-part}
\end{lemma}

\begin{IEEEproof}
    Let $\CodeRate < \Capacity^{\sigma}_{\errorB}(\costB)$ be arbitrary. It suffices to show that $\CodeRate \leq \sup_{\bm{\mu}^X \in \searchSp^{\sigma}(\costB)} \infIR_{\errorB}[\bm{\mu}^X]$.

    Let $0 < \delta < \Capacity^{\sigma}_{\errorB}(\costB) - \CodeRate$. Since $(\CodeRate + \delta)$ is $\errorB$-achievable, exists a collection $(\codeR_t)_{t \in \T}$ of $(\msgB_t,t,\errorB_t,\costB_t)$-codes such that
    \begin{equation}
        \liminf_{t \to \infty} \frac{1}{t} \log \msgB_t > \CodeRate , \quad \limsup_{t \to \infty} \errorB_t \leq \errorB, \quad (\costB_t)_{t \in \T} \in \mathcal{G}^{\sigma}(\costB) .
    \end{equation}
    Consequently, there exists $t_0 \in \T$ such that $\frac{1}{t} \log \msgB_t \geq \CodeRate$ for all $t \geq t_0$. Let $\bm{\mu}^{X} = \bm{\mu}^{\codeR}$ be the collection of input distributions induced by the code collection; see Eq. \eqref{eq:def-code-induced-input-distribution}. Then, $\bm{\mu}^{X} \in \searchSp^{\sigma}(\costB)$ by Corollary \ref{cor:cost-constraint-induced-distribution}.

    Let $\gamma>0$ arbitrary. By Theorem \ref{thm:verdu-han-randomized} and the monotonicity of $F_t$ we have for all $t \geq t_0$,
    \begin{equation}
        F_t \bigl( \CodeRate - \gamma \bigr) \leq F_t \bigl( \tfrac{1}{t} \log \msgB_t - \gamma \bigr) \leq \errorB_t + e^{- \gamma t}
    \end{equation}
    Taking the limsup on both sides yields
    \begin{equation}
        \limsup_{t \to \infty} F_t \bigl( \CodeRate - \gamma \bigr) \leq \errorB .
    \end{equation}
    Hence, $\CodeRate - \gamma \leq \infIR_{\errorB}[\bm{\mu}^X]$ and since $\bm{\mu}^X \in \searchSp^{\sigma}(\costB)$, we have
    \begin{equation}
        \CodeRate - \gamma \leq \sup_{\bm{\mu}^X \in \searchSp^{\sigma}(\costB)} \infIR_{\errorB}[\bm{\mu}^X].
    \end{equation}
    Since $\gamma>0$ was arbitrary, the claim follows.
\end{IEEEproof}

\section{Channel capacity and the information quantile function} \label{sec:info-quantile}
\noindent
Equation \eqref{eq:def-epsilon-information-quantile} introduced the $\errorB$-information quantile, which is the upper quantile of the normalized information density. For any $t\in \T$, $\mu^{X}_t \in \pSet(\mathcal{X}^t)$ and a channel $\channel^t$ we call
\begin{equation}
    \errorB \mapsto \MIQ_{\errorB}[\mu^X_t], \qquad \errorB \in [0,1),
\end{equation}
the \emph{information quantile function} of $(\mu^{X}_t, \channel^t)$.
In the following, we relate this information functional to the $\errorB$-inf-information rate and show that the $\errorB$-capacity--cost functions can be represented as a limit of suprema of information quantiles for each block duration, in place of the supremum over collections of input distributions in Theorem~\ref{thm:epsilon-capacity-formula-randomized}.

Representations of this type are already known for general classical-quantum channels without cost constraints, where Wang \cite{wang2011information} expressed $\errorB$-capacities through blockwise suprema of the hypothesis-testing relative entropy $\mathbb{D}^{\errorB}_{\mathrm{H}}(\mu \| \nu)$. Avoiding the exact definition for brevity, we just note that it can be sandwiched by information quantiles \cite[Lemma~12]{tomamichel2013hierarchy} such that for every $\errorB \in [0,1)$ and $\delta \in (0,1- \errorB)$,
\begin{equation}
    \MIQ_{\errorB}[\mu^X_t] \leq \frac{1}{t} \mathbb{D}^{\errorB}_{\mathrm{H}}(\mu_t^{XY} \| \mu_t^{X \times Y}) \leq \MIQ_{\errorB + \delta}[\mu^X_t] + \frac{1}{t} \log \frac{1}{\delta}.
    \label{eq:hypothesis-testing-relative-entropy-sandwich}
\end{equation}
Beyond \cite{wang2011information}, our discussion covers capacity--cost functions under different cost constraints in discrete and continuous time, and establishes the blockwise representation as an identity between two expressions of the information $\errorB$-capacity without reference to the operational capacity.

First, we note that the $\errorB$-information quantile need not be non-negative, but it is lower bounded except for the case $\errorB=0$.
\begin{proposition}[Lower bounds on information quantiles]
    Let $\mu^{X}_t \in \pSet(\mathcal{X}^t)$ and $\channel^t$ be a channel. For any $\errorB \in (0,1)$,
    \begin{equation}
        \MIQ_{\errorB}[\mu^{X}_t] \geq \frac{1}{t} \log \errorB > - \infty.
        \label{eq:lower-bound-information-quantile}
    \end{equation}
    For $\errorB=0$,
    \begin{equation}
        \MIQ_{0}[\mu^{X}_t] = \mu^{XY}_t \text{-} \essinf \frac{1}{t} \MID_t \geq - \infty.
    \end{equation}
\end{proposition}
\begin{IEEEproof}
    Eq. \eqref{eq:lower-bound-information-quantile} follows by adaptation of the argument in the proof of \cite[Lemma~3.2.1.]{han2003information}. We use $\E_t$ to denote the expectation with respect to $\mu^{XY}_t$. Using \cite[Thm.~14.5]{polyanskiy2025information} gives
    \begin{equation}
        \E_t [e^{- \MID_t(X^t ; Y^t)}] =\mu^{X\times Y}_{t}(\{h_t(X^t,Y^t)>0\}) \leq 1 .
    \end{equation}
    Hence, applying Markov's inequality yields
    \begin{align}
        &\mu^{XY}_t \bigl( \frac{1}{t} \MID_t \leq \frac{1}{t} \log \errorB \bigr)
        = \mu^{XY}_t \bigl( e^{- \MID_t} \geq e^{- \log \errorB} \bigr)\\
        \leq & e^{\log \errorB} \; \E_t [e^{- \MID_t}] \leq \errorB .
    \end{align}
    Finally, \eqref{eq:lower-bound-information-quantile} follows by definition \eqref{eq:def-epsilon-information-quantile} and $\errorB>0$. The equality for $\errorB=0$ is a general property of the upper quantile function (see, e.g., \cite{wacker2023pleasetextitanothernotegeneralized}), and the inequality is trivial.
\end{IEEEproof}
Interestingly, non-negativity is established as an asymptotic property of $\errorB$-information quantiles.
\begin{proposition}[Non-negativity of the liminf]
    Let $\bm{\mu}^{X} \in \bigtimes_{t \in \T} \pSet(\mathcal{X}^t)$ and $\channel$ be a general channel. If $\errorB \in (0,1)$, then
    \begin{equation}
        \liminf_{t \to \infty} \MIQ_{\errorB}[\mu^{X}_t] \geq 0 .
    \end{equation}
\end{proposition}
\begin{IEEEproof}
    By \eqref{eq:lower-bound-information-quantile} and since $\log \errorB> -\infty$ is constant, we have $0 = \liminf_{t \to \infty} \frac{1}{t} \log \errorB \leq \liminf_{t \to \infty} \MIQ_{\errorB}[\mu^{X}_t]$.
\end{IEEEproof}

The relation between the $\errorB$-inf information rate and the liminf of the information quantile is a direct corollary of Lemma \ref{lemma:epsilon-liminf-quantile}.
\begin{corollary}[Inf-information rate]
    Let $\errorB \in [0,1)$, $\bm{\mu}^{X} \in \bigtimes_{t \in \T} \pSet(\mathcal{X}^t)$ and $\channel$ be a general channel. Then,
    \begin{equation}
        \infIR_{\errorB}[\bm{\mu}^{X}] = \lim_{\delta \searrow 0} \liminf_{t \to \infty} \MIQ_{\errorB + \delta} [\mu^{X}_t] \geq 0.
    \end{equation}
    In particular, $\errorB \mapsto \infIR_{\errorB}[\bm{\mu}^{X}]$ is non-decreasing and right-continuous on $[0,1)$.
    \label{cor:inf-information-rate-quantile-relation}
\end{corollary}
By \eqref{eq:hypothesis-testing-relative-entropy-sandwich}, the information quantile in Corollary~\ref{cor:inf-information-rate-quantile-relation} can be replaced by the normalized hypothesis-testing relative entropy, i.e.,
\begin{equation}
    \infIR_{\errorB}[\bm{\mu}^{X}] = \lim_{\delta \searrow 0} \liminf_{t \to \infty} \frac{1}{t} \mathbb{D}^{\errorB+\delta}_{\mathrm{H}}\bigl(\mu^{XY}_t \,\|\, \mu^{X \times Y}_t\bigr).
\end{equation}
For $\errorB = 0$, this is the classical case of \cite[Lemma~2.5]{wang2011information}.

Turning towards the derivation of a capacity expression. For a general channel $\channel$ and any $\errorB \in (0,1)$, we introduce the function
\begin{align}
    \CIQ_{\errorB} &\colon \T \times \R_{\geq 0} \to [-\infty, \infty], \label{eq:time-wise-quantile-capacity} \\
    (t, \costB) &\mapsto
    \begin{cases}
        \sup_{\mu^{X}_t \in \pSet(\sigSp_t(\costB))} \MIQ_{\errorB}[\mu^{X}_t] & \text{if } \pSet(\sigSp_t(\costB)) \neq \emptyset,\\
        - \infty & \text{else,}
    \end{cases}
\end{align}
which can be viewed as a generalization of the classical finite-$t$ supremum of the mutual information $t \mapsto \sup_{\mu^X_t} \I_t$, appearing in traditional capacity theorems and converse theorems based on Fano's inequality; cf. \cite{verdu1994general}. Importantly, we exclude the case $\errorB=0$ to guarantee that $\CIQ_{\errorB}(t,\costB)>- \infty$ iff $\pSet(\sigSp_t(\costB)) \neq \emptyset$. For fixed $t \in \T$ the function $\costB \mapsto \CIQ_{\errorB} (t, \costB)$ is non-decreasing and therefore has at most countably many discontinuities.

To obtain a proper (pessimistic) information capacity, we have to take the liminf in time of \eqref{eq:time-wise-quantile-capacity}. The resulting function should be non-negative, which we verify for different cost constraints.
\begin{lemma}
    Let $\errorB \in (0,1)$ and $\channel$ be a general channel. The following functions are well-defined and non-decreasing:
    \begin{equation}
        \infCR^{\sigma}_{\errorB} \colon \Cdomain^{\sigma} \to [0,\infty] , \qquad \costB \mapsto \liminf_{t \to \infty} \CIQ_{\errorB}(t, \costB)
    \end{equation}
    for $\sigma \in \{ \mathrm{u}, \mathrm{au} \}$, and
    \begin{equation}
        \infCR^{\mathrm{a}}_{\errorB} \colon \Cdomain^{\mathrm{a}} \to [0,\infty] , \qquad \costB \mapsto \lim_{\eta \searrow 0} \liminf_{t \to \infty} \CIQ_{\errorB}(t, \costB + \eta).
    \end{equation}
    In particular, $\infCR^{\mathrm{a}}_{\errorB}$ is right-continuous.
\end{lemma}

\begin{IEEEproof}
    Let $\costB \geq 0$, $t \in \T$. By \eqref{eq:lower-bound-information-quantile} and \eqref{eq:time-wise-quantile-capacity} we have
    \begin{equation}
        \CIQ_{\errorB}(t, \costB) \geq \frac{1}{t} \log \errorB \qquad \Longleftrightarrow \qquad \pSet(\sigSp_t(\costB)) \neq \emptyset .
    \end{equation}
    By \eqref{eq:cost-admissibility-pSet-relation} and the product forms of $\searchSp^{\sigma}(\costB)$, $\sigma \in \{\mathrm{u}, \mathrm{au}, \mathrm{a}\}$, right below, we formulate the following equivalences:
    \begin{align}
        \costB \in \Cdomain^{\mathrm{u}} \;\; &\Leftrightarrow \;\; \forall t \in \T \colon \pSet(\sigSp_t(\costB)) \neq \emptyset \\
        \costB \in \Cdomain^{\mathrm{au}} \;\; &\Leftrightarrow \;\; \exists t_0 \in \T \; \forall t \geq t_0 \colon \pSet(\sigSp_t(\costB)) \neq \emptyset \\
        \costB \in \Cdomain^{\mathrm{a}} \;\; &\Leftrightarrow \;\; \forall \eta>0 \; \exists t_0 \in \T \; \forall t \geq t_0 \colon \pSet(\sigSp_t(\costB + \eta)) \neq \emptyset
    \end{align}
    Since $\Cdomain^{\mathrm{u}} \subseteq \Cdomain^\mathrm{au}$, we discuss only the asymptotically uniform case. So $\costB \in \Cdomain^{\mathrm{au}}$ implies $\CIQ_{\errorB}(t, \costB) \geq \frac{1}{t} \log \errorB$ for sufficiently large $t$ and $\costB \in \Cdomain^{\mathrm{a}}$ implies $\CIQ_{\errorB}(t, \costB + \eta) \geq \frac{1}{t} \log \errorB$ for all $\eta>0$ and sufficiently large $t$. Taking the liminf (and subsequently the limit $\eta \searrow 0$ for $\sigma = \mathrm{a}$) yields the desired non-negative functions.
\end{IEEEproof}

\begin{theorem}[Information quantile representation of $\errorB$-capacity]
    Let $\sigma \in \{ \mathrm{u}, \mathrm{au}, \mathrm{a}\}$, $\costB \in \Cdomain^{\sigma}$, $\errorB \in [0,1)$ and $\channel$ be a general channel. Then,
	\begin{equation}
		\Capacity_{\errorB}^{\sigma}(\costB) = \sup_{\bm{\mu}^X \in \searchSp^{\sigma}(\costB)} \infIR_{\errorB}[\bm{\mu}^X] = \lim_{\delta \searrow 0} \infCR^{\sigma}_{\errorB + \delta} (\costB).
	\end{equation}
    In particular,
    \begin{equation}
		\Capacity^{\sigma}(\costB) = \sup_{\bm{\mu}^X \in \searchSp^{\sigma}(\costB)} \infIR[\bm{\mu}^X] = \lim_{\errorB \searrow 0} \infCR^{\sigma}_{\errorB} (\costB).
	\end{equation}
	\label{thm:information-quantile-epsilon-capacity}
\end{theorem}
The limit $\delta \searrow 0$ ensures right-continuity as a function of $\errorB$, since $\errorB \mapsto \infCR^{\sigma}_{\errorB} (\costB)$ need not be right-continuous. In the case of the asymptotic cost constraint, the limits in the cost and error bound variables can be swapped or replaced by a single limit, i.e.,
\begin{align}
    \lim_{\delta \searrow 0} \infCR^{\mathrm{a}}_{\errorB + \delta} (\costB) =& \lim_{\eta \searrow 0} \lim_{\delta \searrow 0} \liminf_{t \to \infty} \CIQ_{\errorB + \delta}(t, \costB + \eta) \\
    =& \lim_{\delta \searrow 0} \liminf_{t \to \infty} \CIQ_{\errorB + \delta}(t, \costB + \delta), \label{eq:asymptotic-liminf-quantile-capacity-limit-property}
\end{align}
since the function $(\delta, \eta) \mapsto \liminf_{t \to \infty} \CIQ_{\errorB + \delta}(t, \costB + \eta)$ is non-decreasing in both arguments.
\begin{IEEEproof}
    The left equality is Theorem \ref{thm:epsilon-capacity-formula-randomized}. For the right equality, we first show ``$\leq$''.

    Let $\costB \in \Cdomain^{\sigma}$ and $\bm{\mu}^X \in \searchSp^{\sigma}(\costB)$. Then exists $(\costB_t)_{t \in \T} \in \mathcal{G}^{\sigma}(\costB)$ such that $\mu^{X}_t \in \pSet \bigl( \sigSp_t(\costB_t)\bigr)$ for all $t \in \T$. By the definition \eqref{eq:time-wise-quantile-capacity} of $\CIQ_{\errorB}$ we then have
\begin{equation}
    \MIQ_{\errorB + \delta}[\mu^{X}_t] \leq \CIQ_{\errorB + \delta}(t, \costB_t) 
\end{equation}
for all $t \in \T$. We particularize to the distinct constraints.

($\sigma = \mathrm u$): $\sup_{t \in \T} \costB_t \leq \costB$ implies $\MIQ_{\errorB + \delta}[\mu^{X}_t] \leq \CIQ_{\errorB + \delta}(t, \costB)$ for all $t \in \T$.

($\sigma = \mathrm{au}$): $\exists t_0 \in \T$ s.t. $\sup_{t \geq t_0} \costB_t \leq \costB$ implies $\MIQ_{\errorB + \delta}[\mu^{X}_t] \leq \CIQ_{\errorB + \delta}(t, \costB)$ for all $t \geq t_0$.

($\sigma = \mathrm{a}$): $\forall \eta>0$ $\exists t_0 \in \T$ s.t. $\sup_{t \geq t_0} \costB_t \leq \costB + \eta$ implies that $\forall \eta>0$ $\exists t_0 \in \T$ s.t. $\MIQ_{\errorB + \delta}[\mu^{X}_t] \leq \CIQ_{\errorB + \delta}(t, \costB + \eta)$ for all $t \geq t_0$.

Applying the liminf on both sides of the inequalities, the limit $\eta \searrow 0$ in the case of the asymptotic constraint, and subsequently the limit $\delta \searrow 0$ yields
\begin{equation}
    \lim_{\delta \searrow 0} \liminf_{t \to \infty} \MIQ_{\errorB + \delta} [\mu^{X}_t] \leq \lim_{\delta \searrow 0} \infCR^{\sigma}_{\errorB + \delta} (\costB)
\end{equation}
in all cases. The inequality then follows by Corollary \ref{cor:inf-information-rate-quantile-relation} and the arbitrariness of $\bm{\mu}^X \in \searchSp^{\sigma}(\costB)$.

For the reverse inequality, again let $\costB \in \Cdomain^\sigma$, and fix some $\beta < \lim_{\delta \searrow 0} \infCR^{\sigma}_{\errorB + \delta} (\costB)$ arbitrarily. It suffices to show that there exists a $\bm{\mu}^{X} \in \searchSp^{\sigma}(\costB)$ such that $\beta \leq \infIR_{\errorB}[\bm{\mu}^X]$. In the case $\sigma = \mathrm a$ we make use of \eqref{eq:asymptotic-liminf-quantile-capacity-limit-property}. Let $(\delta_k)_{k \in \N} \subset (0, 1- \errorB)$ be a strictly decreasing sequence with $\lim_{k \to \infty} \delta_k =0$. Then, for all $k \in \N$ it holds
\begin{align}
    &\beta < \liminf_{t \to \infty} \CIQ_{\errorB + \delta_k}(t, \costB) &&\text{for } \sigma \in \{ \mathrm{u}, \mathrm{au} \}, \\
    &\beta < \liminf_{t \to \infty} \CIQ_{\errorB + \delta_k}(t, \costB+ \delta_k) &&\text{for } \sigma = \mathrm{a} .
\end{align}
Thus, for all $k \in \N$ exists a $t_k \in \T$ such that for every $t \geq t_k$,
\begin{align}
    &\beta < \CIQ_{\errorB + \delta_k}(t, \costB) &&\text{for } \sigma \in \{ \mathrm{u}, \mathrm{au} \}, \\
    &\beta <  \CIQ_{\errorB + \delta_k}(t, \costB+ \delta_k) &&\text{for } \sigma = \mathrm{a} .
\end{align}
Now set $T_k \geq \max \{t_1, \dots, t_k\}$ such that $(T_k)_{k \in \N}$ is strictly increasing with $\lim_{k \to \infty} T_k = \infty$. For all $t \in [T_k, T_{k+1})$ choose
\begin{align}
    &\mu^{X}_t \in \pSet(\sigSp_t(\costB)) \quad \text{s.t.} \quad \beta < \MIQ_{\errorB + \delta_k}[\mu^{X}_t] \quad \text{for } \sigma \in \{ \mathrm{u}, \mathrm{au} \}, \\
    &\mu^{X}_t \in \pSet(\sigSp_t(\costB + \delta_k)) \quad \text{s.t.} \quad \beta <  \MIQ_{\errorB + \delta_k}[\mu^{X}_t] \quad \text{for } \sigma = \mathrm{a} ,
\end{align}
and for $t < T_1$ choose $\mu^{X}_t \in \pSet(\sigSp_t(\costB))$ arbitrary in the case $\sigma = \mathrm u$ and $\mu^{X}_t \in \pSet(\mathcal{X}^t)$ arbitrary in the case $\sigma \in \{ \mathrm{au}, \mathrm{a} \}$.

By construction it holds $\beta < \MIQ_{\errorB + \delta_k}[\mu^{X}_t]$ for all $t\in [T_k, T_{k+1})$, or equivalently $\mu^{XY}_{t} \bigl( \tfrac{1}{t} \MID_t \leq \beta \bigl) \leq \errorB + \delta_k$. Thus,
\begin{equation}
    \limsup_{t \to \infty} \mu^{XY}_{t} \bigl( \tfrac{1}{t} \MID_t \leq \beta \bigl) \leq \errorB,
\end{equation}
which implies $\beta \leq \infIR_{\errorB}[\bm{\mu}^X]$.
\end{IEEEproof}

For every block duration, the information quantile also yields bounds on the maximum code size \eqref{eq:one-shot-epsilon-capacity} from both sides.
\begin{theorem}[One-shot bounds]
Let $t \in \T$ and $\costB \geq 0$ with $\sigSp_t(\costB) \neq \emptyset$. Then, for $\errorB_1 \in (0,1)$ and $\errorB_2 \in [0, 1)$, the maximum code size satisfies
\begin{align}
\frac{1}{t} \log \msgB^{\ast}(t, \errorB_1, \costB) \geq& \sup_{\delta \in (0, \errorB_1)} \Bigl[ \CIQ_{\errorB_1 - \delta}(t, \costB) - \frac{1}{t} \log \frac{1}{\delta} \Bigr] - \frac{\log 2}{t},
\\
\frac{1}{t} \log \msgB^{\ast}(t, \errorB_2, \costB) \leq& \inf_{\delta \in (0, 1 - \errorB_2)} \Bigl[ \CIQ_{\errorB_2 + \delta}(t, \costB) + \frac{1}{t} \log \frac{1}{\delta} \Bigr]. \label{eq:one-shot-upper}
\end{align}
\label{thm:one-shot-bounds}
\end{theorem}

\begin{IEEEproof}
    For the first bound, we adapt the argument in the proof of Lemma~\ref{lem:direct-part} to a fixed $t$. Let $\delta \in (0, \errorB_1)$, $\errorB \coloneqq \errorB_1 - \delta$ and $\gamma \coloneqq \frac{1}{t} \log \frac{1}{\delta}$. Since $\sigSp_t(\costB) \neq \emptyset$, we have $\msgB^{\ast}(t, \errorB_1, \costB) \geq 1$ by the one-message code above Lemma \ref{lem:cost-admissibility}. Hence, the bound is trivial if $\CIQ_{\errorB}(t, \costB) \leq \gamma$. Otherwise, let $\mu^X_t \in \pSet(\sigSp_t(\costB))$ and $\gamma < \alpha < \MIQ_{\errorB}[\mu^X_t]$. Then $\msgB \coloneqq \lfloor e^{t(\alpha - \gamma)} \rfloor \geq e^{t(\alpha - \gamma)}/2$ satisfies $\mu^{XY}_t(\frac{1}{t}\MID_t \leq \frac{1}{t}\log \msgB + \gamma) \leq \mu^{XY}_t(\frac{1}{t}\MID_t \leq \alpha) \leq \errorB$ by \eqref{eq:def-epsilon-information-quantile}, and Lemma~\ref{lem:feinstein-restricted} with $\sigSp_t = \sigSp_t(\costB)$ yields a deterministic $(\msgB, t, \errorB_1, \costB)$-code. Hence, $\frac{1}{t} \log \msgB^{\ast}(t, \errorB_1, \costB) \geq \alpha - \gamma - \frac{\log 2}{t}$. Resubstituting $\gamma$ with $\delta$ and taking the supremum over $\alpha$, $\mu^X_t$ and $\delta$ yields the bound.

	For \eqref{eq:one-shot-upper}, let $\delta \in (0, 1 - \errorB_2)$, $\gamma \coloneqq \frac{1}{t} \log \frac{1}{\delta} > 0$, and let $\codeR_t = (\randEncoder_t, \randDecoder_t)$ be a code with $\fidelity_{e}[\codeR_t] \leq \errorB_2$ and $\costQ_t[\randEncoder_t] \leq \costB$. By Lemma~\ref{lem:cost-constraint-induced-distribution-timepoint-0}, its induced input distribution satisfies $\costK[\mu^{\codeR}_t] \leq \costB$, i.e., $\mu^{\codeR}_t \in \pSet(\sigSp_t(\costB))$, and Theorem~\ref{thm:verdu-han-randomized} with $\msgB = |\msgSet_t|$ and $\mu^X_t = \mu^{\codeR}_t$ yields $\mu^{XY}_t(\frac{1}{t}\MID_t \leq \frac{1}{t}\log |\msgSet_t| - \gamma) \leq \errorB_2 + \delta < 1$. Hence, by \eqref{eq:def-epsilon-information-quantile} and \eqref{eq:time-wise-quantile-capacity},
	\begin{equation*}
		\frac{1}{t} \log |\msgSet_t| - \frac{1}{t} \log \frac{1}{\delta} \leq \MIQ_{\errorB_2 + \delta}[\mu^{\codeR}_t] \leq \CIQ_{\errorB_2 + \delta}(t, \costB).
	\end{equation*}
	Since $\msgB^{\ast}(t, \errorB_2, \costB)$ is the maximum of $|\msgSet_t|$ over all such codes, taking the infimum over $\delta$ yields the second bound.
\end{IEEEproof}
We recognize that by Lemma \ref{lem:cost-constraint-induced-distribution-timepoint-0} Wang's bound \cite[Eq.~(2.37)]{wang2011information} generalizes to coding with maximum cost criterion, i.e.,
\begin{equation}
    \frac{1}{t} \log \msgB^{\ast}(t, \errorB, \costB) \leq \sup_{\mu^X_t \in \pSet(\sigSp_t(\costB))} \frac{1}{t} \mathbb{D}^{\errorB}_{\mathrm{H}}\bigl(\mu^{XY}_t \,\|\, \mu^{X \times Y}_t\bigr),
\end{equation}
 and it is sharper than \eqref{eq:one-shot-upper} by \eqref{eq:hypothesis-testing-relative-entropy-sandwich}.

\section{Duality of the minimum cost problem} \label{sec:duality}

\subsection{Properties of $\errorB$-cost floor and rate-feasibility domains}
\noindent
Recall the definitions of $\costB^{\mathrm{a}}$ and $\costB^{\mathrm{u}}$ in \eqref{eq:cost-admissibility-bounds} and note that
\begin{equation}
    \costB^{\mathrm{a}}< \infty \; \Leftrightarrow \; \emptyset \neq \Cdomain^{\mathrm{au}} \subseteq \Cdomain^{\mathrm{a}} \quad \text{and} \quad \costB^{\mathrm{u}}< \infty \; \Leftrightarrow \; \emptyset \neq \Cdomain^{\mathrm{u}}.
\end{equation}
For brevity, we sometimes use $\costB^{\mathrm{au}} \coloneqq \costB^{\mathrm{a}}$. If $\costB^{\mathrm{a}}<\infty$, let
\begin{equation}
    \hat{\CodeRate}_{\errorB}\coloneqq\lim_{\costB\to\infty}\Capacity^{\mathrm{a}}_{\errorB}(\costB) = \sup_{\costB \in \Cdomain^{\mathrm{a}}}\Capacity^{\mathrm{a}}_{\errorB}(\costB) \in[0,\infty] ,
    \label{eq:def-maximum-admissible-rate}
\end{equation}
and denote
\begin{equation}
    \hat{\Fdomain}_{\errorB} \coloneqq
    \begin{cases}
        [0,\hat\CodeRate_{\errorB}] & \text{if exists } \costB\in\Cdomain^{\mathrm a} \text{ s.t. } \Capacity^{\mathrm a}_{\errorB}(\costB)=\hat{\CodeRate}_{\errorB}<\infty ,\\
        [0,\hat{\CodeRate}_{\errorB}) & \text{otherwise.}
    \end{cases}
    \label{eq:rate-admissibility-interval-def}
\end{equation}
Note that, by Proposition \ref{prop:constraint-comparison}, the definitions \eqref{eq:def-maximum-admissible-rate} and \eqref{eq:rate-admissibility-interval-def} can be equivalently formulated with arbitrary $\sigma$, instead of $\sigma= \mathrm{a}$, if $\Cdomain^\sigma \neq \emptyset$ for the respective cost constraint.
\begin{proposition}[Rate-feasibility intervals]
    Let $\errorB\in[0,1)$. Then:
	\begin{enumerate}
		\item[(i)] If $\costB^{\mathrm{a}}< \infty$, then $\Fdomain_{\errorB}^{\mathrm{au}}=\Fdomain_{\errorB}^{\mathrm{a}} = \hat{\Fdomain}_{\errorB}$.
        \item[(ii)] If $\costB^{\mathrm{u}}< \infty$, then $\Fdomain_{\errorB}^{\mathrm{u}}=\Fdomain_{\errorB}^{\mathrm{au}}=\Fdomain_{\errorB}^{\mathrm{a}} = \hat{\Fdomain}_{\errorB}$.
	\end{enumerate}
    \label{prop:rate-admissibility}
\end{proposition}
The proof is presented in the Appendix.

\begin{proposition}[$\errorB$-cost floor at zero rate]
    Let $\errorB \in [0,1)$. If $\Cdomain^{\sigma} \neq \emptyset$, then $\Floor^{\sigma}_{\errorB}(0) = \inf \Cdomain^{\sigma} = \costB^{\sigma}$.
    \label{prop:error-floor-zero-rate}
\end{proposition}
\begin{IEEEproof}
    	By Lemma~\ref{lem:cost-admissibility}, $(0, \costB)$ is $\errorB$-achievable under~$\sigma$ if and only if $\costB \in \Cdomain^{\sigma}$. Hence $\Floor_{\errorB}^{\sigma}(0) = \inf \Cdomain^{\sigma}$, which equals $\costB^{\sigma}$ by Proposition~\ref{prop:cost-admissibility-domains}.
\end{IEEEproof}

\begin{figure}[!t]
  \centering
  \begin{tikzpicture}
    \begin{axis}[
      capcostfig,
      xmin=0, xmax=2.3, ymin=0, ymax=7.6,
      xtick={0.65},
      xticklabels={$\hat{\CodeRate}_{\errorB_1}$},
      ytick={1,3},
      yticklabels={$\costB^{\mathrm{a}}$, $\costB^{\mathrm{u}}$},
      xlabel={$\CodeRate$},
      x label style={at={(axis description cs:1,0)}, anchor=north east},
    ]
      \addlegendimage{au}\addlegendentry{$\Floor^{\mathrm{a}}_{\errorB}$}
      \addlegendimage{u}\addlegendentry{$\Floor^{\mathrm{u}}_{\errorB}$}

      \draw[densely dotted, black!60] (axis cs:0.65,0) -- (axis cs:0.65,7.4);

      \addplot[au, forget plot] coordinates {(0,1) (0.35,1)};
      \addplot[au, forget plot, domain=1:1.8, samples=40, variable=\t]
        ({capbase(\t)}, {\t});
      \addplot[au, forget plot] coordinates {(0.7837,1.8) (0.9397,1.8)};
      \addplot[au, forget plot, domain=1.8:3.6, samples=40, variable=\t]
        ({capbase(\t)+0.156}, {\t});
      \addplot[au, forget plot] coordinates {(1.3801,3.6) (1.5201,3.6)};
      \addplot[au, forget plot, domain=3.6:4.4, samples=30, variable=\t]
        ({capbase(\t)+0.296}, {\t});
      \addplot[au, forget plot] coordinates {(1.6406,4.4) (1.7606,4.4)};
      \addplot[au, forget plot, domain=4.4:7.2, samples=40, variable=\t]
        ({capbase(\t)+0.416}, {\t});

      \addplot[au, forget plot] coordinates {(0,1) (0.13,1)};
      \addplot[au, forget plot, domain=1:7.2, samples=120, variable=\t]
        ({capbdd(\t)}, {\t});

      \addplot[u, forget plot] coordinates {(0,3) (1.2685,3)};
      \addplot[u, forget plot, domain=3:3.6, samples=20, variable=\t]
        ({capbase(\t)+0.156}, {\t});
      \addplot[u, forget plot] coordinates {(1.3801,3.6) (1.5201,3.6)};
      \addplot[u, forget plot, domain=3.6:4.4, samples=20, variable=\t]
        ({capbase(\t)+0.296}, {\t});
      \addplot[u, forget plot] coordinates {(1.6406,4.4) (1.7606,4.4)};
      \addplot[u, forget plot, domain=4.4:7.2, samples=30, variable=\t]
        ({capbase(\t)+0.416}, {\t});
      \addplot[u, forget plot, domain=3:7.2, samples=80, variable=\t]
        ({capbdd(\t)}, {\t});

      \node[anchor=west] at (axis cs:{0.35+0.55*ln(1+1.5*6.2)+0.416},7.2) {$\errorB_2$};
      \node[anchor=west] at (axis cs:0.67,7.2) {$\errorB_1$};
    \end{axis}
  \end{tikzpicture}
  \caption{Illustration of $\errorB$-cost floors corresponding to the capacity--cost functions in Fig.~\ref{fig:capacity-curves}, for the uniform (orange, dashed) and the asymptotic cost constraint (blue, solid). The latter coincides with the cost floor for the asymptotically uniform cost constraint. Constant parts correspond to discontinuities of the capacity--cost functions. For the two error bounds $\errorB_1 < \errorB_2$ in $[0,1)$, the cost floors are non-increasing in the error bound. The cost floors for $\errorB_1$ diverge at $\hat{\CodeRate}_{\errorB_1}$, whereas those for $\errorB_2$ are finite for all rates, in accordance with the assignment of the bounded and the unbounded case in Fig.~\ref{fig:capacity-curves}.}
  \label{fig:cost-floor}
\end{figure}
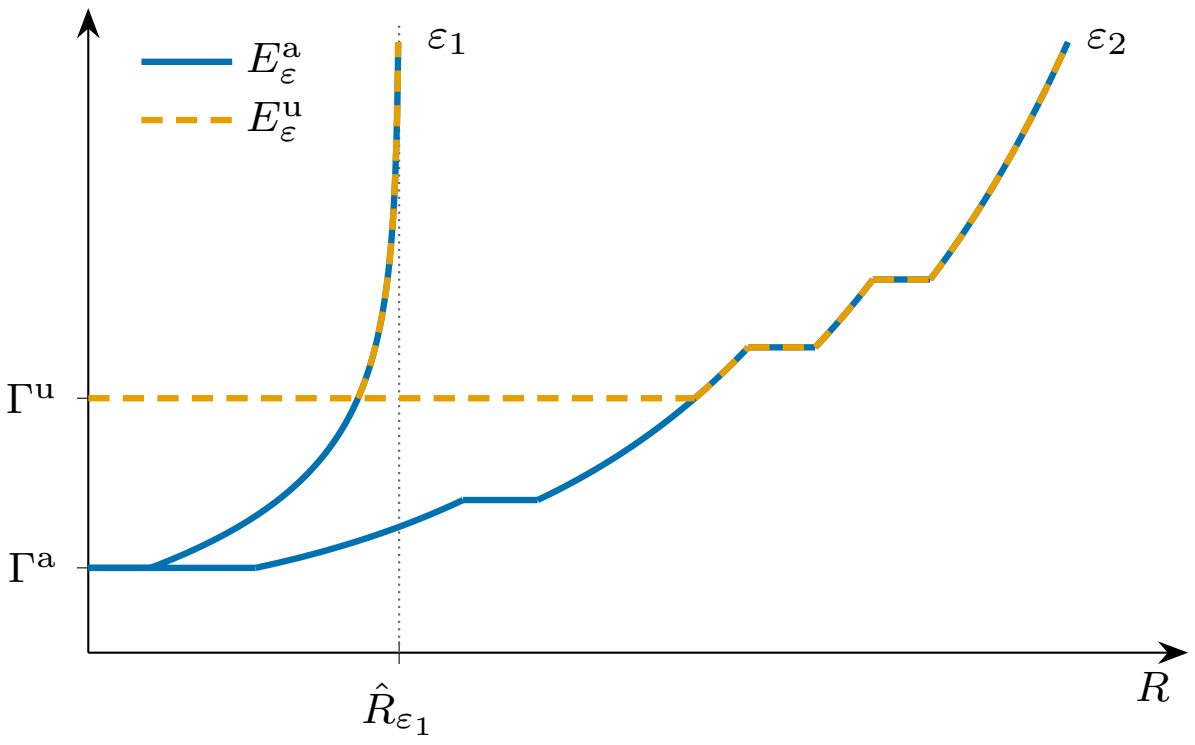

\begin{proposition}[Continuity properties and cross-relations] ~\\
    	Let $\errorB\in[0,1)$. Then:
	\begin{enumerate}
		\item[(i)] Let $\sigma\in\{\mathrm u,\mathrm{au},\mathrm a\}$. If $\Cdomain^\sigma \neq \emptyset$, then
        \begin{equation}
            \Floor^{\sigma}_{\errorB} \colon \hat{\Fdomain}_{\errorB} \to [\costB^{\sigma}, \infty)
        \end{equation}
        is non-decreasing, left-continuous and has at most countably many discontinuity points.
		\item[(ii)] If $\costB^{\mathrm{a}}< \infty$, then the $\errorB$-cost floor does not differentiate between the asymptotically uniform and the asymptotic cost constraints, i.e., $\Floor^{\mathrm{au}}_{\errorB}= \Floor^{\mathrm{a}}_{\errorB}$.
        \item[(iii)] If $\costB^{\mathrm{u}}< \infty$, then
        \begin{equation}
            \Floor^{\mathrm{u}}_{\errorB}(\CodeRate) = \max \bigl\{ \Floor^{\mathrm{au}}_{\errorB}(\CodeRate), \costB^{\mathrm{u}} \bigr\}
        \end{equation}
        for all $\CodeRate \in \hat{\Fdomain}_{\errorB}$.
	\end{enumerate}
    \label{prop:floor-continuity-cross-relations}
\end{proposition}
A proof is given in the Appendix.
The left-continuity of $\errorB$-cost floor function is a direct result of the liminf in \eqref{eq:asymptotic-rate-error-constraints-achievability}, i.e., that the rate criterion is formulated asymptotically and not, for example, asymptotically uniformly. The discussed properties and cross-relation of $\errorB$-cost floor functions for different cost constraints are illustrated in Fig. \ref{fig:cost-floor}.

\subsection{Operational duality}
\noindent
For a non-decreasing function $h \colon \R \to \R$ the left-continuous generalized inverse $h^{-} \colon \R \to \R \cup \{- \infty, \infty\}$ is defined as \cite[Def.~1]{wacker2023pleasetextitanothernotegeneralized}
\begin{equation}
    h^{-} (y) \coloneqq \inf \{ x \in \R \mid h(x) \geq y \} , \qquad y \in \R.
\end{equation}
The right-continuous generalized inverse $h^{+} \colon \R \to \R \cup \{- \infty, \infty\}$ can be defined as \cite[Remark~1]{wacker2023pleasetextitanothernotegeneralized}
\begin{equation}
    h^{+} (y) \coloneqq \sup \{ x \in \R \mid h(x) \leq y \} , \qquad y \in \R,
\end{equation}
and it holds that
\begin{equation}
    h^{-} (y) = \sup \{ x \in \R \mid h(x) < y \} , \qquad y \in \R.
\end{equation}
We adapt these definitions for functions on the intervals $\Cdomain^{\sigma}$ and $\hat{\Fdomain}_{\errorB}$.%
\footnote{Equivalent functions with domain $\R$ can be constructed via concatenation with the $\arctan$ function in the given cases.}

\begin{proposition}[Inverse of $\errorB$-capacity]
    Let $\sigma \in \{ \mathrm{u}, \mathrm{au}, \mathrm{a}\}$, $\Cdomain^{\sigma} \neq \emptyset$, $\errorB \in [0,1)$ and $\channel$ be a general channel. Then $\Floor^{\sigma}_{\errorB}$ is the left-continuous generalized inverse of $\Capacity^{\sigma}_{\errorB}$, i.e.,
    \begin{equation}
        \Floor^{\sigma}_{\errorB}( \CodeRate ) = \inf \{ \costB \in \Cdomain^{\sigma} \mid \Capacity^{\sigma}_{\errorB}(\costB) \geq \CodeRate \}, \qquad \CodeRate \in \hat{\Fdomain}_{\errorB} .
    \end{equation}
    \label{prop:inverse-capacity}
\end{proposition}
\begin{IEEEproof}
Since $\Cdomain^{\sigma}\neq \emptyset$, the equivalences at the beginning of this section and Proposition~\ref{prop:rate-admissibility} give $\Fdomain^{\sigma}_{\errorB}=\hat{\Fdomain}_{\errorB}$. Let $\CodeRate \in [0,\infty)$. By \eqref{eq:achievable-rate-sets} and the representation \eqref{eq:floor-wrt-achievable-rates} of the $\errorB$-cost floor, it suffices to show
\begin{equation}
	\{ \costB \in [0,\infty) \mid \CodeRate \in \mathcal{C}^{\sigma}_{\errorB}(\costB)\} = \{\costB \in \Cdomain^{\sigma} \mid \Capacity^{\sigma}_{\errorB}(\costB) \geq \CodeRate\}.
	\label{eq:floor-set-identity}
\end{equation}
Let $\costB \in [0,\infty)$. If $\CodeRate \in \mathcal{C}^{\sigma}_{\errorB}(\costB)$, then $\mathcal{C}^{\sigma}_{\errorB}(\costB) \neq \emptyset$, so $\costB \in \Cdomain^{\sigma}$, and $\Capacity^{\sigma}_{\errorB}(\costB)=\sup \mathcal{C}^{\sigma}_{\errorB}(\costB) \geq \CodeRate$. Conversely, let $\costB \in \Cdomain^{\sigma}$ with $\Capacity^{\sigma}_{\errorB}(\costB) \geq \CodeRate$. By Lemma~\ref{lem:rate-sets}(i), $\mathcal C^{\sigma}_{\errorB}(\costB)$ is an interval containing $0$. Hence, if $\CodeRate<\Capacity^{\sigma}_{\errorB}(\costB)$, then $\CodeRate \in \mathcal{C}^{\sigma}(\costB)$. If $\CodeRate=\Capacity^{\sigma}_{\errorB}(\costB)$, then $\mathcal{C}^{\sigma}_{\errorB}(\costB)$ is bounded, and Lemma~\ref{lem:rate-sets}(iv) gives $\CodeRate \in \mathcal{C}^{\sigma}_{\errorB}(\costB)$. This proves \eqref{eq:floor-set-identity}. Both sets in \eqref{eq:floor-set-identity} are non-empty because $\CodeRate\in\Fdomain^{\sigma}_{\errorB}$, such that taking the infimum gives the claimed identity.

\end{IEEEproof}

\begin{figure}[!t]
  \centering
  \begin{tikzpicture}
    \begin{axis}[
      capcostfig,
      xmin=0, xmax=5.8, ymin=0, ymax=2.15,
      xtick={1,3},
      xticklabels={$\costB^{\mathrm{a}}$, $\costB^{\mathrm{u}}$},
      ytick={0.65},
      yticklabels={$\hat{\CodeRate}_{\errorB_1}$},
      xlabel={$\costB$},
      x label style={at={(axis description cs:1,0)}, anchor=north east},
      ylabel={$\CodeRate$},
      y label style={at={(axis description cs:0,1)}, rotate=-90, anchor=south east},
      axis on top,
    ]
      \addplot[fill=cbblue!20, draw=none, forget plot] coordinates
        {(1.0000,0.0000) (1.0000,0.3500) (1.0000,0.3500) (1.0333,0.3768) (1.0667,0.4024) (1.1000,0.4269) (1.1333,0.4503) (1.1667,0.4727) (1.2000,0.4943) (1.2333,0.5151) (1.2667,0.5351) (1.3000,0.5544) (1.3333,0.5730) (1.3667,0.5910) (1.4000,0.6085) (1.4333,0.6254) (1.4667,0.6418) (1.5000,0.6578) (1.5333,0.6733) (1.5667,0.6884) (1.6000,0.7030) (1.6333,0.7173) (1.6667,0.7312) (1.7000,0.7448) (1.7333,0.7581) (1.7667,0.7710) (1.8000,0.7837) (1.8000,0.9397) (1.8600,0.9617) (1.9200,0.9829) (1.9800,1.0033) (2.0400,1.0230) (2.1000,1.0420) (2.1600,1.0604) (2.2200,1.0782) (2.2800,1.0954) (2.3400,1.1121) (2.4000,1.1283) (2.4600,1.1440) (2.5200,1.1593) (2.5800,1.1742) (2.6400,1.1887) (2.7000,1.2028) (2.7600,1.2166) (2.8200,1.2300) (2.8800,1.2431) (2.9400,1.2559) (3.0000,1.2685) (3.0600,1.2807) (3.1200,1.2927) (3.1800,1.3044) (3.2400,1.3159) (3.3000,1.3271) (3.3600,1.3381) (3.4200,1.3489) (3.4800,1.3595) (3.5400,1.3699) (3.6000,1.3801) (3.6000,1.5201) (3.6571,1.5296) (3.7143,1.5390) (3.7714,1.5482) (3.8286,1.5573) (3.8857,1.5662) (3.9429,1.5750) (4.0000,1.5836) (4.0571,1.5921) (4.1143,1.6005) (4.1714,1.6087) (4.2286,1.6169) (4.2857,1.6249) (4.3429,1.6328) (4.4000,1.6406) (4.4000,1.7606) (4.4714,1.7701) (4.5429,1.7795) (4.6143,1.7888) (4.6857,1.7979) (4.7571,1.8069) (4.8286,1.8157) (4.9000,1.8243) (4.9714,1.8329) (5.0429,1.8413) (5.1143,1.8496) (5.1857,1.8577) (5.2571,1.8658) (5.3286,1.8737) (5.4000,1.8815) (5.4000,0.0000)} -- cycle;
      \addplot[fill=cbblue!45, draw=none, forget plot] coordinates
        {(1.0000,0.0000) (1.0000,0.1300) (1.0000,0.1300) (1.0733,0.1632) (1.1467,0.1943) (1.2200,0.2234) (1.2933,0.2507) (1.3667,0.2762) (1.4400,0.3000) (1.5133,0.3224) (1.5867,0.3433) (1.6600,0.3629) (1.7333,0.3812) (1.8067,0.3984) (1.8800,0.4145) (1.9533,0.4295) (2.0267,0.4436) (2.1000,0.4568) (2.1733,0.4691) (2.2467,0.4807) (2.3200,0.4915) (2.3933,0.5016) (2.4667,0.5111) (2.5400,0.5200) (2.6133,0.5283) (2.6867,0.5360) (2.7600,0.5433) (2.8333,0.5501) (2.9067,0.5565) (2.9800,0.5625) (3.0533,0.5681) (3.1267,0.5733) (3.2000,0.5782) (3.2733,0.5828) (3.3467,0.5871) (3.4200,0.5911) (3.4933,0.5949) (3.5667,0.5984) (3.6400,0.6017) (3.7133,0.6048) (3.7867,0.6077) (3.8600,0.6104) (3.9333,0.6129) (4.0067,0.6153) (4.0800,0.6175) (4.1533,0.6196) (4.2267,0.6215) (4.3000,0.6233) (4.3733,0.6250) (4.4467,0.6266) (4.5200,0.6281) (4.5933,0.6295) (4.6667,0.6308) (4.7400,0.6320) (4.8133,0.6332) (4.8867,0.6343) (4.9600,0.6353) (5.0333,0.6362) (5.1067,0.6371) (5.1800,0.6379) (5.2533,0.6387) (5.3267,0.6394) (5.4000,0.6401) (5.4000,0.0000)} -- cycle;
      \addplot[pattern=north east lines, pattern color=cborange, draw=none,
               forget plot] coordinates
        {(1.0000,0.0000) (1.0000,0.3500) (1.0000,0.3500) (1.0333,0.3768) (1.0667,0.4024) (1.1000,0.4269) (1.1333,0.4503) (1.1667,0.4727) (1.2000,0.4943) (1.2333,0.5151) (1.2667,0.5351) (1.3000,0.5544) (1.3333,0.5730) (1.3667,0.5910) (1.4000,0.6085) (1.4333,0.6254) (1.4667,0.6418) (1.5000,0.6578) (1.5333,0.6733) (1.5667,0.6884) (1.6000,0.7030) (1.6333,0.7173) (1.6667,0.7312) (1.7000,0.7448) (1.7333,0.7581) (1.7667,0.7710) (1.8000,0.7837) (1.8000,0.9397) (1.8600,0.9617) (1.9200,0.9829) (1.9800,1.0033) (2.0400,1.0230) (2.1000,1.0420) (2.1600,1.0604) (2.2200,1.0782) (2.2800,1.0954) (2.3400,1.1121) (2.4000,1.1283) (2.4600,1.1440) (2.5200,1.1593) (2.5800,1.1742) (2.6400,1.1887) (2.7000,1.2028) (2.7600,1.2166) (2.8200,1.2300) (2.8800,1.2431) (2.9400,1.2559) (3.0000,1.2685) (3.0000,0.0000)} -- cycle;
      \fill[white, path fading=west] (axis cs:4.6,0.004) rectangle (axis cs:5.3,1.95);
      \fill[white] (axis cs:5.29,0.004) rectangle (axis cs:5.5,1.95);
      \addplot[cborange, very thick, forget plot] coordinates {(3,0) (3,1.2685)};

      \draw[densely dotted, black!60] (axis cs:0,0.65) -- (axis cs:5.6,0.65);

      \addplot[au, forget plot, domain=1:1.8, samples=40] {capbase(x)};
      \addplot[au, forget plot, domain=1.8:3.6, samples=40] {capbase(x)+0.156};
      \addplot[au, forget plot, domain=3.6:4.4, samples=30] {capbase(x)+0.296};
      \addplot[au, forget plot, domain=4.4:5.4, samples=30] {capbase(x)+0.416};
      \addplot[au, forget plot, domain=1:5.4, samples=80] {capbdd(x)};
      \addplot[au, forget plot] coordinates {(1,0) (1,0.25)};
      \addplot[au, forget plot] coordinates {(1.8,0.7837) (1.8,0.8617)};
      \addplot[au, forget plot] coordinates {(3.6,1.3801) (3.6,1.5201)};

      \addplot[openpt, forget plot] coordinates
        {(1,0.35) (1.8,0.9397) (4.4,1.7606)};
      \addplot[fullpt, forget plot] coordinates
        {(1,0.25) (1.8,0.8617) (3.6,1.5201) (4.4,1.6406) (1,0.13)};

      \node[anchor=west] at (axis cs:5.4,1.86) {$\errorB_2$};
      \node[anchor=north west] at (axis cs:5.4,0.64) {$\errorB_1$};
    \end{axis}
  \end{tikzpicture}
  \caption{Illustration of $\errorB$-achievable rate--cost pairs corresponding to the capacity--cost functions in Fig.~\ref{fig:capacity-curves}, for the asymptotically uniform cost constraint and the two error bounds $\errorB_1 < \errorB_2$. The pairs for $\errorB_1$ (dark blue) form a subset of those for $\errorB_2$ (light and dark blue). Solid boundaries and filled dots belong to the sets. Open dots do not belong to the sets, and neither does the boundary segment between an open dot and the filled dot below it. Under the asymptotic cost constraint, these segments and the open dots belong to the sets as well. Under the uniform cost constraint, the pairs with $\costB < \costB^{\mathrm{u}}$ (orange, hatched) are not achievable, since these cost bounds are not admissible.}
  \label{fig:achievability-regions}
\end{figure}
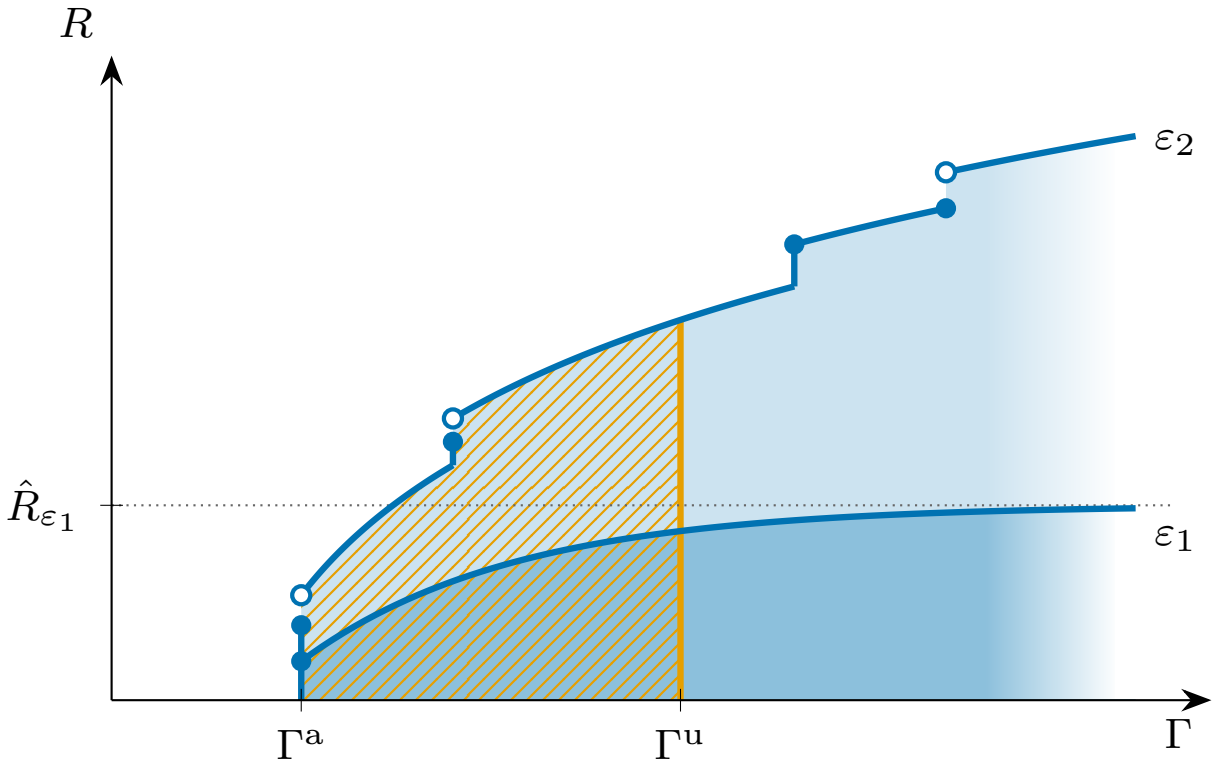

\begin{proposition}[Inverse of $\errorB$-cost floor]
    Let $\sigma \in \{ \mathrm{u}, \mathrm{au}, \mathrm{a}\}$, $\errorB \in [0,1)$ and $\channel$ be a general channel. For any $\costB \in \Cdomain^{\sigma}$ it holds that
    \begin{equation}
        \Capacity^{\sigma}_{\errorB} (\costB) \leq \Capacity^{\sigma}_{\errorB} (\costB +) = \sup \{ \CodeRate\in \hat{\Fdomain}_{\errorB} \mid \Floor^{\sigma}_{\errorB}(\CodeRate) \leq \costB \}
    \end{equation}
    with equality in the case $\sigma = \mathrm{a}$. In particular, $\Capacity^{\mathrm{a}}_{\errorB}$ is the right-continuous generalized inverse of $\Floor^{\mathrm{a}}_{\errorB}$. Moreover, if $\costB> \inf \Cdomain^{\sigma}$, then
    \begin{equation}
        \Capacity^{\sigma}_{\errorB} (\costB) \geq \Capacity^{\sigma}_{\errorB} (\costB -) = \sup \{ \CodeRate\in \hat{\Fdomain}_{\errorB} \mid \Floor^{\sigma}_{\errorB}(\CodeRate) < \costB \} .
    \end{equation}
    \label{prop:inverse-cost-floor}
\end{proposition}
\begin{IEEEproof}
    For $\CodeRate\in[0,\infty)$, let
	\begin{equation*}
		\mathcal{\Floor}^{\sigma}_{\errorB}(\CodeRate)\coloneqq\{\costB \in\Cdomain^{\sigma}\mid\Capacity^{\sigma}_{\errorB}(\costB)\ge\CodeRate\}.
	\end{equation*}
	By \eqref{eq:floor-set-identity} and \eqref{eq:Fdomain-union-identity}, $\mathcal{\Floor}_{\errorB}(\CodeRate)\neq\emptyset$ if and only if $\CodeRate \in \hat{\Fdomain}_{\errorB}$, and then $\Floor^{\sigma}_{\errorB}(\CodeRate)=\inf \mathcal{\Floor}^{\sigma}_{\errorB}(\CodeRate)$. Since $\Cdomain^{\sigma}$ is an upper interval and $\Capacity^{\sigma}_{\errorB}$ is non-decreasing, $\mathcal{\Floor}_{\errorB}(\CodeRate)$ is an upper interval, so it contains every $\costB$ that is strictly larger than its infimum, i.e.,
    \begin{equation}
      (\Floor^{\sigma}_{\errorB}(\CodeRate) , \infty)   \subseteq \mathcal{\Floor}^{\sigma}_{\errorB}(\CodeRate) .
    \end{equation}

	For the upper bound, monotonicity gives $\Capacity^{\sigma}_{\errorB}(\costB)\leq \Capacity^{\sigma}_{\errorB}(\costB+)$. We show that
	\begin{equation}
		\{\CodeRate \in \hat{\Fdomain}_{\errorB}\mid\Floor^{\sigma}_{\errorB}(\CodeRate) \leq \costB\}=\{\CodeRate\in[0,\infty)\mid \CodeRate \leq \Capacity^{\sigma}_{\errorB}(\costB+)\}.
		\label{eq:floor-sublevel-right-limit}
	\end{equation}
	Let $\CodeRate\in\hat{\Fdomain}_{\errorB}$ with $\Floor^{\sigma}_{\errorB}(\CodeRate) \leq \costB$, and let $\delta>0$. Since $\costB + \delta > \inf\mathcal{\Floor}^{\sigma}_{\errorB}(\CodeRate)$, we have $\costB + \delta \in \mathcal{\Floor}^{\sigma}_{\errorB}(\CodeRate)$, i.e., $\Capacity^{\sigma}_{\errorB}(\costB+\delta)\ge\CodeRate$. Letting $\delta \searrow 0$ yields $\CodeRate \leq \Capacity^{\sigma}_{\errorB}(\costB+)$. Conversely, let $\CodeRate\in[0,\infty)$ with $\CodeRate \leq \Capacity^{\sigma}_{\errorB}(\costB+)$. By monotonicity, $\Capacity^{\sigma}_{\errorB}(\costB+\delta) \geq \CodeRate$ which implies $\CodeRate \in \hat{\Fdomain}_{\errorB}$ and $\costB+\delta \in \mathcal{\Floor}^{\sigma}_{\errorB}(\CodeRate)$ for every $\delta>0$. Taking the infimum yields $\Floor^{\sigma}_{\errorB}(\CodeRate) \leq \costB+\delta$ for every $\delta>0$, i.e., $\Floor^{\sigma}_{\errorB}(\CodeRate) \leq \costB$. This proves \eqref{eq:floor-sublevel-right-limit}. The supremum of the right-hand set is $\Capacity^{\sigma}_{\errorB}(\costB+)$, which proves the first claim.

	For $\sigma=\mathrm a$, the function $\Capacity^{\mathrm a}_{\errorB}$ is right-continuous by Prop.~\ref{prop:constraint-comparison}(ii), so $\Capacity^{\mathrm a}_{\errorB}(\costB)=\Capacity^{\mathrm{a}}_{\errorB}(\costB+)$.

    For the lower bound let $\costB>\inf\Cdomain^{\sigma}$, and denote
	\begin{equation*}
		\mathcal{L}^{\sigma}_{\errorB}(\costB)\coloneqq\{\CodeRate\in\hat{\Fdomain}_{\errorB}\mid\Floor^{\sigma}_{\errorB}(\CodeRate)<\costB\}.
	\end{equation*}
	We first show that
	\begin{equation}
		\mathcal{L}^{\sigma}_{\errorB}(\costB)=\bigcup_{\substack{\delta>0:\\ \costB-\delta\in\Cdomain^{\sigma}}}\{\CodeRate\in[0,\infty)\mid\CodeRate\le\Capacity^{\sigma}_{\errorB}(\costB-\delta)\}.
		\label{eq:floor-strict-sublevel-left-limit}
	\end{equation}
	Let $\CodeRate\in\mathcal{L}^{\sigma}_{\errorB}(\costB)$. Since $\inf\mathcal{\Floor}^{\sigma}_{\errorB}(\CodeRate)=\Floor^{\sigma}_{\errorB}(\CodeRate)<\costB$, there is $\delta>0$ with $\costB-\delta\in\mathcal{\Floor}^{\sigma}_{\errorB}(\CodeRate)$, i.e., $\costB-\delta\in\Cdomain^{\sigma}$ and $\CodeRate\le\Capacity^{\sigma}_{\errorB}(\costB-\delta)$. Conversely, let $\delta>0$ with $\costB-\delta\in\Cdomain^{\sigma}$, and let $\CodeRate\in[0,\infty)$ with $\CodeRate\le\Capacity^{\sigma}_{\errorB}(\costB-\delta)$. Then $\costB-\delta\in\mathcal{\Floor}^{\sigma}_{\errorB}(\CodeRate)$. Hence $\CodeRate\in\hat\Fdomain_{\errorB}$ and $\Floor^{\sigma}_{\errorB}(\CodeRate)\le\costB-\delta<\costB$, i.e., $\CodeRate\in\mathcal{L}^{\sigma}_{\errorB}(\costB)$. Since $\Cdomain^{\sigma}$ is an upper interval and $\Capacity^{\sigma}_{\errorB}$ is non-decreasing, the left limit satisfies
	\begin{equation*}
		\Capacity^{\sigma}_{\errorB}(\costB-)=\sup\{\Capacity^{\sigma}_{\errorB}(\costB-\delta)\mid\delta>0,\ \costB-\delta\in\Cdomain^{\sigma}\}\le\Capacity^{\sigma}_{\errorB}(\costB),
	\end{equation*}
	where the set in the middle is non-empty because $\costB>\inf\Cdomain^{\sigma}$. Each set in the union \eqref{eq:floor-strict-sublevel-left-limit} contains $0$ and has supremum $\Capacity^{\sigma}_{\errorB}(\costB-\delta)$. Hence $\sup\mathcal{L}^{\sigma}_{\errorB}(\costB)=\Capacity^{\sigma}_{\errorB}(\costB-)$.
\end{IEEEproof}

The asymmetry between Propositions~\ref{prop:inverse-capacity} and~\ref{prop:inverse-cost-floor} reflects the different formulations of the rate and cost criteria. Fig.~\ref{fig:achievability-regions} illustrates this asymmetry. Because rates are only required to hold in the liminf in \eqref{eq:asymptotic-rate-error-constraints-achievability}, the rate sets are closed by Lemma \ref{lem:rate-sets}(iv), i.e., the supremum $\Capacity^{\sigma}_{\errorB}(\costB)$ of code rates is attained whenever it is finite.
The cost constraint, in contrast, is formulated asymptotically only for $\sigma=\mathrm{a}$, which gives right-continuity of $\Capacity^{\mathrm{a}}_{\errorB}$ by Proposition~\ref{prop:constraint-comparison} and thus equality in Proposition~\ref{prop:inverse-cost-floor}. For $\sigma\in\{\mathrm{u},\mathrm{au}\}$, the $\errorB$-cost floor determines $\Capacity^{\sigma}_{\errorB}$ only at its points of continuity, which follows by virtue of Prop.~\ref{prop:constraint-comparison}(iv).

\begin{figure}[!t]
	\centering
	\subfloat[]{%
		\begin{tikzpicture}
			\begin{axis}[
				capcostfig,
				scale only axis,
				width=0.36\columnwidth, height=0.34\columnwidth,
				xmin=0, xmax=4.9, ymin=0, ymax=1.62,
				xtick={1,2.2,3.6},
				xticklabels={$A_1$, $A_2$, $A_3$},
				ytick={0.3679,0.8093,1.3244},
				yticklabels={$A_1/e$, $A_2/e$, $A_3/e$},
				xlabel={$\costB$},
				x label style={at={(axis description cs:1,0)}, anchor=north east},
				]
				\addlegendimage{au}\addlegendentry{$\Capacity^{\sigma}$}
				\addplot[au, forget plot] coordinates {(0,0) (1,0)};
				\addplot[au, forget plot] coordinates {(1,0.3679) (2.2,0.3679)};
				\addplot[au, forget plot] coordinates {(2.2,0.8093) (3.6,0.8093)};
				\addplot[au, forget plot] coordinates {(3.6,1.3244) (4.6,1.3244)};
				\addplot[openpt, forget plot] coordinates
				{(1,0) (2.2,0.3679) (3.6,0.8093)};
				\addplot[fullpt, forget plot] coordinates
				{(1,0.3679) (2.2,0.8093) (3.6,1.3244)};
			\end{axis}
		\end{tikzpicture}%
		\label{fig:poisson-peak-capacity}}%
	\hfil
	\subfloat[]{%
		\begin{tikzpicture}
			\begin{axis}[
				capcostfig,
				scale only axis,
				width=0.4\columnwidth, height=0.34\columnwidth,
				xmin=0, xmax=1.75, ymin=0, ymax=4.5,
				xtick={0.3679,0.8093,1.3244},
				xticklabels={$A_1/e$, $A_2/e$, $A_3/e$},
				ytick={1,2.2,3.6},
				yticklabels={$A_1$, $A_2$, $A_3$},
				xlabel={$\CodeRate$},
				x label style={at={(axis description cs:1,0)}, anchor=north east},
				]
				\addlegendimage{au}\addlegendentry{$\Floor^{\sigma}$}
				\draw[densely dotted, black!60] (axis cs:1.3244,0) -- (axis cs:1.3244,4.3);
				\addplot[au, forget plot] coordinates {(0,1) (0.3679,1)};
				\addplot[au, forget plot] coordinates {(0.3679,2.2) (0.8093,2.2)};
				\addplot[au, forget plot] coordinates {(0.8093,3.6) (1.3244,3.6)};
				\addplot[openpt, forget plot] coordinates
				{(0,1) (0.3679,2.2) (0.8093,3.6)};
				\addplot[fullpt, forget plot] coordinates
				{(0,0) (0.3679,1) (0.8093,2.2) (1.3244,3.6)};
			\end{axis}
		\end{tikzpicture}%
		\label{fig:poisson-peak-floor}}
	\caption{Capacity--cost function (a) and cost floor (b) of the continuous-time Poisson channel without dark current, with input intensities in $\{0, A_1, A_2, A_3\}$ and peak cost $\costfun_t(x^t) = \sup_{s \in (0,t]} x^t(s)$. Both functions are the same for all $\sigma \in \{\mathrm{u}, \mathrm{au}, \mathrm{a}\}$. The capacity--cost function is a right-continuous staircase with $\Capacity^{\sigma}(\costB) = A_k/e$ for $\costB \in [A_k, A_{k+1})$. The cost floor is its left-continuous generalized inverse with $\Floor^{\sigma}(\CodeRate) = A_k$ for $\CodeRate \in (A_{k-1}/e, A_k/e]$ and $\Floor^{\sigma}(0) = 0$. Rates above $\hat{\CodeRate}_0 = A_3/e$ are not feasible. Filled dots mark function values, and open dots exclude one-sided continuity. Capacity values and code rates are expressed in nats per unit time.}
	\label{fig:poisson-peak}
\end{figure}
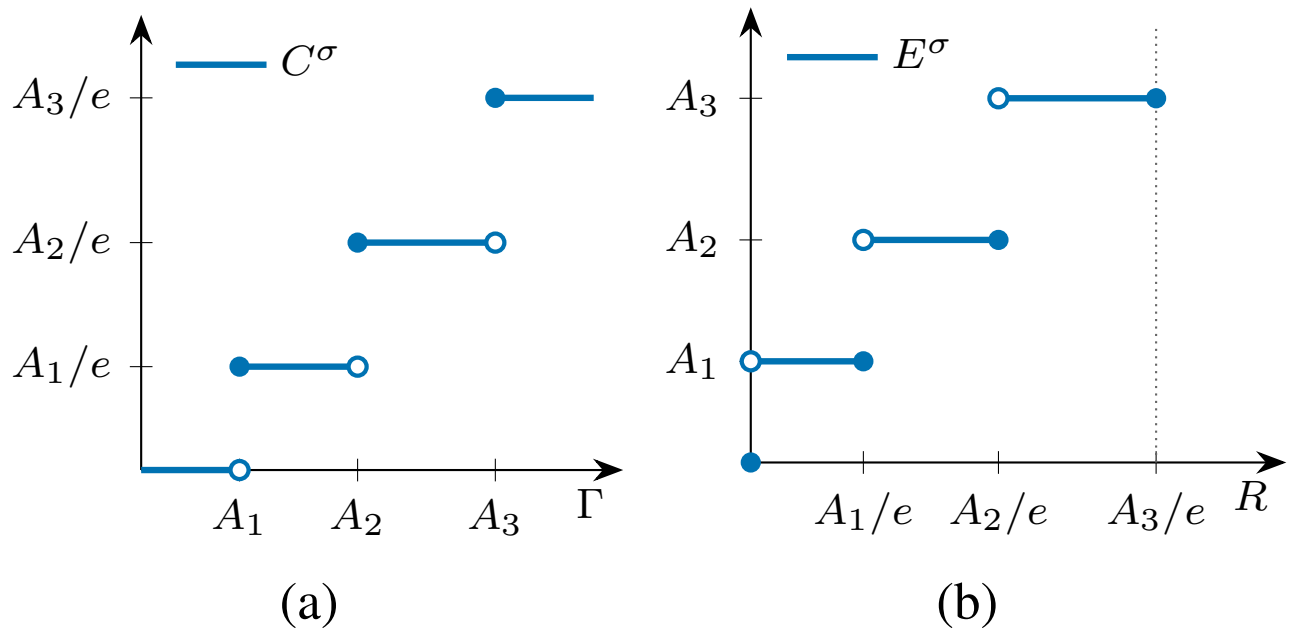

We exemplify Propositions~\ref{prop:inverse-capacity} and~\ref{prop:inverse-cost-floor} for a capacity--cost function with discontinuities by the continuous-time Poisson channel without dark current, that we already introduced at the end of Sec.~\ref{subsec:codes-to-criteria}. Let the input signal space $\mathcal{X}^t=\mathcal{I}^t$ be the c\`agl\`ad functions from $(0,t]$ to the finite set $\mathcal{A}$, which serve as time-varying intensities of an inhomogeneous Poisson process. For each message $\msgR \in \msgSet_t$ the intensity $\lambda_{\msgR}$ be its deterministic encoding, and the Poisson counting trajectory be the output signal of the channel.

Consider the peak cost $\costfun_t(x^t) = \sup_{s \in (0,t]} x^t(s)$. In the example with finite $\mathcal{A}$ this cost function induces the same constraint under every $\sigma \in \{\mathrm{u}, \mathrm{au}, \mathrm{a}\}$, and $\costB^{\mathrm{u}}= \costB^{\mathrm{a}}=0$ since $0 \in \mathcal{A}$. The capacity of the Poisson channel with intensities on the continuous state space $[0,A]$ for $A>0$, i.e., with temporally uniform peak cost constraint and cost bound $A$, is $A/e$ (in nats per unit time) \cite{davis1980capacity,wyner1988capacity}. It is approached by on--off signaling between $0$ and $A$ in the limit of infinite switching rates. For $\costB \in [A_k, A_{k+1})$, where $k \in \{0, \dots, L\}$ and $A_{L+1}\coloneqq \infty$, the admissible intensities in $\mathcal{X}^t$ jump between states in $\{A_{l} \mid 0 \leq l \leq k\} \subset [0, A_k]$. Under this restriction, on--off signaling between $0$ and $A_k$ is admissible, so that the capacity equals $A_k/e$. Since the zero signal has zero cost, $\costB^{\mathrm{a}} = \costB^{\mathrm{u}} = 0$, and we obtain for every $\sigma$
\begin{align}
	\Capacity^{\sigma}(\costB) &= A_k/e, & \costB &\in [A_k, A_{k+1}), \; k \in \{0, \dots, L\},\\
	\Floor^{\sigma}(\CodeRate) &= A_k, & \CodeRate &\in (A_{k-1}/e, A_k/e], \; k \in \{1, \dots, L\},
\end{align}
with $\Floor^{\sigma}(0) = 0$ and $\hat{\Fdomain}_0 = [0, A_L/e]$, as illustrated in Fig.~\ref{fig:poisson-peak}. Under the peak cost the capacity--cost function is right-continuous staircase, and the cost floor is its left-continuous generalized inverse.

As a second practical example of the capacity--cost duality and the role of cost-admissibility and rate-feasibility domains, we replace the peak cost by the time-averaged cost
\begin{equation}
	\costfun_t(x^t) = \frac{1}{\tau + t}\Bigl(\kappa + \int_0^t x^t(s)\,\dd s \Bigr)
\end{equation}
with additional preparation cost $\kappa>0$ and a preparation phase of duration $\tau>0$. The minimal block cost $\underline{\costfun}_t=\kappa/(\tau + t)$ is attained by the zero signal. Consequently, $\costB^{\mathrm{u}} = \kappa/\tau$ with $\Cdomain^{\mathrm{u}} = [\kappa/\tau,\infty)$, and $\costB^{\mathrm{a}} = 0$ with $\Cdomain^{\mathrm{a}} = [0,\infty)$ and $\Cdomain^{\mathrm{au}} = (0,\infty)$ by Proposition~\ref{prop:cost-admissibility-domains}.

Since the contribution of $\kappa$ vanishes as $t \to \infty$, the asymptotic cost constraint merely bounds the time-averaged intensity by $\costB$. More precisely, let $\tilde{\costfun}_t(x^t) = \frac{1}{t}\int_0^t x^t(s)\,\dd s$ be the time-averaged cost for $\kappa = \tau = 0$. Since the peak intensity is still confined by the largest level $A_L \in \mathcal{A}$, we have $0 \leq \tilde{\costfun}_t \leq A_L$, and thus
\begin{equation}
	\sup_{x^t} \bigl|\costfun_t(x^t) - \tilde{\costfun}_t(x^t)\bigr| = \sup_{x^t} \frac{\lvert \kappa - \tau \tilde{\costfun}_t(x^t)\rvert}{\tau + t} \leq \frac{\max\{\kappa, \tau A_L\}}{\tau + t},
\end{equation}
which vanishes as $t \to \infty$. Hence, the same families of codes satisfy the asymptotic cost constraint for $\costfun$ and $\tilde{\costfun}$, so that both cost functions have the same $\Capacity^{\mathrm{a}}$.

For $\tilde{\costfun}$ and intensities on the continuous state space $[0, A_L]$, Davis~\cite{davis1980capacity} and Wyner~\cite[Eq.~(1.6)]{wyner1988capacity} determined the capacity--cost function under the uniform cost constraint. As before, this capacity remains valid for intensities on $\mathcal{A}$, since on--off signaling between $0$ and $A_L$ is optimal. The zero signal attains $\tilde{\costfun}_t = 0$ for all $t>0$, so that $\Tilde{\Cdomain}^{\mathrm{u}}=[0,\infty)$. Moreover, this capacity--cost function is continuous, and hence equals $\Capacity^{\mathrm{a}}$ by Proposition~\ref{prop:constraint-comparison}. Applying Proposition~\ref{prop:constraint-comparison}(iii) and (iv) to $\costfun$ then yields, for $\sigma \in \{\mathrm{u}, \mathrm{au}, \mathrm{a}\}$,
\begin{equation}
	\Capacity^{\sigma}(\costB) =
	\begin{cases}
		\costB \log(A_L/\costB), & \text{if } \costB \in \Cdomain^{\sigma} \cap (0, A_L/e],\\
		A_L/e, & \text{if } \costB \in \Cdomain^{\sigma} \cap (A_L/e, \infty),
	\end{cases}
\end{equation}
with $\Capacity^{\mathrm{a}}(0) = 0$. In particular, if $\kappa/\tau \geq A_L/e$, then $\Capacity^{\mathrm{u}} = A_L/e$ on $\Cdomain^{\mathrm{u}}$.

\begin{figure}[!t]
	\centering
	\subfloat[]{%
		\begin{tikzpicture}
			\begin{axis}[
				capcostfig,
				scale only axis,
				width=0.42\columnwidth, height=0.34\columnwidth,
				xmin=0, xmax=2.5, ymin=0, ymax=1.85,
				legend style={at={(0.23,0.03)}, anchor=south west},
				xtick={0.5,1.32437,1.95},
				xticklabels={$\kappa_1/\tau$, $A_3/e$, $\kappa_2/\tau$},
				ytick={1.32437},
				yticklabels={$A_3/e$},
				xlabel={$\costB$},
				x label style={at={(axis description cs:1,0)}, anchor=north east},
				]
				\addlegendimage{au}\addlegendentry{$\Capacity^{\mathrm{au}}$}
				\addlegendimage{u}\addlegendentry{$\Capacity^{\mathrm{u}}$ ($\kappa_1$)}
				\addlegendimage{u2}\addlegendentry{$\Capacity^{\mathrm{u}}$ ($\kappa_2$)}
				\draw[densely dotted, black!35] (axis cs:0.5,0) -- (axis cs:0.5,0.98706);
				\draw[densely dotted, black!35] (axis cs:1.95,0) -- (axis cs:1.95,1.32437);
				\addplot[au, forget plot, domain=0.0005:1.32437, samples=120] {x*ln(3.6/x)};
				\addplot[au, forget plot] coordinates {(1.32437,1.32437) (2.38,1.32437)};
				\addplot[u, forget plot, domain=0.5:1.32437, samples=60] {x*ln(3.6/x)};
				\addplot[u, forget plot] coordinates {(1.32437,1.32437) (2.38,1.32437)};
				\addplot[u2, forget plot] coordinates {(1.95,1.32437) (2.38,1.32437)};
				\addplot[openpt, forget plot] coordinates {(0,0)};
				\addplot[fullptu, forget plot] coordinates {(0.5,0.98706)};
				\addplot[fullptu2, forget plot] coordinates {(1.95,1.32437)};
			\end{axis}
		\end{tikzpicture}%
		\label{fig:poisson-overhead-capacity}}%
	\hfil
	\subfloat[]{%
		\begin{tikzpicture}
			\begin{axis}[
				capcostfig,
				scale only axis,
				width=0.34\columnwidth, height=0.34\columnwidth,
				xmin=0, xmax=1.8, ymin=0, ymax=2.25,
				legend style={at={(0.03,0.82)}, anchor=north west},
				xtick={1.32437},
				xticklabels={$A_3/e$},
				ytick={0.5,1.32437,1.95},
				yticklabels={$\kappa_1/\tau$, $A_3/e$, $\kappa_2/\tau$},
				xlabel={$\CodeRate$},
				x label style={at={(axis description cs:1,0)}, anchor=north east},
				]
				\addlegendimage{au}\addlegendentry{$\Floor^{\mathrm{au}}$}
				\addlegendimage{u}\addlegendentry{$\Floor^{\mathrm{u}}$ ($\kappa_1$)}
				\addlegendimage{u2}\addlegendentry{$\Floor^{\mathrm{u}}$ ($\kappa_2$)}
				\draw[densely dotted, black!60] (axis cs:1.32437,0) -- (axis cs:1.32437,2.15);
				\addplot[au, forget plot, variable=\t, domain=0.0005:1.32437, samples=120]
				({\t*ln(3.6/\t)}, {\t});
				\addplot[u, forget plot] coordinates {(0,0.5) (0.98706,0.5)};
				\addplot[u, forget plot, variable=\t, domain=0.5:1.32437, samples=60]
				({\t*ln(3.6/\t)}, {\t});
				\addplot[fullpt, forget plot] coordinates {(0,0) (1.32437,1.32437)};
				\addplot[fullptu, forget plot] coordinates {(0,0.5)};
				\addplot[u2, forget plot] coordinates {(0,1.95) (1.32437,1.95)};
				\addplot[fullptu2, forget plot] coordinates {(0,1.95) (1.32437,1.95)};
			\end{axis}
		\end{tikzpicture}%
		\label{fig:poisson-overhead-floor}}
	\caption{Capacity--cost functions (a) and cost floors (b) for the Poisson channel of Fig.~\ref{fig:poisson-peak} with the time-averaged cost $\costfun_t(x^t) = \bigl(\int_0^t x^t(s)\,\dd s + \kappa\bigr)/(\tau + t)$, including an additional preparation with duration duration $\tau>0$ and cost $\kappa \in \{\kappa_1, \kappa_2\}$ such that $\kappa_1/\tau < A_3/e < \kappa_2/\tau$. The asymptotic constraint is not shown, since $\Capacity^{\mathrm{a}} = \Capacity^{\mathrm{au}}$ on $(0,\infty)$, $\Capacity^{\mathrm{a}}(0) = 0$, and $\Floor^{\mathrm{a}} = \Floor^{\mathrm{au}}$.}
	\label{fig:poisson-overhead}
\end{figure}
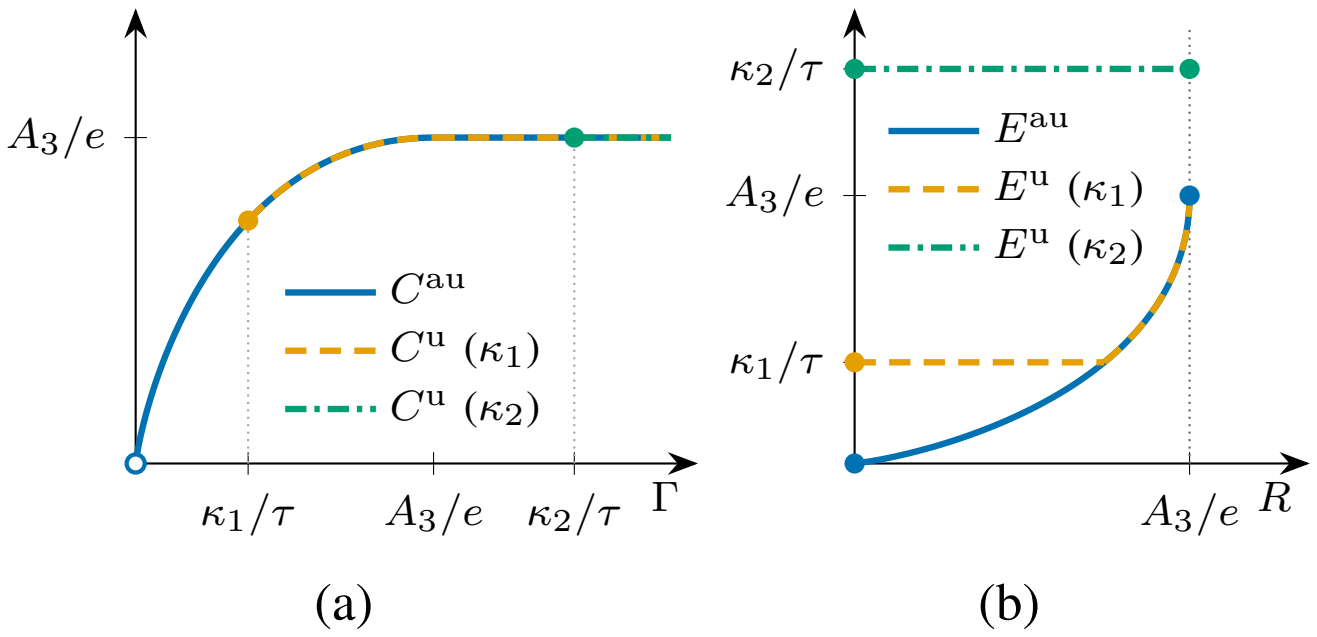

For $\sigma \in \{\mathrm{au}, \mathrm{a}\}$, the cost floor is the inverse of $\costB \mapsto \costB \log(A_L/\costB)$ on $(0, A_L/e]$, i.e.,
\begin{equation}
	\Floor^{\sigma}(\CodeRate) = -\frac{\CodeRate}{W_{-1}(-\CodeRate/A_L)}, \qquad \CodeRate \in (0, A_L/e],
\end{equation}
where $W_{-1}$ is the lower branch of the Lambert W function, and $\Floor^{\sigma}(0) = 0$. By Proposition~\ref{prop:floor-continuity-cross-relations}(iii), $\Floor^{\mathrm{u}} = \max\{\Floor^{\mathrm{au}}, \kappa/\tau\}$, so that the preparation cost dominates the uniform cost floor at low rates and, if $\kappa/\tau \geq A_L/e$, even on the entire interval $[0, A_L/e]$. Exemplary capacity--cost functions and cost floor functions are shown in Fig.~\ref{fig:poisson-overhead}.

\subsection{$\errorB$-cost floor theorems}
\noindent
The $\errorB$-capacity theorems maximize the $\errorB$-inf-information rate over the set $\searchSp^{\sigma}(\costB)$ in \eqref{eq:def-distribution-search-spaces}, which imposes the cost constraint~$\sigma$ with bound~$\costB$ on collections of auxiliary input distributions by requiring each $\mu^{X}_t$ to satisfy $\mu^{X}_t (\sigSp_t(\costB_t) ) =1$ for some $(\costB_t)_{t\in\T}\in\mathcal{G}^{\sigma}(\costB)$. For the $\errorB$-cost floor, the roles of rate and cost are exchanged, and the cost becomes the objective. To this end, we lift the cost functionals $\costK$ from single blocks to  collections $\bm{\mu}^X \in \bigtimes_{t \in \T}\pSet(\mathcal{X}^t)$ by introducing the non-negative functional
\begin{equation}
    \costKK^{\sigma}[\bm{\mu}^X] \coloneqq
    \begin{cases}
        \sup_{t \in \T} \costK[\mu^{X}_t] & \text{if } \sigma = \mathrm{u},\\
        \limsup_{t \to \infty} \costK[\mu^{X}_t] & \text{if } \sigma \in \{\mathrm{au}, \mathrm{a} \} .
    \end{cases}
    \label{eq:def-collection-cost-functional}
\end{equation}
By the representations of $\searchSp^{\sigma}(\costB)$ below \eqref{eq:cost-admissibility-pSet-relation}, we have
\begin{equation}
    \costKK^{\sigma}[\bm{\mu}^X] \le \costB \quad \Leftrightarrow \quad \bm{\mu}^X \in \searchSp^{\sigma}(\costB), \qquad \sigma \in \{ \mathrm{u},\mathrm{a} \},
    \label{eq:collection-cost-functional-sublevel}
\end{equation}
for every $\costB\in[0,\infty)$. For $\sigma=\mathrm{au}$, only the inclusions
\begin{equation}
    \{\bm{\mu}^X \mid \costKK^{\mathrm{au}}[\bm{\mu}^X] < \costB\} \subseteq \searchSp^{\mathrm{au}}(\costB) \subseteq \{\bm{\mu}^X \mid \costKK^{\mathrm{au}}[\bm{\mu}^X] \le \costB\}
    \label{eq:collection-cost-functional-sublevel-au}
\end{equation}
hold, since $\limsup_{t\to\infty}\costK[\mu^X_t]=\inf_{t_0\in\T}\sup_{t\ge t_0}\costK[\mu^X_t]$. If this infimum is attained, then the equivalence \eqref{eq:collection-cost-functional-sublevel} also holds for $\sigma=\mathrm{au}$. In all three cases, $\costKK^{\sigma}[\bm{\mu}^X]$ is can be represented in terms of $\costB \mapsto \searchSp^\sigma(\costB)$ via
\begin{equation}
    \costKK^{\sigma}[\bm{\mu}^X] = \inf\{\costB \in [0,\infty) \mid \bm{\mu}^X \in \searchSp^{\sigma}(\costB)\}
    \label{eq:collection-cost-functional-search-spaces}
\end{equation}
with $\inf\emptyset \coloneqq \infty$.

While the cost constraint is induced by cost functions $\costfun_t$, $t \in \T$, the rate constraint is not induced by a function on the signal space. Hence, the rate constraint cannot be expressed by a restriction of the signal sets as in $\pSet(\sigSp_t(\costB))$. Instead, we restrict the auxiliary input distributions directly and use the $\errorB$-information quantile \eqref{eq:def-epsilon-information-quantile} as a \emph{rate--fidelity functional} on $\pSet(\mathcal{X}^t)$. It is related to operational code rates and error probabilities only through bounds whose excess terms vanish asymptotically (see Lemma~\ref{lem:feinstein-restricted} and Theorem~\ref{thm:verdu-han-randomized}). For $t \in \T$, $\errorB \in [0,1)$ and $\CodeRate \in \R$, we define the timepoint-wise superlevel sets
\begin{equation}
    \searchSp^{\I}_{t}(\errorB, \CodeRate) \coloneqq \{ \mu^{X}_t \in \pSet(\mathcal{X}^t) \mid \MIQ_{\errorB}[\mu^{X}_t] \geq \CodeRate \},
    \label{eq:def-blockwise-rate-search-space}
\end{equation}
and, for collections $\bm{\mu}^X$,
\begin{equation}
    \searchSp^{\I}(\errorB, \CodeRate) \coloneqq \Bigl\{ \bm{\mu}^X \in \bigtimes_{t \in \T}\pSet(\mathcal{X}^t) \Bigm| \infIR_{\errorB}[\bm{\mu}^X] \geq \CodeRate \Bigr\} .
    \label{eq:def-rate-search-space}
\end{equation}
Analogously to \eqref{eq:collection-cost-functional-search-spaces}, the $\errorB$-inf-information rate has the representation
\begin{equation}
    \infIR_{\errorB}[\bm{\mu}^X] = \sup \{ \CodeRate \in [0,\infty) \mid \bm{\mu}^X \in \searchSp^{\I}(\errorB, \CodeRate) \} .
    \label{eq:inf-infromation-rate-search-space-version}
\end{equation}

Moreover, the collection-level sets are related to the timepoint-wise sets as follows, with a proof given in the Appendix.
\begin{proposition}
    Let $\errorB \in [0,1)$ and $\CodeRate \in [0,\infty)$. Then
    \begin{equation}
        \searchSp^{\I}(\errorB, \CodeRate) = \bigcap_{\delta \in (0,1-\errorB)} \bigcup_{t_0 \in \T} \biggl[ \bigtimes_{s<t_0} \pSet(\mathcal{X}^s) \times \bigtimes_{t \geq t_0} \searchSp^{\I}_{t} (\errorB + \delta, \CodeRate - \delta) \biggr] .
        \label{eq:rate-search-space-product}
    \end{equation}
    \label{prop:rate-search-space-product}
\end{proposition}

The sets $\searchSp^{\I}(\errorB, \CodeRate)$ reflect the operational rate and fidelity requirements only asymptotically, analogously to \eqref{eq:asymptotic-rate-error-constraints-achievability}, and on the level of $\errorB$-achievability without cost constraint. More generally, $\errorB$-achievability of $(\CodeRate,\costB)$, which requires the existence of a code family that meets the rate, fidelity, and cost requirements, is equivalent to the existence of a single collection of auxiliary input distributions that meets both the rate--fidelity requirements and the cost constraints on the distribution level.

\begin{theorem}[Distributional $\errorB$-achievability]
    Let $\sigma\in\{\mathrm u,\mathrm{au},\mathrm a\}$, $\errorB\in[0,1)$, $\CodeRate,\costB\in[0,\infty)$ and $\channel$ be a general channel. Then $(\CodeRate,\costB)$ is $\errorB$-achievable under~$\sigma$ if and only if
    \begin{equation}
        \searchSp^{\sigma}(\costB)\cap\searchSp^{\I}(\errorB,\CodeRate)\neq\emptyset .
    \end{equation}
    In this case, $(\CodeRate,\costB)$ is $\errorB$-achievable under~$\sigma$ with deterministic codes.
    \label{thm:distributional-achievability}
\end{theorem}
\begin{IEEEproof}
    The forward implication follows by a similar argument as Lemma \ref{lem:converse-part}. Let $(\codeR_t)_{t\in\T}$ be a family of $(\msgB_t,t,\errorB_t,\costB_t)$-codes that $\errorB$-achieves $(\CodeRate,\costB)$ under~$\sigma$, and let $\gamma>0$. By Corollary~\ref{cor:cost-constraint-induced-distribution}, $\bm{\mu}^{\codeR}\in\searchSp^{\sigma}(\costB)$. Since $\liminf_{t\to\infty}\frac{1}{t}\log\msgB_t\ge\CodeRate$, there exists a $t_0\in\T$ such that $\frac{1}{t}\log\msgB_t\ge\CodeRate-\gamma$ for all $t\ge t_0$. With $F_t(\alpha)\coloneqq\mu^{XY}_t(\tfrac{1}{t}\MID_t\le\alpha)$ for $\mu^X_t=\mu^{\codeR}_t$, Theorem~\ref{thm:verdu-han-randomized} yields $F_t(\CodeRate-2\gamma)\le\errorB_t+e^{-\gamma t}$ for all $t\ge t_0$, and hence $\limsup_{t\to\infty}F_t(\CodeRate-2\gamma)\le\errorB$. Thus $\infIR_{\errorB}[\bm{\mu}^{\codeR}]\ge\CodeRate-2\gamma$ for every $\gamma>0$, which implies, $\bm{\mu}^{\codeR}\in\searchSp^{\I}(\errorB,\CodeRate)$.

    For the reverse implication, let $\bm{\mu}^X\in\searchSp^{\sigma}(\costB)\cap\searchSp^{\I}(\errorB,\CodeRate)$. Then $\costB\in\Cdomain^{\sigma}$ by Corollary~\ref{cor:cost-constraint-induced-distribution}. If $\CodeRate=0$, then $(0,\costB)$ is $\errorB$-achievable under~$\sigma$ with deterministic codes by Lemma~\ref{lem:cost-admissibility}. If $\CodeRate>0$, the proof of Lemma~\ref{lem:direct-part} constructs a collection $(\detEncoder_t, \detDecoder_t)_{t \in \T}$ of deterministic codes that $\errorB$-achieve $(\CodeRate,\costB)$ under~$\sigma$, since it only uses $\bm{\mu}^X\in\searchSp^{\sigma}(\costB)$ and $0<\CodeRate\le\infIR_{\errorB}[\bm{\mu}^X]$.
\end{IEEEproof}

Theorem~\ref{thm:distributional-achievability} characterizes the entire $\errorB$-achievable region on the distribution level. In particular, the $\errorB$-capacity and the $\errorB$-cost floor are the two descriptions of its boundary: For $\costB\in\Cdomain^{\sigma}$, respectively $\CodeRate\in \hat{\Fdomain}_{\errorB}$, this yields
\begin{align}
    \Capacity^{\sigma}_{\errorB}(\costB) &= \sup\{\CodeRate\in[0,\infty)\mid\searchSp^{\sigma}(\costB)\cap\searchSp^{\I}(\errorB,\CodeRate)\neq\emptyset\}, \label{eq:capacity-distributional}\\
    \Floor^{\sigma}_{\errorB}(\CodeRate) &= \inf\{\costB\in[0,\infty)\mid\searchSp^{\sigma}(\costB)\cap\searchSp^{\I}(\errorB,\CodeRate)\neq\emptyset\}. \label{eq:floor-distributional}
\end{align}
In this sense, Theorem~\ref{thm:distributional-achievability} is a set-level version of the first-order coding theorem for general channels, similar to the classical memoryless multiple-access coding theorem \cite[Thm.~14.4]{csiszar2011information}. To our knowledge, coding theorems have not been stated in this form for rate--cost problems or under $\errorB$-achievability. It relates the operational and the distributional perspective on achievability through an equivalence and contains the $\errorB$-capacity and the $\errorB$-cost floor as its boundary descriptions. Expressing the infimum in \eqref{eq:floor-distributional} through the collections in the $\costB$-independent set $\searchSp^{\I}(\errorB,\CodeRate)$ yields the following dual counterpart of Theorem~\ref{thm:epsilon-capacity-formula-randomized}.
\begin{theorem}[$\errorB$-cost floor with randomized codes]
    Let $\sigma \in \{ \mathrm{u}, \mathrm{au}, \mathrm{a}\}$ with $\Cdomain^{\sigma} \neq \emptyset$, $\errorB \in [0,1)$ and $\channel$ be a general channel. Then, for all $\CodeRate \in \hat{\Fdomain}_{\errorB}$,
    \begin{equation}
        \Floor^{\sigma}_{\errorB}(\CodeRate) = \inf_{\bm{\mu}^X \in \searchSp^{\I}(\errorB, \CodeRate)} \costKK^{\sigma}[\bm{\mu}^X] .
    \end{equation}
    Moreover, $\Floor^{\sigma}_{\errorB}$ equals the $\errorB$-cost floor under restriction of $\errorB$-achievability to deterministic codes.
    \label{thm:epsilon-cost-floor-randomized}
\end{theorem}

\begin{IEEEproof}
    By the definition of $\Fdomain^{\sigma}_{\errorB}$ and Theorem~\ref{thm:distributional-achievability}, it holds that $\CodeRate\in\Fdomain^{\sigma}_{\errorB}$ if and only if $\searchSp^{\sigma}(\costB)\cap\searchSp^{\I}(\errorB,\CodeRate)\neq\emptyset$ for some $\costB\in[0,\infty)$. Equivalently, by \eqref{eq:collection-cost-functional-search-spaces}, $\CodeRate\in\Fdomain^{\sigma}_{\errorB}$ if and only if $\costKK^{\sigma}[\bm{\mu}^X]<\infty$ for some $\bm{\mu}^X\in\searchSp^{\I}(\errorB,\CodeRate)$. Moreover, $\Fdomain^{\sigma}_{\errorB}=\hat\Fdomain_{\errorB}$ by Proposition~\ref{prop:rate-admissibility}.
    
    Now let $\CodeRate\in\hat\Fdomain_{\errorB}$. For every $\costB\in[0,\infty)$ with $\searchSp^{\sigma}(\costB)\cap\searchSp^{\I}(\errorB,\CodeRate)\neq\emptyset$, there exists some $\bm{\mu}^X\in\searchSp^{\I}(\errorB,\CodeRate)$ with $\bm{\mu}^X\in\searchSp^{\sigma}(\costB)$, and hence $\costKK^{\sigma}[\bm{\mu}^X]\le\costB$ by \eqref{eq:collection-cost-functional-search-spaces}. Thus $\inf_{\bm{\mu}^X\in\searchSp^{\I}(\errorB,\CodeRate)}\costKK^{\sigma}[\bm{\mu}^X]\le\costB$ for all such $\costB$. Taking the infimum over all $\costB$ with $\searchSp^{\sigma}(\costB)\cap\searchSp^{\I}(\errorB,\CodeRate)\neq\emptyset$ yields $\inf_{\bm{\mu}^X\in\searchSp^{\I}(\errorB,\CodeRate)}\costKK^{\sigma}[\bm{\mu}^X]\le\Floor^{\sigma}_{\errorB}(\CodeRate)$ by \eqref{eq:floor-distributional}.

	Conversely, let $\bm{\mu}^X\in\searchSp^{\I}(\errorB,\CodeRate)$ with $\costKK^{\sigma}[\bm{\mu}^X]<\infty$. If $\costB>\costKK^{\sigma}[\bm{\mu}^X]$, then $\bm{\mu}^X\in\searchSp^{\sigma}(\costB)$ by \eqref{eq:collection-cost-functional-sublevel} and \eqref{eq:collection-cost-functional-sublevel-au}. Hence $\searchSp^{\sigma}(\costB)\cap\searchSp^{\I}(\errorB,\CodeRate)\neq\emptyset$, and \eqref{eq:floor-distributional} yields $\Floor^{\sigma}_{\errorB}(\CodeRate)\le\costB$. Letting $\costB\searrow\costKK^{\sigma}[\bm{\mu}^X]$ and taking the infimum over $\bm{\mu}^X\in\searchSp^{\I}(\errorB,\CodeRate)$ gives $\Floor^{\sigma}_{\errorB}(\CodeRate)\le\inf_{\bm{\mu}^X\in\searchSp^{\I}(\errorB,\CodeRate)}\costKK^{\sigma}[\bm{\mu}^X]$.

	The statement on deterministic codes follows from the last part of Theorem~\ref{thm:distributional-achievability}.
\end{IEEEproof}

An analogous argument based on \eqref{eq:capacity-distributional} and \eqref{eq:inf-infromation-rate-search-space-version} recovers Theorem~\ref{thm:epsilon-capacity-formula-randomized}, including its statement on deterministic codes.

As the counterpart of \eqref{eq:time-wise-quantile-capacity}, we introduce for a general channel $\channel$ and $\errorB \in (0,1)$ the function
\begin{align}
    \tFloor_{\errorB} &\colon \T \times [0,\infty) \to [0, \infty], \label{eq:time-wise-quantile-floor} \\
    (t, \CodeRate) &\mapsto
    \begin{cases}
        \inf_{\mu^{X}_t \in \searchSp^{\I}_{t}(\errorB,\CodeRate)} \costK[\mu^{X}_t] & \text{if } \searchSp^{\I}_{t}(\errorB,\CodeRate) \neq \emptyset,\\
        \infty & \text{else.}
    \end{cases} \nonumber
\end{align}
That is, $\tFloor_{\errorB}(t,\CodeRate)$ is the minimal cost of an auxiliary input distribution on $\mathcal{X}^t$ whose $\errorB$-information quantile is at least~$\CodeRate$. For fixed $t \in \T$, $\tFloor_{\errorB}(t,\CodeRate)$ is non-increasing in $\errorB$ and non-decreasing in $\CodeRate$ by the respective effects that these parameters have on the size of $\searchSp^{\I}_{t}(\errorB,\CodeRate)$. With \eqref{eq:time-wise-quantile-floor} we obtain the dual counterpart of Theorem \ref{thm:information-quantile-epsilon-capacity}.

\begin{theorem}[Information-quantile representation of the $\errorB$-cost floor]
    Let $\sigma \in \{ \mathrm{au}, \mathrm{a}\}$ with $\Cdomain^{\sigma} \neq \emptyset$, $\errorB \in [0,1)$ and $\channel$ be a general channel. Then
    \begin{equation}
        \Floor^{\sigma}_{\errorB}(\CodeRate) = \lim_{\delta \searrow 0} \limsup_{t \to \infty} \tFloor_{\errorB+ \delta} \bigl(t, (\CodeRate-\delta)^{+}\bigr), \qquad \CodeRate \in \hat{\Fdomain}_{\errorB} 
        \label{eq:quantile-floor-a}
    \end{equation}
    with $a^{+} \coloneqq \max\{a,0\}$ for any $a \in \R$. If additionally $\Cdomain^{\mathrm{u}}\neq\emptyset$, then
    \begin{equation}
        \Floor^{\mathrm{u}}_{\errorB}(\CodeRate) = \max \Bigl\{ \lim_{\delta \searrow 0} \limsup_{t \to \infty} \tFloor_{\errorB+ \delta} \bigl(t, (\CodeRate-\delta)^{+}\bigr), \costB^{\mathrm{u}} \Bigr\}
        \label{eq:quantile-floor-u}
    \end{equation}
    for all $\CodeRate \in \hat{\Fdomain}_{\errorB}$.
    \label{thm:information-quantile-cost-floor}
\end{theorem}

\begin{IEEEproof}
    Let $\CodeRate \in \hat{\Fdomain}_{\errorB}$. By \eqref{eq:cdomain-a} and \eqref{eq:cdomain-au}, $\Cdomain^{\sigma}\neq\emptyset$ implies $\costB^{\mathrm a}<\infty$ for both $\sigma\in\{\mathrm{au},\mathrm a\}$, and hence $\Floor^{\mathrm{au}}_{\errorB}=\Floor^{\mathrm{a}}_{\errorB}$ by Proposition~\ref{prop:floor-continuity-cross-relations}(ii). It therefore suffices to consider $\sigma=\mathrm a$. The case of the uniform cost constraint then directly follows by Proposition~\ref{prop:floor-continuity-cross-relations}(iii).

    We first consider the case $\CodeRate=0$. Let $t\in\T$, $\errorB'\in(0,1)$ and $x^t\in\mathcal{X}^t$. For the Dirac measure $\mu^X_t=\delta_{x^t}$ we have $\mu^{XY}_t=\mu^{X\times Y}_t$, so that $\MID_t=0$ holds $\mu^{XY}_t$-almost surely and thus $\MIQ_{\errorB'}[\delta_{x^t}]=0$. Hence $\delta_{x^t}\in\searchSp^{\I}_t(\errorB',0)$ with $\costK[\delta_{x^t}]=\costfun_t(x^t)$. Because $x^t\in\mathcal{X}^t$ was arbitrary, \eqref{eq:minimal-block-cost-costK} yields $\tFloor_{\errorB'}(t,0)=\underline{\costfun}_t$. With \eqref{eq:cost-admissibility-bounds} and since $(0-\delta)^+=0$ for every $\delta>0$, the right-hand side of \eqref{eq:quantile-floor-a} equals $\limsup_{t\to\infty}\underline{\costfun}_t=\costB^{\mathrm a}$ for $\CodeRate=0$, which equals $\Floor^{\mathrm a}_{\errorB}(0)$ by Proposition~\ref{prop:error-floor-zero-rate}.

    Now consider $\CodeRate>0$ and let $\Delta\coloneqq\min\{\CodeRate,1-\errorB\}$, so that $(\CodeRate-\delta)^+=\CodeRate-\delta$ for all $\delta\in(0,\Delta)$. Since $\errorB'\mapsto\MIQ_{\errorB'}[\mu^X_t]$ is non-decreasing, $\searchSp^{\I}_t(\errorB+\delta,\CodeRate-\delta)$ is non-decreasing in $\delta$. In turn, $\delta \mapsto \tFloor_{\errorB+ \delta}(t, \CodeRate-\delta)$ is non-increasing, which implies
    \begin{equation*}
        L \coloneqq \lim_{\delta \searrow 0} \limsup_{t \to \infty} \tFloor_{\errorB+ \delta}(t, \CodeRate-\delta) = \sup_{\delta \in (0,\Delta)} \limsup_{t \to \infty} \tFloor_{\errorB+ \delta}(t, \CodeRate-\delta).
    \end{equation*}
    By Theorem~\ref{thm:epsilon-cost-floor-randomized} and \eqref{eq:def-collection-cost-functional},
    \begin{equation*}
        \Floor^{\mathrm a}_{\errorB}(\CodeRate)=\inf_{\bm{\mu}^X\in\searchSp^{\I}(\errorB,\CodeRate)}\limsup_{t\to\infty}\costK[\mu^X_t].
    \end{equation*}

    We first show ``$\geq$''. Let $\bm{\mu}^X\in\searchSp^{\I}(\errorB,\CodeRate)$ and $\delta\in(0,\Delta)$ arbitrary. By Proposition~\ref{prop:rate-search-space-product}, there exists $t_0\in\T$ such that $\mu^X_t\in\searchSp^{\I}_t(\errorB+\delta,\CodeRate-\delta)$, and hence $\costK[\mu^X_t]\ge\tFloor_{\errorB+\delta}(t,\CodeRate-\delta)$, for all $t\ge t_0$. Taking the limsup and subsequently the supremum over $\delta\in(0,\Delta)$ yields $\limsup_{t\to\infty}\costK[\mu^X_t]\ge L$. The inequality follows by the arbitrariness of $\bm{\mu}^X\in\searchSp^{\I}(\errorB,\CodeRate)$.

    For the reverse inequality, note that $L\le\Floor^{\mathrm a}_{\errorB}(\CodeRate)<\infty$, and fix some $\costB>L$ arbitrarily. It suffices to show that there exists $\bm{\mu}^X\in\searchSp^{\I}(\errorB,\CodeRate)$ such that $\limsup_{t\to\infty}\costK[\mu^X_t]\le\costB$. Let $(\delta_k)_{k\in\N}\subset(0,\Delta)$ be a strictly decreasing sequence with $\lim_{k\to\infty}\delta_k=0$. Then, for all $k\in\N$, it holds that $\limsup_{t\to\infty}\tFloor_{\errorB+\delta_k}(t,\CodeRate-\delta_k)\le L<\costB$. Thus, for all $k\in\N$ there exists a $t_k\in\T$ such that $\tFloor_{\errorB+\delta_k}(t,\CodeRate-\delta_k)<\costB$ for every $t\ge t_k$. In particular, $\searchSp^{\I}_t(\errorB+\delta_k,\CodeRate-\delta_k)\neq\emptyset$ for these $t$. Now set $T_k\ge\max\{t_1,\dots,t_k\}$ such that $(T_k)_{k\in\N}$ is strictly increasing with $\lim_{k\to\infty}T_k=\infty$. For all $t\in[T_k,T_{k+1})$ choose
    \begin{equation*}
        \mu^X_t\in\searchSp^{\I}_t(\errorB+\delta_k,\CodeRate-\delta_k) \quad\text{s.t.}\quad \costK[\mu^X_t]<\costB ,
    \end{equation*}
    and for $t<T_1$ choose $\mu^X_t\in\pSet(\mathcal{X}^t)$ arbitrary.

    By construction, $\costK[\mu^X_t]<\costB$ for all $t\ge T_1$, so that $\limsup_{t\to\infty}\costK[\mu^X_t]\le\costB$. It remains to show $\bm{\mu}^X\in\searchSp^{\I}(\errorB,\CodeRate)$. Let $\delta\in(0,1-\errorB)$ be arbitrary and choose $k_0\in\N$ with $\delta_{k_0}\le\delta$. For every $t\ge T_{k_0}$ there is some $k\ge k_0$ with $t\in[T_k,T_{k+1})$, and hence
    \begin{equation*}
        \mu^X_t\in\searchSp^{\I}_t(\errorB+\delta_k,\CodeRate-\delta_k)\subseteq\searchSp^{\I}_t(\errorB+\delta,\CodeRate-\delta),
    \end{equation*}
    since $\delta_k\le\delta$. By Proposition~\ref{prop:rate-search-space-product}, this implies $\bm{\mu}^X\in\searchSp^{\I}(\errorB,\CodeRate)$.
\end{IEEEproof}

As for the $\errorB$-capacity, the optimization over collections of auxiliary input distributions thus decomposes into separate optimizations over $\pSet(\mathcal{X}^t)$ for each block duration~$t$, followed by limits in $t$ and $\delta$.

For every block duration $t \in \T$, error bound $\errorB \in [0,1)$ and code size $\msgB \in \N$, we further define the minimum cost
\begin{equation}
	\Floor^{\ast}(t, \errorB, \msgB) \coloneqq \inf\{ \costB \mid \text{an $(\msgB, t, \errorB, \costB)$-code exists} \}
	\label{eq:one-shot-minimum-cost}
\end{equation}
with $\inf \emptyset \coloneqq \infty$. Eq. \eqref{eq:one-shot-minimum-cost} is the dual of \eqref{eq:one-shot-epsilon-capacity} and may further be rewritten as the infimum of cost bounds of $\errorB$-block achievable rate--cost pairs (see Definition \ref{def:block-achievability}). It can be bounded from both sides by the blockwise $\errorB$-cost floor function \eqref{eq:time-wise-quantile-floor}.
\begin{theorem}[One-shot bounds on the minimum cost]
	Let $t \in \T$ and $\msgB \in \N$. Then, for $\errorB_1 \in (0,1)$ and $\errorB_2 \in [0,1)$, the minimum cost satisfies
	\begin{align}
		\Floor^{\ast}(t, \errorB_1, \msgB) \leq& \inf_{\delta \in (0, \errorB_1)} \tFloor_{\errorB_1 - \delta}\Bigl(t, \frac{1}{t} \log \frac{2\msgB}{\delta}\Bigr), \label{eq:one-shot-floor-upper}\\
		\Floor^{\ast}(t, \errorB_2, \msgB) \geq& \sup_{\delta \in (0, 1 - \errorB_2)} \tFloor_{\errorB_2 + \delta}\Bigl(t, \Bigl(\frac{1}{t} \log (\delta\msgB)\Bigr)^{+}\Bigr) \label{eq:one-shot-floor-lower}
	\end{align}
	\label{thm:one-shot-floor-bounds}
    with $a^{+} \coloneqq \max\{a,0\}$ for any $a \in \R$.
\end{theorem}

\begin{IEEEproof}
    For the upper bound, let $\delta \in (0, \errorB_1)$, $\errorB \coloneqq \errorB_1 - \delta$ and $\gamma \coloneqq \frac{1}{t} \log \frac{1}{\delta}$. We show that $\Floor^{\ast}(t, \errorB_1, \msgB) \leq \tFloor_{\errorB}\bigl(t, \frac{1}{t} \log \frac{2\msgB}{\delta}\bigr)$ for any $\delta$. By \eqref{eq:time-wise-quantile-floor}, this is trivial if $\searchSp^{\I}_t\bigl(\errorB, \frac{1}{t} \log \frac{2\msgB}{\delta}\bigr) = \emptyset$. Otherwise, it suffices to show $\Floor^{\ast}(t, \errorB_1, \msgB) \leq \costK[\mu^X_t]$ for every $\mu^X_t \in \searchSp^{\I}_t\bigl(\errorB, \frac{1}{t} \log \frac{2\msgB}{\delta}\bigr)$. Since this is trivial if $\costK[\mu^X_t] = \infty$, let $\costB \coloneqq \costK[\mu^X_t] < \infty$.
    
    Then $\mu^X_t \in \pSet(\sigSp_t(\costB))$ by \eqref{eq:restricted-block-input-probability-and-cost-functional}, and
	\begin{equation*}
		\alpha \coloneqq \frac{1}{t} \log \msgB + \gamma = \frac{1}{t} \log \frac{\msgB}{\delta} < \frac{1}{t} \log \frac{2\msgB}{\delta} \leq \MIQ_{\errorB}[\mu^X_t] .
	\end{equation*}
	Hence, \eqref{eq:def-epsilon-information-quantile} yields $\mu^{XY}_t(\frac{1}{t}\MID_t \leq \alpha) \leq \errorB$, and thus, Lemma~\ref{lem:feinstein-restricted} with $\sigSp_t = \sigSp_t(\costB)$ grants a deterministic code with $|\msgSet_t| = \msgB$, codebook in $\sigSp_t(\costB)$ and maximum error probability at most $\errorB + \delta = \errorB_1$, i.e., an $(\msgB, t, \errorB_1, \costB)$-code. Consequently, $\Floor^{\ast}(t, \errorB_1, \msgB) \leq \costK[\mu^X_t]$.
	
	For the lower bound, let $\delta \in (0, 1 - \errorB_2)$, $\errorB \coloneqq \errorB_2 + \delta$, $\gamma \coloneqq \frac{1}{t} \log \frac{1}{\delta}$ and $\CodeRate \coloneqq \bigl(\frac{1}{t} \log (\delta\msgB)\bigr)^{+}$. We show that $\tFloor_{\errorB}(t, \CodeRate) \leq \Floor^{\ast}(t, \errorB_2, \msgB)$ for any $\delta$. By \eqref{eq:one-shot-minimum-cost}, this is trivial if there is no $(\msgB, t, \errorB_2, \costB)$-code for any $\costB \in [0,\infty)$. Hence, it suffices to show $\tFloor_{\errorB}(t, \CodeRate) \leq \costB$ for every $\costB<\infty$ for which an $(\msgB, t, \errorB_2, \costB)$-code $\codeR_t = (\randEncoder_t, \randDecoder_t)$ exists.

    By Lemma~\ref{lem:cost-constraint-induced-distribution-timepoint-0}, its induced input distribution of such a code $\codeR_t$ satisfies $\costK[\mu^{\codeR}_t] \leq \costB$, and Theorem~\ref{thm:verdu-han-randomized} together with \eqref{eq:def-epsilon-information-quantile} yields
\begin{equation*}
	\MIQ_{\errorB}[\mu^{\codeR}_t] \geq \frac{1}{t} \log \msgB - \gamma = \frac{1}{t} \log (\delta\msgB) .
\end{equation*}
If $\delta\msgB \geq 1$, then $\mu^{\codeR}_t \in \searchSp^{\I}_t(\errorB, \CodeRate)$, and hence $\tFloor_{\errorB}(t, \CodeRate) \leq \costK[\mu^{\codeR}_t] \leq \costB$ by \eqref{eq:time-wise-quantile-floor}. If $\delta\msgB < 1$, then $\CodeRate = 0$, and $\tFloor_{\errorB}(t, 0) = \underline{\costfun}_t \leq \costK[\mu^{\codeR}_t] \leq \costB$ by \eqref{eq:minimal-block-cost-costK}.
\end{IEEEproof}

\section{Conclusion} \label{sec:conclusion}
We have extended the general $\errorB$-capacity--cost formulas of Verd\'u and Han to continuous time, randomized codes and temporally non-uniform cost constraints, and complemented them by the dual perspective of the minimum cost at which a rate is achievable. Both perspectives follow from an equivalent characterization of $\errorB$-achievability on the space of collections of input distributions. The minimum cost and the capacity--cost function are related through generalized inverses. Randomized codes for which the cost bound must be satisfied almost surely do not achieve higher rates than deterministic ones. Whether randomization can increase the $\varepsilon$-capacity under other generalized cost criteria is a separate question.

The temporal formulation of the cost constraint mainly determines which cost bounds are admissible. Such admissibility regions may differ between uniform and asymptotic cost constraints, for example if initial costs are high. On the pairwise intersections of these cost-admissibility domains, the $\errorB$-capacity--cost functions agree up to at most countably many exceptions. The $\errorB$-minimum-cost functions differ only at rates whose minimum cost under the asymptotic constraints is a cost bound that is not admissible under the uniform constraint.

Our results rely on the setting of \cite{verdu1994general}, in which each code is used for a single, isolated transmission. Codes are therefore not required to be robust against intersymbol interference from preceding transmissions or against unknown channel states. This can be relevant for physical channels with long memory, such as molecular channels in which signaling molecules from earlier transmissions persist. For stationary channels, robustness against intersymbol interference from preceding transmissions has been established in \cite{kadota1972coding,mittelbach2018coding}, and compound channels with channel state information at the receiver have been treated with information-spectrum methods in \cite{loyka2016general}. To our knowledge, intersymbol interference between successive transmissions has not yet been addressed for general channels, in particular not under temporally non-uniform cost constraints.

The information-quantile representations replace the optimization over sequences of input distributions by separate optimizations for each block duration, both for the capacity--cost function and for the minimum cost. Each of these optimizations is still carried out over distributions on an entire signal space, and closed-form solutions can only be expected for specific channel models. However, restricting the optimization for each block duration to a family of input distributions with finitely many parameters, for which the information density of that block duration can be evaluated, yields lower bounds on the capacity--cost function and upper bounds on the minimum cost. These bounds can be estimated by simulating the information density for each block duration.

For biochemical signaling, the present theorems apply to continuous-time channels such as stochastic chemical reaction networks and molecular communication channels that are used without feedback. Such channels are often non-stationary and need not be information-stable, so that their capacity--cost function and minimum cost generally require the general formulas established here. The cost function may describe the energy expended to generate a signal and the expected energy required to propagate it through the channel.

A natural extension concerns coding with feedback, which arises in biochemical networks with reciprocal interactions between sender and receiver species. Since the encoder then adapts to the noisy fed-back outputs, the relation between codes and input distributions, on which our cost functional relies, has to be revisited. Finally, in energy-limited coding, the total cost of each codeword, rather than the cost per unit time, is bounded, while the transmission time is not constrained \cite{verdu1990channel,polyanskiy2011minimum}. To our knowledge, it is open how the minimum energy per nat in energy-limited coding over general channels compares to the minimum cost per nat $\Floor^{\sigma}_{\errorB}(\CodeRate)/\CodeRate$ of block coding at a fixed rate $\CodeRate>0$.

{\appendix[Technical proofs] \label{app:technical-proofs}
\begin{IEEEproof}[Proof of Lemma \ref{lemma:epsilon-liminf-quantile}]
	For brevity, let $F_t(\alpha) \coloneqq \mu_t(A_t \leq \alpha)$ for $\alpha \in \R$, and
	$g(\costB) \coloneqq \liminf_{t \to \infty} q^{+}_{t}(\costB)$ for $\costB \in [0,1)$. Further denote
	\begin{equation*}
		\mathcal{A}_\errorB \coloneqq \{ \alpha \in \R \mid \limsup_{t \to \infty} F_t(\alpha) \leq \errorB \}.
	\end{equation*}
	Then, $\sup \mathcal{A}_{\errorB} = (\bm{\mu}, \errorB) \text{-} \liminf_{t \to \infty} \, A_t$.
	
	For all $t \in \T$, $\costB \in [0,1)$ and $\alpha \in \R$ we have the implications
	\begin{align}
		F_t(\alpha) \leq \costB \quad &\implies \quad \alpha \leq q^{+}_{t}(\costB) ,
		\label{eq:epsilon-liminf-quantile-1} \\
		\alpha < q^{+}_{t}(\costB) \quad &\implies \quad F_t(\alpha) \leq \costB .
		\label{eq:epsilon-liminf-quantile-2}
	\end{align}
	Moreover, each $q^{+}_{t}$ is non-decreasing. As the liminf preserves pointwise inequalities, $g$ is non-decreasing as well. Hence $\lim_{\delta \searrow 0} g(\errorB + \delta)$ exists in $[-\infty, \infty]$ and equals $\inf_{\delta \in (0, 1-\errorB)} g(\errorB + \delta)$. It therefore suffices to show
	\begin{equation*}
		\sup \mathcal{A}_{\errorB} = \inf_{\delta \in (0,1-\errorB)} g(\errorB + \delta) .
	\end{equation*}
	
	Let $\alpha \in \mathcal{A}_\errorB$ and $\delta \in (0, 1-\errorB)$. Since $\limsup_{t \to \infty} F_t(\alpha) \leq \errorB < \errorB + \delta$, there is $t_0 \in \T$ with $F_t(\alpha) \leq \errorB + \delta$ for all $t \geq t_0$. By \eqref{eq:epsilon-liminf-quantile-1}, $\alpha \leq q^{+}_{t}(\errorB + \delta)$ for all $t \geq t_0$, hence $\alpha \leq g(\errorB + \delta)$. As $\delta$ was arbitrary, $\alpha \leq \inf_{\delta \in (0,1-\errorB)} g(\errorB + \delta)$. Taking the supremum over $\alpha \in \mathcal{A}_\errorB$ gives $\sup \mathcal{A}_\errorB \leq \inf_{\delta \in (0,1-\errorB)} g(\errorB + \delta)$. If $\mathcal{A}_\errorB = \emptyset$, the inequality is trivial.
	
	For the reverse bound, if $\inf_{\delta \in (0,1-\errorB)} g(\errorB + \delta) = -\infty$, there is nothing to show. Otherwise, let $\delta \in (0, 1-\errorB)$ and $\alpha \in \R$ with $\alpha < \inf_{\delta \in (0,1-\errorB)} g(\errorB + \delta)$. Then $\alpha < g(\errorB + \delta)$, so by the definition of the liminf there is $t_0 \in \T$ with $\alpha < q^{+}_{t}(\errorB + \delta)$ for all $t \geq t_0$. By \eqref{eq:epsilon-liminf-quantile-2}, $F_t(\alpha) \leq \errorB + \delta$ for all $t \geq t_0$, so $\limsup_{t \to \infty} F_t(\alpha) \leq \errorB + \delta$. As $\delta$ was arbitrary, $\limsup_{t \to \infty} F_t(\alpha) \leq \errorB$, and thus, $\alpha \in \mathcal{A}_\errorB$. Since this holds for every $\alpha \in \R$ below $\inf_{\delta \in (0,1-\errorB)} g(\errorB + \delta)$, we obtain $\sup \mathcal{A}_{\errorB} \geq \inf_{\delta \in (0,1-\errorB)} g(\errorB + \delta)$.
\end{IEEEproof}

For $\sigma\in\{\mathrm u,\mathrm{au},\mathrm a\}$, $\errorB\in[0,1)$, and $\costB\ge0$, let
\begin{equation}
	\mathcal{C}^{\sigma}_{\errorB}(\costB)\coloneqq\bigl\{\CodeRate\in[0,\infty) : (\CodeRate,\costB)\text{ is $\errorB$-achiev. under }\sigma\bigr\},
    \label{eq:achievable-rate-sets}
\end{equation}
so that $\costB\in\Cdomain^{\sigma}$ if and only if $\mathcal{C}^{\sigma}_{\errorB}(\costB)\neq\emptyset$, and $\Capacity^{\sigma}_{\errorB}(\costB)=\sup\mathcal{C}^{\sigma}_{\errorB}(\costB)$ for $\costB\in\Cdomain^{\sigma}$. 

\begin{lemma}
	Let $\sigma\in\{\mathrm u,\mathrm{au},\mathrm a\}$, $\errorB\in[0,1)$, and $\costB\in[0,\infty)$. Then:
	\begin{enumerate}
		\item[(i)] $\mathcal{C}^{\sigma}_{\errorB}(\costB)\subseteq\mathcal{C}^{\sigma}_{\errorB}(\costB')$ for $\costB\le\costB'$, and $\mathcal{C}^{\sigma}_{\errorB}(\costB)$ is an interval containing $0$ whenever it is non-empty.
		\item[(ii)] $\mathcal{C}^{\mathrm u}_{\errorB}(\costB)\subseteq\mathcal{C}^{\mathrm{au}}_{\errorB}(\costB)\subseteq\mathcal{C}^{\mathrm a}_{\errorB}(\costB)\subseteq\mathcal{C}^{\mathrm{au}}_{\errorB}(\costB+\delta)$ for every $\delta>0$. Moreover, if $\mathcal{C}^{\mathrm{u}}_{\errorB}(\costB) \neq \emptyset$, then $\mathcal{C}^{\mathrm{u}}_{\errorB}(\costB)=\mathcal{C}^{\mathrm{au}}_{\errorB}(\costB)$.
		\item[(iii)] $\mathcal{C}^{\mathrm a}_{\errorB}(\costB)=\bigcap_{\delta>0}\mathcal{C}^{\mathrm a}_{\errorB}(\costB+\delta)$.
		\item[(iv)] If $\mathcal{C}^{\sigma}_{\errorB}(\costB)$ is non-empty and bounded, then
		\begin{equation}
			\mathcal C^{\sigma}_{\errorB}(\costB)=\bigl[0,\Capacity^{\sigma}_{\errorB}(\costB)\bigr].
			\label{eq:closed-rate-sets}
		\end{equation}
	\end{enumerate}
	\label{lem:rate-sets}
\end{lemma}
\begin{IEEEproof}
	(i) A family of codes satisfying the cost constraint with bound $\costB$ also satisfies it with bound $\costB'$, and lowering the required rate preserves achievability.
    
	(ii) The first two inclusions follow by the implication chain between the different cost constraints. For the third inclusion, let $\delta>0$ and consider a family of $(\msgB_t, t, \errorB_t, \costB_t)$-codes with $\limsup_{t \to \infty} \costB_t\leq \costB$. Then there is $t_0 \in \T$ with $\sup_{t \geq t_0}\costB_t \leq \costB+\delta$, so the same codes satisfy the asymptotically uniform constraint with bound $\costB+\delta$. For the equality, let $\mathcal{C}^{\mathrm{u}}_{\errorB}(\costB)\neq\emptyset$, and let $\CodeRate\in\mathcal{C}^{\mathrm{au}}_{\errorB}(\costB)$ be achieved by a family $(\codeR_t)_{t \in \T}$ of $(\msgB_t, t, \errorB_t, \costB_t)$-codes. Then there is $t_0 \in \T$ with $\sup_{t \geq t_0}\costB_t \leq \costB$.
    Since $\mathcal{C}^{\mathrm u}_{\errorB}(\costB)\neq\emptyset$, there are $(\msgB'_t, t, \errorB'_t, \costB'_t)$-codes $\codeR'_t$ with $\costB'_t \leq \costB$ for all $t\in\T$. Replacing $\codeR_t$ by $\codeR'_t$ for $t<t_0$ yields a family that satisfies the uniform constraint with bound $\costB$. Hence $\CodeRate\in\mathcal{C}^{\mathrm{u}}_{\errorB}(\costB)$.
    
	(iii) The inclusion $\subseteq$ follows from (i). Conversely, let $\CodeRate\in\mathcal{C}^{\mathrm a}_{\errorB}(\costB+\delta)$ for all $\delta >0$ and let $\delta_{k} \coloneqq 1/k$ for all $k \in \N$. For each $k \in \N$ exists a family of $(\msgB^{(k)}_t, t, \errorB^{(k)}_t, \costB^{(k)}_{t})$-codes with $\liminf_{t \to \infty} \frac{1}{t} \log \msgB^{(k)}_t \geq \CodeRate$, $\limsup_{t \to \infty} \errorB^{(k)}_t \leq \errorB$ and $\limsup_{t \to \infty} \costB^{(k)}_{t} \leq \costB + \delta_k$. From this $k$-indexed collection of code sequences, we construct a single family of $(\msgB_t, t, \errorB_t, \costB_t)$-codes satisfying $\limsup_{t \to \infty} \costB^{(k)}_{t} \leq \costB$. For each $k \in \N$ choose $t_k \in \T$ such that $\frac{1}{t} \log \msgB^{(k)}_t \geq \CodeRate - 1/k$, $\errorB^{(k)}_t \leq \errorB + 1/k$ and $\costB^{(k)}_t \leq \costB + \frac{2}{k}$ for all $t \geq t_k$. Then define the increasing sequence $(T_k)_{k \in \N}$ such that $T_k \geq \max \{t_1, \dots, t_k \}$ and $\lim_{k \to \infty} T_k=\infty$, and fix the family of codes such that
    \begin{equation*}
        (\msgB_t, t, \errorB_t, \costB_t) = (\msgB^{(k)}_t, t, \errorB^{(k)}_t, \costB^{(k)}_{t}) \text{ for all } T_k \leq t < T_{k+1},
    \end{equation*}
    as well as $(\msgB_t, t, \errorB_t, \costB_t) = (\msgB^{(1)}_t, t, \errorB^{(1)}_t, \costB^{(1)}_{t})$ for $t < T_1$. This diagonally constructed code achieves $(\CodeRate,\costB)$ with error bound $\errorB$ under the asymptotic cost constraint, i.e., $\CodeRate \in \mathcal{C}^{\mathrm{a}}_{\errorB}$.

    (iv) We use a diagonal code construction. For each $k\in\N$, we have $\max\{\Capacity^{\sigma}_{\errorB}(\costB) -\frac1{2k},0\}\in\mathcal{C}^{\sigma}_{\errorB}(\costB)$ by (i), so there exists a family of $(\msgB^{(k)}_t, t, \errorB^{(k)}_t, \costB^{(k)}_{t})$-codes that achieves this rate under $\sigma$ with cost bound $\costB$. Now choose $t_k \in \T$ such that for all $t \geq t_k$, $\frac{1}{t} \log \msgB^{(k)}_t \geq \Capacity^{\sigma}_{\errorB}(\costB) - 1/k$, $\errorB^{(k)}_t \leq \errorB + 1/k$, and
    \begin{equation}
        \costB^{(k)}_t \leq
        \begin{cases}
            \costB & \text{if } \sigma = \mathrm{au}\\
            \costB + 1/k & \text{if } \sigma = \mathrm{a}.
        \end{cases}
    \end{equation}
    No condition on $\costB^{(k)}_t$ is required for $\sigma = \mathrm{u}$. The construction in (iii) yields a family of codes with $\liminf_{t\to\infty}\frac{1}{t} \log\msgB_t \geq \Capacity^{\sigma}_{\errorB}(\costB)$, $\limsup_{t\to\infty}\errorB_t \leq \errorB$ and $(\costB_{t})_{t \in \T} \in \mathcal{G}^{\sigma}(\costB)$. Hence $\Capacity^{\sigma}_{\errorB}(\costB)\in\mathcal C^{\sigma}_{\errorB}(\costB)$, and (i) gives \eqref{eq:closed-rate-sets}.
\end{IEEEproof}
Note that the proof of Lemma~\ref{lem:rate-sets} applies equally when restricting $\errorB$-achievability to deterministic codes. While we focus on the maximum-cost criterion \eqref{eq:generalized-maximum-cost-criterion} in this work, the proof is also independent of the specific family of cost criteria $(\costQ_t)_{t \in \T}$.

\begin{IEEEproof}[Proof of Lemma~\ref{lem:right-continuity}]
	(a) The forward implication is trivial since $\limsup_{t \to \infty} \errorB_t \leq \errorB \leq \errorB'$. The reverse implication follows by a diagonal construction argument. Set $\errorB^{(k)} \coloneqq \errorB + \frac{1- \errorB}{k+1}$ for all $k \in \N$. Then $(\errorB^{(k)})_{k \in \N} \subset (\errorB,1)$, the sequence is strictly decreasing and $\lim_{k \to \infty} \errorB^{(k)} = \errorB$. By assumption, for each $k \in \N$ there exists a family of $(\msgB^{(k)}_t, t, \errorB^{(k)}_t, \costB^{(k)}_t)$-codes with $\liminf_{t \to \infty} \frac{1}{t} \log \msgB^{(k)}_t \geq \CodeRate$, $\limsup_{t \to \infty} \errorB^{(k)}_{t} \leq \errorB^{(k)}$ and $(\costB^{(k)}_{t})_{t \in \T} \in \mathcal{G}^{\sigma}(\costB)$. From this $k$-indexed collection of code families, we construct a single family of $(\msgB_t, t, \errorB_t, \costB_t)$-codes. For each $k \in \N$ choose $t_k \in \N$ such that $\frac{1}{t} \log \msgB^{(k)}_t \geq \CodeRate -1/k$, $\errorB^{(k)}_t \leq \errorB + \frac{1- \errorB}{k}$ and
    	\begin{equation*}
		\costB^{(k)}_t\leq
		\begin{cases}
			\costB, & \sigma\in\{\mathrm{u}, \mathrm{au}\},\\
			\costB + \frac{1}{k}, & \sigma=\mathrm{a}.
		\end{cases}
	\end{equation*}
    for all $t \geq t_k$. Then define an increasing sequence $(T_k)_{k \in \N}$ such that $T_k \geq \max \{t_1, \dots, t_k\}$ and $\lim_{k \to \infty} T_k = \infty$, and fix the family of codes such that for all $k \in \N$
    \begin{equation*}
        (\msgB_t, t, \errorB_t, \costB_t) = (\msgB^{(k)}_t, t, \errorB^{(k)}_t, \costB^{(k)}_{t}) \text{ for all } T_k \leq t < T_{k+1}.
    \end{equation*}
    as well as $(\msgB_t, t, \errorB_t, \costB_t) = (\msgB^{(1)}_t, t, \errorB^{(1)}_t, \costB^{(1)}_{t})$ for $t < T_1$. Then, $\liminf_{t\to\infty}\frac{1}{t} \log\msgB_t \geq \CodeRate$, $\limsup_{t\to\infty} \errorB_t \leq \errorB$ and $(\costB_{t})_{t \in \T} \in \mathcal{G}^{\sigma}(\costB)$ for any cost constraint $\sigma$. Hence $(\CodeRate,\costB)$ is $\errorB$-achievable under~$\sigma$. The statements of (a)(i) follow by the forward implication. Since achievability means $\errorB'$-achievability for every $\errorB'\in(0,1)$, the case $\errorB=0$ yields (a)(ii).

    (b) Let $\costB\in\Cdomain^{\sigma}$. Since $\errorB'\mapsto\Capacity^{\sigma}_{\errorB'}(\costB)$ is non-decreasing, the limit exists and satisfies
	\begin{equation*}
		\lim_{\errorB'\searrow\errorB}\Capacity^{\sigma}_{\errorB'} (\costB) = \inf_{\errorB'\in(\errorB,1)} \Capacity^{\sigma}_{\errorB'}(\costB) \geq \Capacity^{\sigma}_{\errorB}(\costB).
	\end{equation*}
	Conversely, let $0 \leq \CodeRate < \inf_{\errorB'\in(\errorB,1)} \Capacity^{\sigma}_{\errorB'}(\costB)$. By Lemma~\ref{lem:rate-sets}(i), every $\mathcal{C}^{\sigma}_{\errorB'}(\costB)$ is an interval containing $0$, so $\CodeRate \in \mathcal{C}^{\sigma}_{\errorB'}(\costB)$ for every $\errorB'\in(\errorB,1)$. By (a), $\CodeRate \in \mathcal{C}^{\sigma}_{\errorB}(\costB)$, hence $\CodeRate \leq \Capacity^{\sigma}_{\errorB}(\costB)$.

    (c) By (a)(i), $ \Fdomain_{\errorB}^{\sigma} \subseteq \bigcap_{\errorB'>\errorB}\Fdomain_{\errorB'}^{\sigma}$ and for every $\CodeRate \in \bigcap_{\errorB'>\errorB}\Fdomain_{\errorB'}^{\sigma}$ the limit
    \begin{equation}
        \costB_\ast \coloneqq\lim_{\errorB'\searrow\errorB}\Floor_{\errorB'}^{\sigma}(\CodeRate)=\sup_{\errorB'>\errorB}\Floor_{\errorB'}^{\sigma}(\CodeRate)
    \end{equation}
    exists in $[0,\infty]$. If $\CodeRate\in\Fdomain_{\errorB}^{\sigma}$, then $\costB_\ast \leq \Floor_{\errorB}^{\sigma}(\CodeRate)< \infty$. Conversely, if $\costB_\ast < \infty$, then $\Floor_{\errorB'}^{\sigma}(\CodeRate)< \infty$ for all $\errorB'>\errorB$. Thus, $(\CodeRate,\costB)$ is $\errorB'$-achievable for all $\errorB' \in (\errorB,1)$ and all $\costB\in (\costB_\ast, \infty)$. By (a) any pair $(\CodeRate,\costB)$ is $\errorB$-achievable, i.e., $\CodeRate \in \Fdomain_{\errorB}^{\sigma}$, which proves the identity $\Fdomain_{\errorB}^{\sigma}$. Moreover, $\costB_{\ast} \leq \Floor^{\sigma}_{\errorB}(\CodeRate) \leq \costB$ for all $\costB>\costB_{\ast}$. Letting $\costB \searrow \costB_{\ast}$ finishes the proof.
\end{IEEEproof}

\begin{IEEEproof}[Proof of Prop.~\ref{prop:cost-admissibility-domains}]
	By Lemma~\ref{lem:cost-admissibility}, $\costB\in\Cdomain^\sigma$ if and only if there are $x^t\in\mathcal{X}^t$, $t\in\T$, such that $(\costfun_t(x^t))_{t\in\T}$ satisfies $\sigma$ with bound $\costB$. Since the uniform constraint implies the asymptotically uniform one, which in turn implies the asymptotic one, the inclusions follow.

    ``$\subseteq$'': Since $\underline{\costfun}_t \leq \costfun_{t}(x^t)$ for all $x^t \in \mathcal{X}^t$, we have that
    \begin{align}
        &\costB^{\mathrm{a}} \leq \limsup_{t \to \infty} \costfun_{t}(x^t) \leq \sup_{t \geq t_0} \costfun_{t}(x^t)
        \label{eq:cost-admissibility-upper-inclusion-inequality-a-au} \\
        &\costB^{\mathrm{u}} \leq \sup_{t \in \T} \costfun_{t}(x^t)
        \label{eq:cost-admissibility-upper-inclusion-inequality-u}
    \end{align}
    for any collection $(x^t)_{t \in \T}$ and any $t_0 \in \T$. Let $\costB \in \Cdomain^{\sigma}$. By Lemma~\ref{lem:cost-admissibility} exists $(x^t)_{t \in \T}$ such that $\bigl( \costfun_t(x^t) \bigr)_{t \in \T} \in \mathcal{G}^{\sigma}(\costB)$. Then, \eqref{eq:cost-admissibility-upper-inclusion-inequality-a-au} implies $\costB^{\mathrm{a}} \leq \costB$ for $\sigma \in \{ \mathrm{au}, \mathrm{a} \}$ and \eqref{eq:cost-admissibility-upper-inclusion-inequality-u} implies $\costB^{\mathrm{u}} \leq \costB$ for $\sigma = \mathrm{u}$.

    ``$\Cdomain^{\mathrm{a}} \supseteq$'': It is sufficient to show there that exists $(x^t)_{t \in \T}$ such that $(\costfun_{t}(x^t))_{t \in \T} \in \mathcal{G}^{\mathrm{a}}(\costB^{\mathrm{a}})$. Since $\bigl( \underline{\costfun}_t \bigr)_{t \in \T} \in \mathcal{G}^{\mathrm{a}}(\costB^{\mathrm{a}})$ exists $t_0 \in \T$ such that $\underline{\costfun}_t < \infty$ for all $t \geq t_0$. By definition of the infimum, for all $\delta_t>0$ exists $x^t$ such that $\underline{\costfun}_t \leq \costfun_t(x^t) \leq \underline{\costfun}_t + \delta_t$. Set $\delta_t \coloneqq 1/t$ and pick the collection $(x^t)_{t \in \T}$ accordingly. Then, $\limsup_{t \to \infty} \costfun_t(x^t) = \costB^{\mathrm{a}}$.

    ``$\Cdomain^{\mathrm{au}} \supseteq$'': Let $\costB \in (\costB^{\mathrm{a}}, \infty)$. By definition of the limsup, for all such $\costB$ exists $t_0 = t_0(\costB)$ such that $\underline{\costfun}_t < \costB$ for all $t \geq t_0$. Consequently, $\{x^t \mid \costfun_t(x^t) \leq \costB \} \neq \emptyset$ for all $t \geq t_0$. Choosing a family $(x^t)_{t \geq t_0}$ from these sets and arbitrary $(x^s)_{s<t_0}$ yields $(\costfun_{t}(x^t))_{t \in \T} \in \mathcal{G}^{\mathrm{au}}(\costB)$, i.e., $\costB \in \Cdomain^{\mathrm{au}}$.

    ``$\Cdomain^{\mathrm{u}} \supseteq$'': Apply the same argument for any $\costB \in (\costB^{\mathrm{u}}, \infty)$ and all $t \in \T$.

    The ``attained infima'' conditions in (a) and (b) imply the existence of a family $(x^t)_{t \in \T}$ such that, respectively, $(\costfun_{t}(x^t))_{t \in \T} \in \mathcal{G}^{\mathrm{u}}(\costB^{\mathrm{u}})$ and $(\costfun_{t}(x^t))_{t \in \T} \in \mathcal{G}^{\mathrm{au}}(\costB^{\mathrm{a}})$. If $\sup_{t\ge t_0}\underline{\costfun}_t>\costB^{\mathrm{a}}$ for all $t_0\in\T$, then $\costB^{\mathrm{a}} \notin \Cdomain^{\mathrm{au}}$ by Lemma~\ref{lem:cost-admissibility}.
\end{IEEEproof}

\begin{IEEEproof}[Proof of Prop.~\ref{prop:constraint-comparison}]
	All domains are intervals that are unbounded above, and $\Cdomain^{\mathrm u}\subseteq\Cdomain^{\mathrm{au}}\subseteq\Cdomain^{\mathrm a}$ by Proposition~\ref{prop:cost-admissibility-domains}.

	(i) Monotonicity follows from Lemma~\ref{lem:rate-sets}(i). Any non-decreasing function on has at most countably many discontinuities.

	(ii) Let $\costB\in\Cdomain^{\mathrm a}$ and $\CodeRate<\Capacity^{\mathrm a}_{\errorB}(\costB+)$. By Lemma~\ref{lem:rate-sets}(i), the sets $\mathcal{C}^{\mathrm a}_{\errorB}(\costB+\delta)$, $\delta>0$, are intervals containing $0$ that decrease as $\delta\searrow 0$. Hence, $\CodeRate \in \mathcal{C}^{\mathrm a}_{\errorB}(\costB+\delta)$ for all $\delta>0$ such that Lemma~\ref{lem:rate-sets}(iii) gives $\CodeRate\in\mathcal{C}^{\mathrm a}_{\errorB}(\costB)$.
    Hence
    \begin{equation*}
        \Capacity^{\mathrm a}_{\errorB}(\costB) =\sup {C}^{\mathrm a}_{\errorB}(\costB) \geq \sup \{\CodeRate \mid \CodeRate<\Capacity^{\mathrm a}_{\errorB}(\costB+)\} =\Capacity^{\mathrm a}_{\errorB}(\costB+) ,
    \end{equation*} and the reverse inequality follows from (i).

	(iii) $\costB \in \Cdomain^{\mathrm{u}}$ and Lemma~\ref{lem:cost-admissibility} imply $\mathcal{C}^{\mathrm{u}}_{\errorB}(\costB) \neq \emptyset$. Use Lemma~\ref{lem:rate-sets}(ii) and take the supremum.

	(iv) By (i), $\Capacity^{\mathrm{au}}_{\errorB}$ is non-decreasing with values in $[0,\infty]$. Its one-sided limits therefore exist in $[0,\infty]$ wherever they are defined, and the two middle inequalities hold. By Lemma~\ref{lem:rate-sets}(ii), for every $\costB\in\Cdomain^{\mathrm{au}}$ and every $\delta>0$,
	\begin{equation*}
		\Capacity^{\mathrm a}_{\errorB}(\costB)\le\Capacity^{\mathrm{au}}_{\errorB}(\costB+\delta)\le\Capacity^{\mathrm a}_{\errorB}(\costB+\delta).
	\end{equation*}
	Letting $\delta\searrow0$ and using (ii) gives $\Capacity^{\mathrm{au}}_{\errorB}(\costB+)=\Capacity^{\mathrm a}_{\errorB}(\costB)$. If $\costB>\inf\Cdomain^{\mathrm{au}}$, then $\costB-\delta\in\Cdomain^{\mathrm{au}}$ for all sufficiently small $\delta>0$, and Lemma~\ref{lem:rate-sets}(ii) gives
	\begin{equation*}
		\Capacity^{\mathrm{au}}_{\errorB}(\costB-\delta)\le\Capacity^{\mathrm a}_{\errorB}(\costB-\delta)\le\Capacity^{\mathrm{au}}_{\errorB}(\costB-\delta/2).
	\end{equation*}
	Letting $\delta\downarrow0$ gives $\Capacity^{\mathrm{au}}_{\errorB}(\costB-)=\Capacity^{\mathrm a}_{\errorB}(\costB-)$. At a continuity point of $\Capacity^{\mathrm a}_{\errorB}$, the outer terms of the chain coincide, which forces equality.
\end{IEEEproof}

\begin{IEEEproof}[Proof of Prop.~\ref{prop:rate-admissibility}]
    Note that $\costB^{\mathrm u}<\infty$ implies $\costB^{\mathrm a}<\infty$, since $\Cdomain^{\mathrm{u}}\subseteq\Cdomain^{\mathrm{au}}$. Let $\sigma\in\{\mathrm{u},\mathrm{au},\mathrm{a}\}$ with $\costB^{\sigma}<\infty$ throughout. Then $\Cdomain^{\sigma}\neq\emptyset$, and with \eqref{eq:achievable-rate-sets} we can write
    \begin{equation}
        \Fdomain^{\sigma}_{\errorB} = \bigcup_{\costB \in [0,\infty)} \mathcal{C}^{\sigma}_{\errorB}(\costB) = \bigcup_{\costB \in \Cdomain^{\sigma}} \mathcal{C}^{\sigma}_{\errorB}(\costB) \neq \emptyset,
        \label{eq:Fdomain-union-identity}
    \end{equation}
    where the second equality exploits that $\mathcal{C}^{\sigma}_{\errorB}(\costB) \neq \emptyset$ if and only if $\costB \in \Cdomain^{\sigma}$. By Lemma~\ref{lem:rate-sets}(i), the sets $\mathcal C^{\sigma}_{\errorB}(\costB)$ are intervals containing $0$ that increase with $\costB$. Hence $\Fdomain^{\sigma}_{\errorB}=\lim_{\costB\to\infty}\mathcal C^{\sigma}_{\errorB}(\costB)$ is an interval containing $0$ with
    \begin{equation}
    \sup\Fdomain^{\sigma}_{\errorB}=\sup_{\costB\in\Cdomain^{\sigma}}\Capacity^{\sigma}_{\errorB}(\costB)=\lim_{\costB\to\infty}\Capacity^{\sigma}_{\errorB}(\costB)=\hat{\CodeRate}_{\errorB}.
        \label{eq:Fdomain-union-sup-identity}
    \end{equation}
    For $\sigma=\mathrm{a}$, the last equality is the definition of $\hat\CodeRate_\errorB$. For $\sigma\in\{\mathrm u,\mathrm{au}\}$, it follows from Proposition~\ref{prop:constraint-comparison}. Consequently, $\Fdomain^{\sigma}_{\errorB}=[0,\hat{\CodeRate}_{\errorB}]$ if $\hat{\CodeRate}_{\errorB}\in\Fdomain^{\sigma}_{\errorB}$, and $\Fdomain^{\sigma}_{\errorB}=[0,\hat{\CodeRate}_{\errorB})$ otherwise. It remains to show that $\hat{\CodeRate}_{\errorB}\in\Fdomain^{\sigma}_{\errorB}$ if and only if $\hat{\CodeRate}_{\errorB}<\infty$ and $\Capacity^{\mathrm{a}}_{\errorB}(\costB_0)=\hat{\CodeRate}_{\errorB}$ for some $\costB_0 \in \Cdomain^{\mathrm{a}}$.

    If $\hat{\CodeRate}_{\errorB}\in\Fdomain^{\sigma}_{\errorB}$, then $\hat{\CodeRate}_{\errorB}<\infty$ and there exists $\costB_0 \in [0,\infty)$ such that $\hat{\CodeRate}_{\errorB} \in \mathcal{C}^{\sigma}_{\errorB}(\costB_0)\subseteq\mathcal{C}^{\mathrm a}_{\errorB}(\costB_0)$, where the inclusion follows from Lemma~\ref{lem:rate-sets}(ii). In particular, $\costB_0 \in \Cdomain^{\sigma} \subseteq \Cdomain^{\mathrm{a}}$, and it holds $\hat{\CodeRate}_{\errorB}\leq \Capacity^{\sigma}_{\errorB}(\costB_0) \leq \Capacity^{\mathrm{a}}_{\errorB}(\costB_0)\leq \hat{\CodeRate}_{\errorB}$.

    Conversely, let $\Capacity^{\mathrm{a}}_{\errorB}(\costB_0)=\hat{\CodeRate}_{\errorB}<\infty$ for some $\costB_0 \in \Cdomain^{\mathrm{a}}$. Then Lemma~\ref{lem:rate-sets}(iv) and (ii) give $\hat{\CodeRate}_{\errorB}\in\mathcal{C}^{\mathrm a}_{\errorB}(\costB_0) \subseteq\mathcal{C}^{\mathrm{au}}_{\errorB}(\costB_0 + 1) \subseteq \Fdomain^{\sigma}_{\errorB}$ for $\sigma \in \{\mathrm{au}, \mathrm{a}\}$. For $\sigma = \mathrm{u}$, there exists $\costB_1 \in \Cdomain^{\mathrm{u}}$ such that $\costB_1 \geq \costB_0 + 1$ since $\Cdomain^{\mathrm{u}}$ is an upper interval by Proposition~\ref{prop:cost-admissibility-domains}. Then $\hat{\CodeRate}_{\errorB}\in\mathcal{C}^{\mathrm{au}}_{\errorB}(\costB_0 + 1) \subseteq \mathcal{C}^{\mathrm{au}}_{\errorB}(\costB_1) = \mathcal{C}^{\mathrm{u}}_{\errorB}(\costB_1) \subseteq \Fdomain^{\mathrm{u}}_{\errorB}$ by virtue of Lemma~\ref{lem:rate-sets}(i) and (ii). Consequently, $\Fdomain^{\sigma}_{\errorB}=[0,\hat\CodeRate_\errorB]=\hat\Fdomain_\errorB$ if the first case in the definition of $\hat\Fdomain_\errorB$ applies, and $\Fdomain^{\sigma}_{\errorB}=[0,\hat\CodeRate_\errorB)=\hat\Fdomain_\errorB$ otherwise.
\end{IEEEproof}

\begin{IEEEproof}[Proof of Prop.~\ref{prop:floor-continuity-cross-relations}]
    Throughout we use \eqref{eq:achievable-rate-sets} to represent
    \begin{equation}
        \Floor^{\sigma}_{\errorB}(\CodeRate) = \inf \{ \costB \in [0,\infty) \mid \CodeRate \in \mathcal{C}^{\sigma}_{\errorB}(\costB) \} .
        \label{eq:floor-wrt-achievable-rates}
    \end{equation}

	(i) Since $\Cdomain^{\sigma}\neq\emptyset$ we have $\Fdomain^{\sigma}_{\errorB}=\hat\Fdomain_{\errorB} \neq \emptyset$ by Proposition~\ref{prop:rate-admissibility}. By definition, $\Floor^{\sigma}_{\errorB}(\CodeRate)<\infty$ for all $\CodeRate \in \Fdomain^{\sigma}_{\errorB}$. Let $\CodeRate, \CodeRate' \in \hat{\Fdomain}_{\errorB}$ such that $\CodeRate \leq \CodeRate'$. By Lemma~\ref{lem:rate-sets}(i), $\CodeRate'\in\mathcal{C}^{\sigma}_{\errorB}(\costB)$ implies $\CodeRate\in\mathcal{C}^{\sigma}_{\errorB}(\costB)$. Hence, $\Floor^{\sigma}_{\errorB}(\CodeRate)\le\Floor^{\sigma}_{\errorB}(\CodeRate')$, i.e., $\Floor^{\sigma}_{\errorB}$ is non-decreasing. Together with $\Floor^{\sigma}_{\errorB}(0) = \costB^{\sigma}$, from Proposition \ref{prop:error-floor-zero-rate}, this establishes the co-domain. A non-decreasing function on an interval has at most countably many discontinuity points.

    For left-continuity, let $\CodeRate \in \hat{\Fdomain}_{\errorB}$, and let $(\CodeRate_n)_{n\in\N}\subseteq \hat{\Fdomain}_{\errorB}$ be non-decreasing with $\lim_{n\to\infty}\CodeRate_n=\CodeRate$. By monotonicity, the limit $\costB_\ast\coloneqq\lim_{n\to\infty}\Floor^{\sigma}_{\errorB}(\CodeRate_n)$ exists and satisfies $\costB_\ast \leq \Floor^{\sigma}_{\errorB}(\CodeRate)$. For the reverse inequality, let $\costB > \costB_\ast$. Then $\costB > \Floor^{\sigma}_{\errorB}(\CodeRate_n)$ and, by Lemma~\ref{lem:rate-sets}(i),  $R_n \in \mathcal{C}^{\sigma}_{\errorB}(\costB)$ for every $n \in \N$. Hence $\Capacity^{\sigma}_{\errorB}(\costB) = \sup \mathcal{C}^{\sigma}_{\errorB}(\costB) \geq \CodeRate$. If $\mathcal{C}^{\sigma}_{\errorB}(\costB)$ is unbounded, it equals $[0,\infty)$ by Lemma~\ref{lem:rate-sets}(i). Otherwise, it $\mathcal{C}^{\sigma}_{\errorB}(\costB) =[0, \Capacity^{\sigma}_{\errorB}(\costB)]$ by Lemma~\ref{lem:rate-sets}(iv). In both cases, it holds $\CodeRate \in \mathcal{C}^{\sigma}_{\errorB}(\costB)$. Hence, $\Floor^{\sigma}_{\errorB}(\CodeRate) \leq \costB$. Letting $\costB \searrow \costB_\ast$ yields $\costB_\ast \leq \Floor^{\sigma}_{\errorB}(\CodeRate) \leq \costB_\ast$.

    (ii) By (i) $\Floor^{\mathrm{au}}_{\errorB}$ and $\Floor^{\mathrm{a}}_{\errorB}$ have identical domain and co-domain. Let $\CodeRate\in\hat\Fdomain_{\errorB}$ and $\delta>0$. By Lemma~\ref{lem:rate-sets}(ii), 
    \begin{align}
        &\{\costB \mid \CodeRate\in\mathcal C^{\mathrm{au}}_{\errorB}(\costB)\} \subseteq \{\costB \mid \CodeRate\in\mathcal C^{\mathrm{a}}_{\errorB}(\costB)\} \\
        \subseteq& \{\costB \mid \CodeRate\in\mathcal C^{\mathrm{au}}_{\errorB}(\costB+ \delta)\} \subseteq \{\costB' \mid \CodeRate\in\mathcal C^{\mathrm{au}}_{\errorB}(\costB')\} - \delta .
    \end{align}
    Taking the infima yields
	\begin{equation*}
		\Floor^{\mathrm{au}}_{\errorB}(\CodeRate) - \delta \le\Floor^{\mathrm{a}}_{\errorB}(\CodeRate)\leq \Floor^{\mathrm{au}}_{\errorB}(\CodeRate).
	\end{equation*}
	Since $\delta>0$ is arbitrary, $\Floor^{\mathrm{au}}_{\errorB}(\CodeRate)=\Floor^{\mathrm{a}}_{\errorB}(\CodeRate)$.

    (iii) $\Floor^{\mathrm{u}}_{\errorB}$ and $\Floor^{\mathrm{au}}_{\errorB}$ are defined on the same domain $\hat\Fdomain_{\errorB}$ by Proposition~\ref{prop:rate-admissibility}(ii). Let $\CodeRate\in\hat\Fdomain_{\errorB}$, and let $L\coloneqq\{\costB\in[0,\infty)\mid\CodeRate\in\mathcal{C}^{\mathrm{au}}_{\errorB}(\costB)\}$. By Lemma~\ref{lem:rate-sets}(i) and Proposition~\ref{prop:cost-admissibility-domains}, $L$ and $\Cdomain^{\mathrm{u}}$ are non-empty upper intervals with $\inf L=\Floor^{\mathrm{au}}_{\errorB}(\CodeRate)$ and $\inf\Cdomain^{\mathrm{u}}=\costB^{\mathrm{u}}$. By Lemma~\ref{lem:rate-sets}(ii), $\mathcal{C}^{\mathrm{u}}_{\errorB}(\costB)=\mathcal{C}^{\mathrm{au}}_{\errorB}(\costB)$ for $\costB\in\Cdomain^{\mathrm u}$, while $\mathcal{C}^{\mathrm u}_{\errorB}(\costB)=\emptyset$ for $\costB\notin\Cdomain^{\mathrm u}$. Hence
	\begin{equation*}
		\{\costB\in[0,\infty)\mid\CodeRate\in\mathcal{C}^{\mathrm{u}}_{\errorB}(\costB)\}=L\cap\Cdomain^{\mathrm{u}}.
	\end{equation*}
    Since $(\inf L, \infty) \subseteq L \subseteq [\inf L, \infty)$ and $(\inf \Cdomain^\mathrm{u}, \infty) \subseteq \Cdomain^\mathrm{u} \subseteq [\inf \Cdomain^\mathrm{u}, \infty)$, we have
    \begin{equation}
        (\inf L, \infty) \cap (\inf \Cdomain^\mathrm{u}, \infty) \subseteq L\cap\Cdomain^{\mathrm{u}} \subseteq [\inf L, \infty) \cap [\inf \Cdomain^\mathrm{u}, \infty)
    \end{equation}
    Hence $\inf(L \cap\Cdomain^{\mathrm u})=\max\{\inf L,\inf\Cdomain^{\mathrm u}\}$, which proves claim.
\end{IEEEproof}

\begin{IEEEproof}[Proof of Prop.~\ref{prop:rate-search-space-product}]
	By Corollary~\ref{cor:inf-information-rate-quantile-relation}, and since $\delta\mapsto\liminf_{t\to\infty}\MIQ_{\errorB+\delta}[\mu^X_t]$ is non-decreasing, it holds that $\bm{\mu}^X\in\searchSp^{\I}(\errorB,\CodeRate)$ if and only if $\liminf_{t\to\infty}\MIQ_{\errorB + \delta}[\mu^X_t] \ge \CodeRate$ for all $\delta\in(0,1-\errorB)$, i.e., if and only if for all $\delta\in(0,1-\errorB)$ and $\eta>0$ there exists a $t_0 \in \T$ such that $\MIQ_{\errorB + \delta}[\mu^X_t] \geq \CodeRate - \eta$ for all $t \geq t_0$. Choosing $\eta=\delta$ shows that every $\bm{\mu}^X\in\searchSp^{\I}(\errorB,\CodeRate)$ belongs to the right-hand side of \eqref{eq:rate-search-space-product}. Conversely, let $\bm{\mu}^X$ belong to the right-hand side of \eqref{eq:rate-search-space-product}, and let $\delta\in(0,1-\errorB)$ and $\eta>0$ be arbitrary. Applying the defining property of the right-hand side with $\kappa\coloneqq\min\{\delta,\eta\} \in (0, 1- \errorB)$ yields some $t_0\in\T$ such that $\MIQ_{\errorB+\kappa}[\mu^X_t]\ge\CodeRate-\kappa$ for all $t\ge t_0$. Since $\kappa\le\delta$ and $\errorB'\mapsto\MIQ_{\errorB'}[\mu^X_t]$ is non-decreasing, and since $\kappa\le\eta$, we obtain
\begin{equation*}
	\MIQ_{\errorB+\delta}[\mu^X_t]\ge\MIQ_{\errorB+\kappa}[\mu^X_t]\ge\CodeRate-\kappa\ge\CodeRate-\eta, \qquad t\ge t_0 .
\end{equation*}
By the characterization above, this implies $\bm{\mu}^X\in\searchSp^{\I}(\errorB,\CodeRate)$.
\end{IEEEproof}
}

\section*{Acknowledgment}
The authors used Claude (Anthropic) to assist in language-editing of the text, drafting and revising parts of the proofs, complementing the standard literature research, and generating the TikZ code for Figures. All AI-assisted content was reviewed, verified, and carefully edited by the authors, who take full responsibility for the content of this article.

\bibliographystyle{IEEEtran}
\bibliography{IEEEabrv,bib/bibliography_it,bib/bibliography_math}

@STRING{IEEE_J_IT         = "{IEEE} Trans. Inf. Theory"}

@STRING{IEEE_O_CSTO       = "{IEEE} Commun. Surveys Tuts."}

@article{verdu1994general,
	title={A general formula for channel capacity},
	author={Verd{\'u}, Sergio and Han, Te Sun},
	journal=IEEE_J_IT,
	volume={40},
	number={4},
	pages={1147--1157},
	year={1994},
	doi={10.1109/18.335960}
}

@article{feinstein1954basictheorem,
  author={Feinstein, A.},
  journal={Trans. IRE Prof. Group Inf. Theory},
  title={A new basic theorem of information theory},
  year={1954},
  volume={4},
  number={4},
  pages={2--22},
  doi={10.1109/TIT.1954.1057459}
}

@incollection{ahlswede2006concepts,
	title={On concepts of performance parameters for channels},
	author={Ahlswede, Rudolf},
	editor = {Ahlswede, Rudolf and B{\"a}umer, Lars and Cai, Ning and Aydinian, Harout and Blinovsky, Vladimir and Deppe, Christian and Mashurian, Haik},
	booktitle={General Theory of Information Transfer and Combinatorics},
	series={Lecture Notes in Computer Science},
	volume={4123},
	pages={639--663},
	year={2006},
	publisher={Springer},
	address = {Berlin, Germany},
	doi = {10.1007/11889342_40}
}

@article{ahlswede1968weak,
	title={The weak capacity of averaged channels},
	author={Ahlswede, Rudolf},
	journal={Z. Wahrscheinlichkeitstheorie verw. Gebiete},
	volume={11},
	number={1},
	pages={61--73},
	year={1968}
}

@article{verdu1990channel,
	title={On channel capacity per unit cost},
	author={Verd{\'u}, Sergio},
	journal=IEEE_J_IT,
	volume={36},
	number={5},
	pages={1019--1030},
	year={1990},
	doi={10.1109/18.57201}
}

@book{csiszar2011information,
	author = {Csisz{\'a}r, Imre and K{\"o}rner, J{\'a}nos},
	title = {Information Theory: Coding Theorems for Discrete Memoryless Systems},
	year = {2011},
	publisher = {Cambridge Univ. Press},
	address = {Cambridge, U.K.},
	edition = {2nd}
}

@book{polyanskiy2025information,
	title={Information Theory: From Coding to Learning},
	author={Polyanskiy, Yury and Wu, Yihong},
	year={2025},
	publisher={Cambridge Univ. Press},
	address = {Cambridge, U.K.}
}

@phdthesis{polyanskiy2010thesis,
  author = {Polyanskiy, Yury},
  title  = {Channel coding: {N}on-asymptotic fundamental limits},
  school = {Princeton Univ.},
  address = {Princeton, NJ, USA},
  year   = {2010}
}

@article{mittelbach2018coding,
	title={Coding theorem and converse for abstract channels with time structure and memory},
	author={Mittelbach, Martin and Jorswieck, Eduard A.},
	journal=IEEE_J_IT,
	volume={64},
	number={7},
	pages={4993--5016},
	year={2018}
}

@article{kadota1970generalization,
	title={Generalization of {F}einstein's fundamental lemma (Corresp.)},
	author={Kadota, T. T.},
	journal=IEEE_J_IT,
	volume={16},
	number={6},
	pages={791--792},
	year={1970},
	doi={10.1109/TIT.1970.1054564}
}

@article{kadota1972coding,
	title = {Coding theorem for stationary, asymptotically memoryless, continuous-time channels},
	author = {Kadota, T. T. and Wyner, A. D.},
	journal={Ann. Math. Statist.},
	volume = {43},
	number = {5},
	pages={1603--1611},
	year={1972}
}

@book{han2003information,
	title = {Information-Spectrum Methods in Information Theory},
	series = {Stochastic Modelling and Applied Probability},
	volume = {50},
	author = {Han, Te Sun},
	address = {Berlin, Germany},
	publisher = {Springer},
	year = {2003},
	doi = {10.1007/978-3-662-12066-8}
}

@inproceedings{hu1964shannon,
	title={On {S}hannon theorem and its converse for sequence of communication schemes in the case of abstract random variables},
	author={Hu, Go-Din},
	booktitle={Trans. 3rd Prague Conf. Inf. Theory, Statist. Decis. Functions, Random Processes},
	pages={285--333},
	publisher = {Czechoslovak Acad. Sci.},
	address = {Prague, Czechoslovakia},
	year={1964}
}

@book{coverthomas2006,
	author = {Cover, Thomas M. and Thomas, Joy A.},
	title = {Elements of Information Theory},
	edition = {2nd},
	year = {2006},
	publisher = {Wiley},
	address = {Hoboken, NJ, USA}
}

@inproceedings{costa2010oneshot,
  author={Costa, Rui A. and Langberg, Michael and Barros, Jo{\~a}o},
  booktitle={Proc. IEEE Int. Symp. Inf. Theory (ISIT)},
  address={Austin, TX, USA},
  title={One-shot capacity of discrete channels},
  year={2010},
  pages={211--215},
  doi={10.1109/ISIT.2010.5513244}
}

@article{ppv2010finite,
  author={Polyanskiy, Yury and Poor, H. Vincent and Verd{\'u}, Sergio},
  journal=IEEE_J_IT,
  title={Channel coding rate in the finite blocklength regime},
  year={2010},
  volume={56},
  number={5},
  pages={2307--2359},
  doi={10.1109/TIT.2010.2043769}
}

@inproceedings{thomasian1961error,
  author    = {Thomasian, A. J.},
  title     = {Error bounds for continuous channels},
  booktitle = {Proc. 4th London Symp. Inf. Theory},
  editor    = {Cherry, Colin},
  pages     = {46--60},
  year      = {1961},
  publisher = {Butterworths},
  address   = {London, U.K.}
}

@article{kostina2017joint,
  author={Kostina, Victoria and Polyanskiy, Yury and Verd{\'u}, Sergio},
  journal=IEEE_J_IT,
  title={Joint source-channel coding with feedback},
  year={2017},
  volume={63},
  number={6},
  pages={3502--3515},
  doi={10.1109/TIT.2017.2674667}
}

@phdthesis{wang2011information,
	title = {Information-theoretic aspects of optical communications},
	author = {Wang, Ligong},
	school = {ETH Zurich},
	address = {Zurich, Switzerland},
	year = {2011},
	doi = {10.3929/ETHZ-A-006543410}
}

@article{tomamichel2013hierarchy,
  author={Tomamichel, Marco and Hayashi, Masahito},
  journal=IEEE_J_IT,
  title={A hierarchy of information quantities for finite block length analysis of quantum tasks},
  year={2013},
  volume={59},
  number={11},
  pages={7693--7710},
  doi={10.1109/TIT.2013.2276628}
}

@book{pinsker1964information,
	title={Information and Information Stability of Random Variables and Processes},
	author={Pinsker, Mark S.},
	series={Holden-Day Series in Time Series Analysis},
	publisher={Holden-Day},
	address={San Francisco, CA, USA},
	year={1964}
}

@article{dobrushin1963general,
	author = {Dobrushin, R. L.},
	title = {General formulation of {S}hannon's main theorem in information theory},
	journal = {Amer. Math. Soc. Transl., Ser. 2},
	year = {1963},
	volume = {33},
	pages = {323--438},
	doi = {10.1090/trans2/033/11}
}

@article{kieffer1974general,
	title = {A general formula for the capacity of stationary nonanticipatory channels},
	author = {Kieffer, J. C.},
	journal = {Inf. Control},
	volume = {26},
	number = {4},
	pages = {381--391},
	year = {1974},
	doi = {10.1016/S0019-9958(74)80006-9}
}

@article{hori2024channel,
	author={Hori, Masaki and Nishiara, Mikihiko},
	journal={IEICE Trans. Fundam. Electron. Commun. Comput. Sci.},
	title={Channel capacity with cost constraint allowing cost overrun},
	year={2024},
	volume={E107-A},
	number={3},
	pages={458--463},
	doi={10.1587/transfun.2023TAP0010}
}

@article{verdu2002spectral,
  author={Verd{\'u}, S.},
  journal=IEEE_J_IT,
  title={Spectral efficiency in the wideband regime},
  year={2002},
  volume={48},
  number={6},
  pages={1319--1343},
  doi={10.1109/TIT.2002.1003824}
}

@article{polyanskiy2011minimum,
  author={Polyanskiy, Yury and Poor, H. Vincent and Verd{\'u}, Sergio},
  journal=IEEE_J_IT,
  title={Minimum energy to send $k$ bits through the {G}aussian channel with and without feedback},
  year={2011},
  volume={57},
  number={8},
  pages={4880--4902},
  doi={10.1109/TIT.2011.2159041}
}

@phdthesis{frey1990capacity,
	title = {Capacity of the {P}oisson communications channel},
	author = {Frey, Michael R.},
	school = {Univ. North Carolina at Chapel Hill},
	address = {Chapel Hill, NC, USA},
	year = {1990}
}

@article{frey1991information,
  author={Frey, M. R.},
  journal=IEEE_J_IT,
  title={Information capacity of the {P}oisson channel},
  year={1991},
  volume={37},
  number={2},
  pages={244--256},
  doi={10.1109/18.75239}
}

@article{wyner1966capacity,
  author={Wyner, A. D.},
  journal={Bell Syst. Tech. J.},
  title={The capacity of the band-limited {G}aussian channel},
  year={1966},
  volume={45},
  number={3},
  pages={359--395},
  doi={10.1002/j.1538-7305.1966.tb04214.x}
}

@article{baker1991information,
  author={Baker, C. R. and Ihara, S.},
  journal=IEEE_J_IT,
  title={Information capacity of the stationary {G}aussian channel},
  year={1991},
  volume={37},
  number={5},
  pages={1314--1326},
  doi={10.1109/18.133249}
}

@article{kabanov1978capacity,
  title={The capacity of a channel of the {P}oisson type},
  author={Kabanov, Yu. M.},
  journal={Theory Probab. Appl.},
  volume={23},
  number={1},
  pages={143--147},
  year={1978},
  doi = {10.1137/1123013}
}

@article{davis1980capacity,
	title={Capacity and cutoff rate for {P}oisson-type channels},
	author={Davis, M.},
	journal=IEEE_J_IT,
	volume={26},
	number={6},
	pages={710--715},
	year={1980},
	doi={10.1109/TIT.1980.1056262}
}

@article{wyner1988capacity,
	title={Capacity and error exponent for the direct detection photon channel---{P}arts {I} and {II}},
	author={Wyner, Aaron D.},
	journal=IEEE_J_IT,
	volume={34},
	number={6},
	pages={1449--1471},
	year={1988}
}

@article{farsad2016comprehensive,
  author={Farsad, Nariman and Yilmaz, H. Birkan and Eckford, Andrew and Chae, Chan-Byoung and Guo, Weisi},
  journal=IEEE_O_CSTO,
  title={A comprehensive survey of recent advancements in molecular communication},
  year={2016},
  volume={18},
  number={3},
  pages={1887--1919},
  doi={10.1109/COMST.2016.2527741}
}

@article{loyka2016general,
  author={Loyka, Sergey and Charalambous, Charalambos D.},
  journal=IEEE_J_IT,
  title={A general formula for compound channel capacity},
  year={2016},
  volume={62},
  number={7},
  pages={3971--3991},
  doi={10.1109/TIT.2016.2562000}
}

@book{klenke2020ProbabilityTheory,
	title = {Probability Theory: A Comprehensive Course},
	author = {Klenke, Achim},
	series = {Universitext},
	edition = {3rd},
	publisher = {Springer},
	address = {Cham, Switzerland},
	year = {2020}
}

@book{kallenberg2002foundations,
	title={Foundations of Modern Probability},
	series = {Probability and Its Applications},
	author={Kallenberg, Olav},
	edition = {2nd},
	publisher={Springer},
	address={New York, NY, USA},
	year={2002}
}

@book{kallenberg2017random,
	title={Random Measures, Theory and Applications},
	series = {Probability Theory and Stochastic Modelling},
	volume={77},
	author={Kallenberg, Olav},
	publisher={Springer},
	address={Cham, Switzerland},
	year={2017}
}

@book{billingsley2013convergence,
	title={Convergence of Probability Measures},
	series = {Wiley Series in Probability and Statistics},
	author={Billingsley, Patrick},
	edition = {2nd},
	publisher={Wiley},
	address={New York, NY, USA},
	year={1999}
}

@misc{wacker2023pleasetextitanothernotegeneralized,
	title={Please, not \textit{another} note about generalized inverses},
	author={Wacker, Philipp},
	year={2023},
	howpublished={arXiv:2306.06989},
	eprint={2306.06989},
	archivePrefix={arXiv},
	primaryClass={math.CA},
	url={https://arxiv.org/abs/2306.06989}
}

\begin{IEEEbiographynophoto}{Maximilian Gehri}
received the M.Sc. degree in physics from Technische Universit\"at Darmstadt, Germany, in 2022. He is currently pursuing the Ph.D. degree with Technische Universit\"at Darmstadt under the supervision of Heinz Koeppl. His research interests include information theory of continuous-time channels, molecular communication, and the information-theoretic and thermodynamic analysis of signal processing in single cells, with a focus on point processes and stochastic chemical reaction networks.
\end{IEEEbiographynophoto}
\begin{IEEEbiographynophoto}{Heinz Koeppl}
received the M.Sc. degree in physics from Karl-Franzens University Graz, Austria, in 2001, and the Ph.D. degree in electrical engineering from the Graz University of Technology, Austria, in 2004. After that, he held postdoctoral positions at UC Berkeley and École Polytechnique Fédérale De Lausanne (EPFL). From 2010 to 2014, he was an Assistant Professor with ETH Zürich and the Group Leader at IBM Research Zurich, Switzerland. Since 2014, he has been a Full Professor with the Department of Electrical Engineering and Information Technology, Technische Universität Darmstadt, Germany. His research interests include stochastic models and their inference in applications ranging from communication networks to cell biology.
\end{IEEEbiographynophoto}

\vfill

\end{document}